\documentclass[11pt,letterpaper]{article}
\newcommand*{\AuthorNames}{Peng-Xiang Hao$^{a}$, Zhe-fei Yu$^{b,*}$}
\newcommand*{\AuthorAffiliations}{%
  \llap{$^{a}$\,}Hetao Institute of Mathematics and Interdisciplinary Sciences,\\
  Futian Bonded Area, Shenzhen 518045, China\\[.35em]
  \noindent\llap{$^{b}$\,}Kavli Institute for Theoretical Sciences (KITS),\\
  University of Chinese Academy of Sciences, Beijing 100190, China}
\newcommand*{\AuthorEmail}{yuzhefei@ucas.ac.cn}
\newcommand*{\AuthorMetadata}{Peng-Xiang Hao, Zhe-fei Yu}

\usepackage{amsmath,amssymb,amsthm}
\usepackage{mathtools,booktabs}
\usepackage{xcolor}
\usepackage[colorlinks=true,linkcolor=blue,citecolor=blue,urlcolor=blue,
  linktoc=page,hypertexnames=false,bookmarksnumbered=true]{hyperref}
\hypersetup{
  pdftitle={Chiral primary growth and Virasoro symmetry in two dimensions},
  pdfauthor={\AuthorMetadata},
  pdfsubject={Two-dimensional conformal field theory},
  pdfkeywords={Two-dimensional conformal field theory, Virasoro algebra, modular bootstrap, chiral symmetry, large-spin asymptotics}}

\allowdisplaybreaks[2]

\makeatletter
\def\ps@preprint{%
  \let\@oddhead\@empty \let\@evenhead\@empty
  \def\@oddfoot{\hfil\normalfont\normalsize -- \thepage\ --\hfil}%
  \let\@evenfoot\@oddfoot}
\renewcommand{\@seccntformat}[1]{\csname the#1\endcsname\quad}
\renewcommand{\section}{\@startsection{section}{1}{\z@}%
  {-3.5ex plus -1ex minus -.2ex}{2.3ex plus .2ex}{\normalfont\large\bfseries}}
\renewcommand{\subsection}{\@startsection{subsection}{2}{\z@}%
  {-3.25ex plus -1ex minus -.2ex}{1.5ex plus .2ex}{\normalfont\normalsize\bfseries}}
\newcommand{\ContentsLine}[4]{%
  \begingroup
  \parindent\z@ \leftskip#1\relax \rightskip3em \parfillskip-3em
  \advance\leftskip#2\relax \noindent\hskip-#2\relax
  \def\numberline##1{\hb@xt@#2{##1\hfil}}%
  #3\nobreak\hfill\nobreak\hb@xt@2em{\hfil#4}\par
  \endgroup}
\def\l@section#1#2{\addpenalty{-250}\addvspace{.87em}%
  \begingroup\bfseries\ContentsLine{0pt}{1.5em}{#1}{#2}\endgroup\nobreak}
\def\l@subsection#1#2{\ContentsLine{1.5em}{2.3em}{#1}{#2}}
\newcommand{\PreprintContents}{%
  \pagenumbering{roman}%
  \pdfbookmark[1]{Contents}{contents}%
  \vspace*{.1em}\hrule height .45pt
  \vspace{1.15em}%
  {\noindent\large\bfseries Contents\par}%
  \@starttoc{toc}%
  \nobreak\vspace{1.2em}\hrule height .45pt
  \ifnum\value{page}=1\relax\clearpage\else\vspace{1.25em}\fi
  \pagenumbering{arabic}}
\newcommand{\PreprintTitle}{%
  \thispagestyle{empty}%
  \vspace*{.09\paperheight}%
  {\raggedright\sffamily\bfseries\fontsize{17.28}{22}\selectfont
   \noindent Chiral primary growth and
   Virasoro symmetry in two dimensions\par}%
  \vspace{2.7em}\hrule height 1.4pt
  \ifx\AuthorNames\@empty\else
    \vspace{2.5em}%
    {\noindent\sffamily\bfseries\AuthorNames\par}%
  \fi
  \ifx\AuthorAffiliations\@empty\else
    \vspace{.7em}%
    {\small\itshape\raggedright\leftskip=.9em\noindent\AuthorAffiliations\par}%
  \fi
  \ifx\AuthorEmail\@empty\else
    \vspace{.7em}%
    {\small\leftskip=.9em\noindent
     \llap{$^{*}$\,}Corresponding author:~%
     \href{mailto:\AuthorEmail}{\texttt{\expandafter\detokenize\expandafter{\AuthorEmail}}}\par}%
  \fi
  \ifx\AuthorNames\@empty\vspace{2em}\fi
  \vspace{3.2em}}
\makeatother
\newcommand{\bmhead}[1]{\par\medskip\noindent\textbf{#1.}\enspace\ignorespaces}
\AddToHook{env/thebibliography/begin}{\small\setlength{\labelsep}{.65em}}
\AddToHook{env/thebibliography/before}{\pdfbookmark[1]{References}{references}}

\theoremstyle{plain}
\newtheorem{theorem}{Theorem}[section]
\newtheorem{lemma}[theorem]{Lemma}
\newtheorem{proposition}[theorem]{Proposition}
\newtheorem{corollary}[theorem]{Corollary}
\theoremstyle{remark}
\newtheorem{remark}[theorem]{Remark}
\theoremstyle{definition}

\numberwithin{equation}{section}

\newcommand{\Vir}{\mathrm{Vir}}
\newcommand{\ccur}{c_{\rm cur}}
\newcommand{\Prim}{\mathcal P}
\newcommand{\Fp}{\mathbb F_p}
\newcommand{\pp}{\mathrm{pp}}
\newcommand{\dd}{\,\mathrm d}

\newcommand{\pr}{\mathfrak p}
\DeclareMathOperator{\Tr}{Tr}
\DeclareMathOperator{\supp}{supp}
\DeclareMathOperator{\rank}{rank}
\DeclareMathOperator{\adj}{adj}
\newcommand{\arx}[1]{\href{https://arxiv.org/abs/#1}{\mbox{\texttt{arXiv:#1}}}}
\newcommand{\secref}[1]{Section~\ref{#1}}

\begin{document}
\PreprintTitle
\noindent\textsc{Abstract:} How sparse can the spectrum of holomorphic Virasoro primaries be in a two-dimensional conformal field theory? We consider compact unitary bosonic theories with $c_L=c_R=c>1$. Let $M(L)$ count holomorphic Virasoro primaries of weight $0<h\le L$, with multiplicity. We prove that the existence of even one such primary implies $M(L)=\exp(\Gamma\sqrt L+o(\sqrt L))$ with $\Gamma>0$. Consequently, the stress tensor generates the entire holomorphic algebra if and only if the holomorphic trace has the same leading high-temperature exponent as the Virasoro vacuum character. Although the primaries counted by $M(L)$ have negative spin in the convention $J=\bar h-h$, their growth rate can be read off from the spectrum at large positive spin. At each fixed positive integer $J$, we count Virasoro primaries with left conformal weight $h\le H$, including those of zero twist. The threshold in $H$ for Cardy-order growth is $a_*=(c-1)/24-\Gamma^2/(16\pi^2)$, where we set $\Gamma=0$ in the absence of holomorphic primary currents. For fixed $H>a_*$, the count is of Cardy order at every sufficiently large $J$, without averaging over spin. For $H<a_*$, it is negligible on the same scale. We also derive a computable positive lower bound on $\Gamma$ in terms of $c$ and the weight of the lowest-weight holomorphic primary current. Our proof combines modular invariance on the torus with locality on the sphere and requires neither a positive twist gap nor finite generation of the chiral algebra.
\par
\clearpage
\PreprintContents

\section{Introduction}\label{sec:intro}

In a two-dimensional conformal field theory (CFT), the modes of the holomorphic stress tensor generate the Virasoro algebra. Acting on the vacuum with these modes produces an infinite family of holomorphic fields. Suppose we find one holomorphic field outside this family. How many more must there be, even after we count each Virasoro family only once?

The characters alone leave room for a surprisingly sparse answer. At central charge $c>1$, adding a single Virasoro highest-weight module (a Verma module) of weight $s>0$ multiplies the vacuum character at inverse temperature $\beta$ by $1+e^{-\beta s}/(1-e^{-\beta})$. This changes infinitely many degeneracies, yet adds only $O(\log(1/\beta))$ to the logarithm of the trace. The leading term, of order $1/\beta$, is unchanged. Any finite collection of extra modules has the same property.

We show that locality and modular invariance rule out this possibility. One extra holomorphic Virasoro primary, which we call a \emph{current}, forces the number of such primaries up to weight $L$ to grow exponentially in $\sqrt L$. This remains true however high the first current lies.

The question is motivated by the search for a compact unitary CFT with $c>1$ in which the stress tensor generates the entire chiral algebra on each side. We call this property \emph{Virasoro purity}, specifying a side when we impose it on one side only. Two familiar examples illustrate the difficulty. In a compact free boson the oscillator state $a_{-1}|0\rangle$ belongs to the Heisenberg vacuum module but is a Virasoro primary of weight one \cite{Ginsparg}. Taking products raises $c$ while retaining these currents. Liouville theory has Virasoro symmetry alone, but its Hilbert space is a continuous direct integral of Virasoro representations \cite{Teschner}. The challenge is to combine purity with a discrete spectrum and a normalizable vacuum.

Recent searches approach this problem from several directions. Perturbation theory in coupled minimal models tracks which currents cease to be holomorphic at an infrared fixed point \cite{AB,ABII}. Coupled anyon chains provide a lattice candidate \cite{AR}. Numerical modular bootstrap studies constrain spectra with and without currents \cite{CLY,BLS}, although modular invariant solutions without a vacuum can complicate the interpretation of the bounds \cite{FRvR}. Using the boundary bootstrap, Maz\'a\v{c} and Zheng \cite{MZ} identified seventeen candidate bulk theories. For one of them, $\mathrm{T}_2$, their assumptions on the low-lying spectrum exclude primary currents through spin~31.

A finite search can disprove purity by finding a current. How can one exclude a current far beyond the last spin examined? Our results give two ways to test all spins at once, provided one has asymptotic information about the spectrum. 

The first test uses only holomorphic states. Their right conformal weight vanishes, $\bar h=0$, and we probe large left weight $h$ by raising the temperature. The growth forced by one extra current is large enough to change the leading term in the logarithm of the trace. Comparing this term with the vacuum contribution therefore decides left Virasoro purity. 

The second test probes a different part of the spectrum. Keep $h$ bounded and take $\bar h$ large. Modular invariance relates the number of primaries in this region to the growth of the holomorphic sector. Pal and Qiao \cite[Section~3 of the arXiv version]{PQ} anticipated a shift in the large-spin threshold for a sufficiently dense tower of currents. We show that even \emph{one} extra current forces such a shift and determine its size from the cumulative growth rate.

\subsection{Setting and statements}

We consider a local unitary bosonic CFT with $c_L=c_R=c>1$, integral spin, a unique vacuum and a modular invariant torus partition function. Compactness means a discrete spectrum with finitely many states below each energy cutoff. We assume convergence of the trace at every positive temperature. On the sphere we use the state--operator correspondence, radial conjugation, convergent operator products and mutual locality \cite{BPZ,PRER}. In particular, a holomorphic insertion in a correlator of local fields is single valued away from the other insertions. We make no parity assumption.

\bmhead{Chiral primaries and their descendants}
Write $h$ and $\bar h$ for the eigenvalues of $L_0$ and $\bar L_0$. Let $\Prim_{h,\bar h}$ be the space of states of these weights annihilated by all positive modes of both Virasoro algebras. We count states with multiplicity. In the left chiral algebra $\mathcal A_L$ the primary multiplicities and their cumulative count are
\begin{equation}\label{eq:basic}
 p_h=\dim\Prim_{h,0}\quad(h>0),\qquad p_0=0,\qquad
 M(L)=\sum_{0<h\le L}p_h.
\end{equation}
Unitarity makes every field with $\bar h=0$ holomorphic, and integral spin then makes $h$ an integer. Setting $p_0=0$ removes the identity. In the opposite orientation we use the term current for a primary with $h=0$ and $\bar h>0$. A primary formed as a composite of other fields contributes to $M(L)$ just as an independent generator does. The stress tensor and its Virasoro composites lie in the vacuum module and contribute nothing. Thus $M(L)$ vanishes identically precisely when $\mathcal A_L=\Vir_c$.

A thermal trace counts a different set of states. It includes the identity and every descendant in every holomorphic module. With no vacuum energy subtraction, define
\begin{equation}\label{eq:cur}
 D(\beta)=\Tr_{\bar L_0=0}e^{-\beta L_0},\qquad
 \ccur=\frac6{\pi^2}\lim_{\beta\downarrow0}\beta\log D(\beta).
\end{equation}
Following \cite{ABGH}, we call $\ccur$ the \emph{current central charge}. The normalization is chosen so that the vacuum module alone gives $\ccur=1$ for every $c>1$. Indeed, its trace is $\prod_{n\ge2}(1-e^{-n\beta})^{-1}$, whose logarithm has leading term $\pi^2/(6\beta)$. The nontrivial question is whether equality can persist when other modules are present.

\begin{theorem}[Growth of the chiral spectrum]\label{th:growth}
The limit in \eqref{eq:cur} exists and $1\le \ccur\le c$. Moreover,
\begin{equation}\label{eq:main}
 \mathcal A_L=\Vir_c \quad\Longleftrightarrow\quad \ccur=1 .
\end{equation}
If there is even one current, then
\begin{equation}\label{eq:rate}
 \lim_{L\to\infty}\frac{\log M(L)}{\sqrt L}
 =2\pi\sqrt{\frac{\ccur-1}{6}}>0 .
\end{equation}
\end{theorem}

Write $\Gamma$ for the rate in \eqref{eq:rate}, with $\Gamma=0$ when there are no currents. The excess $\ccur-1$ thus measures the growth of primary families after the universal contribution of their descendants has been removed.

\bmhead{The count at fixed spin}
Our sign convention is $J=\bar h-h$. A left current of weight $s$ has spin $-s$. To detect it in the other orientation we take $J>0$ and count simultaneous primaries along the line $\bar h=h+J$ from $h=0$ to $h=H$. Set
\begin{equation}\label{eq:spin}
 A=\frac{c-1}{24},\qquad
 C_J=\sqrt{2J}\,e^{-4\pi\sqrt{AJ}},\qquad
 N_J(H)=\sum_{0\le h\le H}\dim\Prim_{h,h+J}.
\end{equation}
The endpoint $h=0$ counts right currents, so $N_J(0)=\dim\Prim_{0,J}$. Away from this endpoint $h$ need not be an integer. Since the twist is $h+\bar h-|J|=2h$ for $J>0$, a cutoff at $H$ includes twists up to and including $2H$.

\begin{center}
\small
\begin{tabular*}{\linewidth}{@{\extracolsep{\fill}}lll@{}}
\toprule
Quantity & States counted & Limit taken \\
\specialrule{\lightrulewidth}{\aboverulesep}{\belowrulesep}
$M(L)$ & Left primary currents, $0<h\le L$ & $L\to\infty$ \\
$D(\beta)$ & All states with $\bar h=0$, weighted by $e^{-\beta h}$ & $\beta\downarrow0$ \\
$N_J(H)$ & Primaries at $\bar h=h+J$, $0\le h\le H$ & $J\to\infty$ at fixed $H$ \\
\bottomrule
\end{tabular*}
\end{center}

The number $A$ is the threshold in $h$ predicted by the Virasoro vacuum. The factor $C_J$ divides out the reference growth $e^{4\pi\sqrt{AJ}}/\sqrt{2J}$. We say that a count is of \emph{Cardy order} when the normalized count is bounded above and bounded away from zero for every sufficiently large integer $J$. There is no averaging over spin.

\begin{theorem}[Closed threshold at fixed spin]\label{th:threshold}
If $\mathcal A_L=\Vir_c$, then $C_JN_J(A)\to0$. Under the same purity assumption, for every fixed $\epsilon>0$,
\begin{equation}\label{eq:density}
 \lim_{J\to\infty} C_JN_J(A+\epsilon)=
 \sqrt2\int_0^\epsilon
 \frac{\cosh(4\pi\sqrt{Ax})-\cos(4\pi\sqrt{(1-A)x})}{\sqrt{x}}\,dx ,
\end{equation}
with the cosine continued to imaginary argument for $A>1$. As $\epsilon\downarrow0$ the right side is
$(16\sqrt2\,\pi^2/3)\epsilon^{3/2}+O_c(\epsilon^{5/2})$.
If $\mathcal A_L\ne\Vir_c$, then
\begin{equation}\label{eq:closed}
 0<\liminf_{J\to\infty} C_JN_J(A)
 \le\limsup_{J\to\infty} C_JN_J(A)<\infty .
\end{equation}
\end{theorem}

The cutoff $A$ depends only on $c$. In a pure left sector the count up to and including $A$ is negligible on the Cardy scale. Just above $A$ it reaches that scale, with $x=h-A$ in \eqref{eq:density}. In the presence of a current, \eqref{eq:closed} already gives Cardy order at $A$. Thus even a subsequence along which $C_JN_J(A)\to0$ establishes left purity. Exchanging $h$ and $\bar h$ tests the other side.

\bmhead{The displacement of the edge}
Varying $H$ lets us locate the onset of Cardy-order counts. We denote the actual edge by $a_*$ and reserve $A$ for the vacuum prediction.

\begin{corollary}[The edge at the Cardy scale]\label{cor:edge}
Set $a_*=(c-\ccur)/24$. For every fixed $H\ge0$,
\begin{equation}\label{eq:cutoffs}
\begin{aligned}
 H<a_*&\quad\Longrightarrow\quad C_JN_J(H)\longrightarrow0,\\
 H>a_*&\quad\Longrightarrow\quad
 0<\liminf_{J\to\infty} C_JN_J(H)
 \le\limsup_{J\to\infty} C_JN_J(H)<\infty .
\end{aligned}
\end{equation}
The second conclusion holds also for the count in any bounded interval containing a neighborhood of $a_*$ in $[0,\infty)$. In particular,
\begin{equation}\label{eq:displacement}
 A-a_*=\frac{\ccur-1}{24}
 =\frac{1}{16\pi^2}\lim_{L\to\infty}\frac{\log^2(1+M(L))}{L}.
\end{equation}
If a current exists, then for every fixed $0<\delta<A-a_*$,
\begin{equation}\label{eq:below}
 \log N_J(A-\delta)
 =4\pi\sqrt{AJ}-\tfrac12\log(2J)+O(1).
\end{equation}
\end{corollary}

In particular, \eqref{eq:displacement} reads $A-a_*=\Gamma^2/(16\pi^2)$. A measurement of the edge therefore determines the chiral growth rate. For any cutoff strictly between $a_*$ and $A$, the first two terms on the right of \eqref{eq:below} sum to $\log(C_J^{-1})$. The cutoff can affect the bounded remainder.

On a cylinder of circumference $2\pi$, the energy is $\mathcal E=h+\bar h-c/12$. Since $\mathcal E-J=2h-c/12$, the edge for primaries in this energy variable is $2a_*-c/12=-\ccur/12$. In a pure sector it is $-1/12$, independently of $c$.

The edge $a_*$ is an infimum of cutoffs giving Cardy-order counts. There may be states below it. If a nonzero fraction of the normalized count concentrates at $a_*$ as $J$ grows, the strict inequalities in \eqref{eq:cutoffs} do not determine how much of this mass lies at or below the cutoff. We resolve the endpoint when $a_*=0$ and also in the pure case, where $a_*=A$.

\bmhead{The role of zero twist}
Can right currents at $h=0$ account for the entire count in \eqref{eq:below}? This is possible only if $a_*=0$. The next result gives a condition under which a fixed interval separated from zero must itself contribute at Cardy order.

\begin{corollary}[A window of strictly positive twists]\label{cor:window}
Suppose $\mathcal A_L\ne\Vir_c$. If $C_Jp_J\to0$, then for every $a_*<H<A$ there is a fixed $0<h_0<H$ such that
\begin{equation}\label{eq:window}
 \log\!\left(\sum_{h_0\le h\le H}\dim\Prim_{h,h+J}\right)
 =4\pi\sqrt{AJ}-\tfrac12\log(2J)+O(1).
\end{equation}
The hypothesis $C_Jp_J\to0$ holds in particular if the current central charge in either orientation is strictly less than $c$. If $C_Jp_J$ does not tend to zero, then there is a constant $d_\infty>0$ such that
\[
 \dim\Prim_{J,0}\sim \dim\Prim_{0,J}\sim d_\infty/C_J .
\]
\end{corollary}

Why does the hypothesis involve the \emph{left} multiplicity $p_J$ when $N_J(0)$ counts \emph{right} currents? Proposition~\ref{prop:zero} shows that $C_Jp_J$ and $C_JN_J(0)$ have the same limit $d_\infty$, even without parity symmetry. The examples in \secref{sec:edgeexamples} have the same edge $a_*=0$. In one example $d_\infty=0$ and positive twists supply the signal. In the other $d_\infty>0$ and there are no strictly positive twists below $2A$.

\bmhead{A bound from the first current}
Theorem~\ref{th:growth} gives $\Gamma>0$ separately for each theory with a current. Could $\Gamma$ approach zero along a family of theories? The next theorem prevents this if the first current stays at bounded weight and $c$ stays bounded away from one.

\begin{theorem}[The first current and the chiral entropy]\label{th:quant}
Suppose a current exists and let $s=\min\{h>0:p_h>0\}$. There is a computable sequence of positive rational numbers $\varepsilon_s$ such that for all $c>1$,
\begin{equation}\label{eq:quniform}
 \ccur-1\ \ge\ \min\{c-1,\varepsilon_s\}.
\end{equation}
One may take $\varepsilon_1=1$ and $\varepsilon_2=1/2$. For each $s\ge3$ there is an effectively computable finite set $E_s\subset(31,\infty)$ of real algebraic numbers such that
\begin{equation}\label{eq:qexplicit}
 \ccur-1\ \ge\ \min\{c-1,1/(125s)\}\qquad(c\notin E_s).
\end{equation}
In addition to $1<c\le31$, the explicit bound holds throughout $1<c\le37$ for $5\le s\le11$ and $1<c\le3s+1$ for $s\ge12$. All assertions hold separately in either orientation.
\end{theorem}

The two bounds have different uses. Equation~\eqref{eq:quniform} holds at every central charge, and a single algorithm returns $\varepsilon_s$ for any given $s$. Equation~\eqref{eq:qexplicit} supplies a closed expression outside a finite set. Membership in $E_s$ identifies a candidate exception to that expression. It does not establish a violation of the bound.

For example, take $s=2$ and $1<c\le3/2$. The lower bound gives $\ccur-1\ge c-1$, while Theorem~\ref{th:growth} gives $\ccur\le c$. Hence $\ccur=c$ and the edge reaches $a_*=0$. In general put $b_s(c)=\min\{c-1,\varepsilon_s\}$, using the stronger explicit value where available. Equations~\eqref{eq:rate} and \eqref{eq:displacement} give
\begin{equation}\label{eq:qphysical}
 \lim_{L\to\infty}\frac{\log M(L)}{\sqrt L}
 \ge 2\pi\sqrt{b_s(c)/6},\qquad
 A-a_*\ge b_s(c)/24 .
\end{equation}
In the range of \eqref{eq:qexplicit}, \eqref{eq:below} therefore holds for every fixed $0<\delta<\min\{A,1/(3000s)\}$. The strict upper bound avoids placing the cutoff on a possible atom at the edge. Theorem~\ref{th:quant} gives no estimate of the spin at which these asymptotics set in.

\subsection{Relation to previous work}

\bmhead{Counting currents and counting generators}
Asplund, Bernamonti, Galli and Hartman \cite{ABGH} used the growth of the entire chiral sector to study entanglement scrambling. Their current central charge quantifies this growth. We use the thermal definition \eqref{eq:cur}, prove existence of its limit and ask what its smallest possible value tells us about the chiral algebra.

For a freely generated chiral algebra with finitely many bosonic generators, the vacuum character gives a simple answer. Each generator of weight $s$ contributes a factor $\prod_{n\ge s}(1-e^{-n\beta})^{-1}$ and hence one unit to $\ccur$. A single generator already produces many composite states. Relations among those states can change the leading exponential rate, as in the $\mathcal W_N$ minimal models \cite{BS,CHM}. How much growth must survive arbitrary null relations?

One approach to purity would be to bound the weight of the first extra strong generator, a field that cannot be built from lower-weight fields by derivatives and normally ordered products. Antunes, Gon\c{c}alves and Lage \cite{AGL} conjecture an upper bound of eight for generic, deformable bosonic chiral algebras. Theorem~\ref{th:growth} instead constrains the total number of Virasoro primary families. It applies even when the generators and their relations are unknown.

\bmhead{From high energy to large spin}
Cardy's argument relates the high-temperature partition function to the density of states \cite{Cardy}. Tauberian results make this relation precise for counts in high-energy intervals \cite{MuZ} and in a regime where both conformal weights grow \cite{PS}. Our limit keeps one weight bounded. In the modularly transformed channel every state with $\bar h=0$ survives this limit.

In this lightcone regime Benjamin, Ooguri, Shao and Wang \cite{BOSW} analyzed the density induced by the dual vacuum. Under a positive twist gap, Pal, Qiao and Rychkov \cite{PQR} proved that there are primaries with $h\to A$ and $\bar h\to\infty$. Such accumulation locates a sequence of states. A count at fixed spin asks how many states occur in an interval at \emph{each} sufficiently large $J$.

\bmhead{What changes when currents are allowed}
Requiring all nonidentity Virasoro primaries to have twist bounded away from zero would exclude the currents we wish to detect. In the presence of higher-spin symmetry, Afkhami-Jeddi et al.~\cite{Higher} already identified the scale $(c-\ccur)/24$. Section~3 of the arXiv version of \cite{PQ} considers how different growth laws for the current multiplicities affect the modular lightcone limit.

For a sparse tower, the bound $p_j\le N_0\exp(a j^b)$ with $0\le b<1/2$ in Conjecture~3.2 of \cite{PQ} implies $\log(1+M(L))=o(\sqrt L)$ by summation. The intermediate growth $p_j\sim\exp(\sqrt j/\log j)$ in their Remark~3.4 has the same consequence while escaping every such bound. Theorem~\ref{th:growth} excludes both behaviors for a nonempty current spectrum under our local CFT assumptions. The conjectured double-lightcone estimates for general partition functions remain a separate question.

For a dense tower of the form $p_j=f(j)\exp(4\pi a\sqrt j)$, Pal and Qiao anticipated a shift to $h=A-a^2$ in their equations~(3.21)--(3.22). When $\log f(j)=o(\sqrt j)$, summation gives $\Gamma=4\pi a$, so \eqref{eq:displacement} reproduces the predicted shift. Our use of $M(L)$ allows irregular multiplicities at individual weights. The resulting threshold specifies where the count reaches Cardy order. Isolated states may occur below it.

For the fixed-spin analysis we adapt the method of Pal, Qiao and van Rees \cite{PQvR}. With a positive twist gap, they control windows in $h$ that shrink as $J$ grows, without averaging over $J$. We keep the Laplace parameter conjugate to $h$ fixed. This gives results for fixed windows while allowing both currents and arbitrarily small positive twists. Proposition~\ref{prop:zero} treats the singleton $h=0$ separately.

\subsection{Strategy}

\bmhead{What the torus determines}
Section~\ref{sec:thermal} uses the two temperatures of the torus to obtain a limiting distribution of $h$ at fixed large spin. Its lower edge determines $\ccur$, and hence the cumulative growth rate. This calculation already proves the spectral consequences of $\ccur>1$. The main logical step left is the converse in \eqref{eq:main}. When $\ccur=1$ the torus gives only $M(L)=O(\sqrt L)$. We must show that $M$ vanishes identically.

To see the difficulty, take integer $A>1$ and formally add one primary at $A$ and two at each $A+j^2$, $j=1,2,\ldots$. The count grows as $\sqrt L$. Poisson summation shows that the limiting transform passes the required positivity test (see the end of \secref{sec:fourier}). This test alone says nothing about the existence of a modular invariant completion. It motivates an independent use of locality.

\bmhead{What the sphere adds}
A holomorphic current mode preserves $\bar h$ and shifts $h$ by an integer. Maz\'a\v{c} and Zheng \cite{MZ} use this fact and crossing with two current insertions to test gaps in a proposed low-lying spectrum. Our spectrum may have no such gaps. We can instead compare dimensions. If a primary space has larger dimension than the sum of the dimensions of a finite list of target spaces, some nonzero vector must have zero projection into every target under the corresponding modes. We can then test its four-point function by crossing, with no estimate on individual operator product expansion (OPE) coefficients.

For $1<c\le25$, the thermal inequality and crossing of the first current suffice. Appendix~\ref{app:low} gives this shorter proof, and Appendix~\ref{app:cert} explains how to verify the finite calculation independently.

For $c>25$, suppose for contradiction that a left current exists but $\ccur=1$. Section~\ref{sec:sphere} forces the current weights to be unbounded. Section~\ref{sec:fourier} then forces a positive mass at $h=A$ in the limiting distribution and restricts its other atoms at integer offsets from $A$. Such a mass could in principle come entirely from weights approaching $A$. Sections~\ref{sec:kac} and~\ref{sec:rank} use a moving pole of the Virasoro blocks to show that sufficiently many states must occur \emph{exactly} at $A$. A second argument, using reduction modulo a prime, bounds the ranks of their couplings. An estimate on one block excludes the last possible channel.

\bmhead{Why the quantitative result needs a further argument}
Proving $\ccur>1$ for each theory with a left current still leaves open the possibility that $\ccur$ approaches one along a sequence of such theories. Appendix~\ref{app:quant} controls such sequences by bounding the trace at finite temperature. If $c>31$ and the rate is too small at fixed first weight, many even weights must be absent. Crossing then confines $c$ to a finite set of algebraic numbers. At each candidate charge, summing rank inequalities with a second temperature gives tests on finitely many values of the trace. A covering argument ensures that the search for a positive bound terminates.

\section{The chiral trace and the large-spin measure}\label{sec:thermal}

We relate the high-temperature behavior of $D(\beta)$ to the large-spin behavior of $C_JN_J(H)$. We first remove right Virasoro descendants. The resulting limiting measure $\nu$ in $h$ has Laplace transform $Y(t)$. For large $t$, this function probes the chiral trace at high temperature, with $\beta=4\pi^2/t$. Removing left descendants as well gives the limiting measure $\rho$ for simultaneous primaries. Its Laplace transform is $\phi(t)Y(t)+d_\infty e^{-t}$, as shown in \eqref{eq:rholimit}.

\subsection{Existence of the thermal rate}

Introduce independent inverse temperatures $T,U$ for the left and right weights and write $Z(T,U)=\Tr e^{-T L_0-U\bar L_0}$. We use a prime for the modular transform, $T'=4\pi^2/T$ and $U'=4\pi^2/U$. The trace converges absolutely and locally uniformly for $\Re T,\Re U>0$. Since $Z$ omits the two vacuum energy shifts, modular invariance takes the form
\begin{equation}\label{eq:S}
 Z(T,U)=e^{c(T'+U'-T-U)/24}Z(T',U').
\end{equation}
We will need \eqref{eq:S} even when $T$ and $U$ are independent complex numbers. To extend the identity from $U=\overline T$, write $T=x+iy$ and $U=x-iy$. Near a physical point both sides are holomorphic in complex $x,y$ and agree for real $x,y$. The one-variable identity theorem applied successively to $x$ and $y$ gives local equality, which extends throughout the connected domain.

Keep the left inverse temperature $T=t>0$ fixed and send the right inverse temperature $U=4\pi^2/y$ to zero. In the transformed channel $T'=\beta=4\pi^2/t$ stays fixed and $U'=y$ tends to infinity. This isolates precisely the states with $\bar h=0$. Removing the universal right-sector exponential from \eqref{eq:S} gives
\begin{equation}\label{eq:Y}
 Y(t):= e^{c(\beta-t)/24}D(\beta)
 =\lim_{y\to\infty}e^{c(4\pi^2/y-y)/24}Z(t,4\pi^2/y).
\end{equation}
Dominated convergence justifies the projection in the transformed channel, even if positive right weights approach zero. In the original channel the expression inside the limit is a positive Laplace transform in $t$ for each $y$. Thus $Y$ is nonincreasing and log-convex. These properties will control the high-temperature limit of $D$.

\bmhead{Removing the universal descendants}
Let $\phi(t)=\prod_{n\ge1}(1-e^{-nt})$ for $\Re t>0$. A full Verma module with highest weight $h$ contributes $e^{-th}/\phi(t)$ to a chiral trace. Multiplication by $\phi$ therefore leaves just its highest weight. The vacuum requires one correction, which will recur throughout the proof.

To check that this is the only correction, recall the Kac determinant \cite{FQS,Yanagida}. Parametrize $c>1$ by $c=13+6(t_0+t_0^{-1})$, where $0<t_0\le1$ or $t_0=e^{i\theta}$ with $0<\theta<\pi$. Here $t_0$ is a charge parameter. The determinant roots in the highest weight are
\[
 h_{r,l}=A-\frac{(rt_0+l)^2}{4t_0},\qquad r,l\ge1.
\]
For real $t_0$ the roots are nonpositive. For nonreal $t_0$ the imaginary part is $-(r^2-l^2)\sin\theta/4$ and $h_{r,r}=(1-r^2)A$. Thus every unitary module of strictly positive highest weight is a full Verma module.

At zero the only root is $(1,1)$, corresponding to $L_{-1}|0\rangle=0$. At level $n\ge1$ its multiplicity in the determinant is the partition number of $n-1$. The independent ordered monomials ending in $L_{-1}$ in the vacuum Verma module already account for this many null states. Since nullity is at most the order of vanishing of the determinant, the vacuum quotient removes exactly this tower. The resulting primary generating function is
\begin{equation}\label{eq:P}
\begin{aligned}
 P(\beta)&=\phi(\beta)D(\beta)=1-e^{-\beta}+\sum_{h>0}p_he^{-\beta h}\\
 &=\sum_{h\ge0}a_he^{-\beta h},
 \qquad a_h=p_h+\delta_{h0}-\delta_{h1}.
\end{aligned}
\end{equation}
The two vacuum terms encode the identity and the missing level-one tower. In particular, $a_1=p_1-1$ can be negative even though all $p_h$ are nonnegative. We will keep the vacuum terms together when using positivity.

\bmhead{Measuring growth relative to the vacuum}
The vacuum contribution to $Y(t)$ decays as $e^{-At}$ up to powers of $t$. We remove this exponential by defining $F(t)=e^{At}Y(t)$. The modular transformation of the Dedekind eta function gives
\begin{equation}\label{eq:F}
 F(t):=e^{At}Y(t)
 =e^{c\beta/24-t/24}D(\beta)
 =\sqrt{\frac{2\pi}{t}}\,e^{A\beta}\frac{P(\beta)}{\phi(t)}.
\end{equation}
Since $\log F=At+\log Y$, its derivative is nondecreasing and bounded above by $A$. The vacuum term $1-e^{-\beta}$ in $P$ gives $F(t)\gtrsim_c t^{-3/2}$ at large $t$, so the limiting derivative cannot be negative. It equals the limiting slope of $\log F$. Using $\beta t=4\pi^2$ in \eqref{eq:F}, we obtain
\begin{equation}\label{eq:ell}
 \ell:=\lim_{t\to\infty}(\log F)'(t)
 =\lim_{t\to\infty}\frac{\log F(t)}t\in[0,A],
 \qquad \ccur=1+24\ell .
\end{equation}
This proves existence of the limit in \eqref{eq:cur}. Proposition~\ref{prop:fixed} will identify $\ell$ with the displacement $A-a_*$. The case $\ell=0$ has an additional consequence. The nondecreasing derivative of $\log F$ then has limit zero, so $F$ is nonincreasing. Equation~\eqref{eq:F} gives $P(\beta)=O(\beta^{-1/2})$. Since every weight up to $L$ enters the sum at $\beta=1/L$ with a factor at least $e^{-1}$, we have $M(L)\le eP(1/L)=O(\sqrt L)$.

\begin{proposition}\label{prop:rate}
The limit of $\log(1+M(L))/\sqrt L$ equals $2\pi\sqrt{(\ccur-1)/6}$.
\end{proposition}
\begin{proof}
The preceding polynomial bound settles the case $\ell=0$. Otherwise put $\gamma=\pi^2(\ccur-1)/6>0$ and $S(\beta)=\sum_{h>0}p_he^{-\beta h}$. By \eqref{eq:F}, $\beta\log S(\beta)\to\gamma$. We will show that the corresponding cumulative rate is $\Gamma=2\sqrt\gamma$.

For the upper bound, $M(L)\le e^{\beta L}S(\beta)$ for any $\beta>0$. Choosing $\beta=\sqrt{\gamma/L}$ balances the two leading terms $\beta L$ and $\gamma/\beta$ in its logarithm and gives $\limsup_{L\to\infty}\log M(L)/\sqrt L\le 2\sqrt\gamma$.

For the lower bound, give weight $h$ probability $p_he^{-\beta h}/S(\beta)$. We show that $\beta^2h$ concentrates near $\gamma$. Fix $0<\delta<\gamma$. To bound the probabilities of $\beta^2h\ge\gamma+\delta$ and $\beta^2h\le\gamma-\delta$, apply the exponential Markov inequality using $S((1-u)\beta)$ and $S((1+u)\beta)$, respectively, with $0<u<1$. Taking logarithms, multiplying by $\beta$ and taking the upper limit as $\beta\downarrow0$ gives the respective upper bounds
\[
 u\left(\frac{\gamma u}{1-u}-\delta\right),
 \qquad u\left(\frac{\gamma u}{1+u}-\delta\right),
\]
Both are negative for small $u$. Thus the interval $\gamma-\delta<\beta^2h<\gamma+\delta$ carries probability $1-o(1)$. Choose $\beta=\sqrt{(\gamma+\delta)/L}$ so that this interval lies below the cutoff. Undoing the Boltzmann weight on it gives
$M(L)\ge(1-o(1))e^{\beta^{-1}(\gamma-\delta)}S(\beta)$.
After division of the logarithm by $\sqrt L$, the lower limit is at least $(2\gamma-\delta)/\sqrt{\gamma+\delta}$. Sending $\delta\downarrow0$ gives the matching bound.
\end{proof}

\subsection{One integer spin at a time}

We now keep $t$ fixed and let the integer spin $J$ grow. To recover the primary count $N_J(H)$ we remove descendants one side at a time. We use two measures on $[0,\infty)$, each assigning mass $C_J$ per state at its left weight $h$.

The measure $\nu_J$ counts states of weights $(h,h+J)$ that are primary on the right and may be descendants on the left. The measure $\rho_J$ counts only simultaneous primaries, so $\rho_J([0,H])=C_JN_J(H)$. We start with $\nu_J$ because its Laplace transform picks out a single spin directly from the torus trace.

Here and below, vague convergence means convergence against continuous functions of compact support, including functions nonzero at the origin. For a compact set $K$ it gives $\limsup_J\nu_J(K)\le\nu(K)$, and for a relatively compact open set $O$ it gives $\liminf_J\nu_J(O)\ge\nu(O)$. Thus the mass of a bounded interval converges whenever its boundary in $[0,\infty)$ has zero limiting mass.

\begin{proposition}\label{prop:fixed}
For each $t>0$,
\begin{equation}\label{eq:fixed}
 \int e^{-th}\dd\nu_J(h)\longrightarrow Y(t).
\end{equation}
The measures converge vaguely to a positive measure $\nu$ with this Laplace transform and
\begin{equation}\label{eq:edge}
 a_*:=\inf\supp\nu=A-\ell=\frac{c-\ccur}{24}.
\end{equation}
\end{proposition}
\begin{proof}
\emph{Selecting the spin.}
Set $U=u+i\theta$ and $T=t-U$, with $0<u<t/2$. A state contributes $e^{-Th-U\bar h}=e^{-th}e^{-U(\bar h-h)}$. Fourier projection in $\theta$ therefore fixes $\bar h-h$ while retaining the Laplace weight in $h$.

Multiplication by $\phi(U)$ removes right descendants. For a right vacuum the extra term $-e^{-U}$ has spin $1-h\le1$ and cannot enter the large positive spins of interest. For $J\ge2$ the unnormalized transform $C_J^{-1}\int e^{-th}\dd\nu_J(h)$ is therefore
\[
 \frac1{2\pi}\int_{-\pi}^{\pi} e^{JU}\phi(U)Z(T,U)\dd\theta .
\]
Integral spin makes the integrand periodic. Set $B=4\pi^2A$. By \eqref{eq:S} and the eta transformation,
\begin{equation}\label{eq:arc}
 \phi(U)Z(T,U)=
 \sqrt{\frac{2\pi}{U}}\,
 e^{B/U+U/24+c(T'-t)/24}\phi(U')Z(T',U'),
\end{equation}
with the square root positive on the real axis. The dominant exponential in the integral is $e^{JU+B/U}$. Its exponent is stationary at $U=u=\sqrt{B/J}$ and there equals $2B/u=4\pi\sqrt{AJ}$. We henceforth choose this $u$ and take $J$ large enough that $u<t/2$.

\emph{Controlling the rest of the contour.}
As $\theta$ varies, $\Re T'$ stays in a compact subinterval of $(0,\infty)$ with lower endpoint $\beta_0$. Write $x=\Re U'=4\pi^2u/(u^2+\theta^2)$. To preserve the primary growth rate in the estimate, we remove the right descendants \emph{before} taking the absolute value. This gives
\begin{equation}\label{eq:bound}
 |\phi(U')Z(T',U')|\le 2D(\beta_0)+\phi(x)Z(\beta_0,x)
 \le K_t(1+x^{-1/2})e^{B/x}.
\end{equation}
Indeed the nonvacuum right modules have positive primary coefficients, and the right vacuum factor has modulus at most two. For $x\ge1$ the real trace is bounded. For $x<1$ use \eqref{eq:arc} again at the real temperatures $\beta_0,x$, replacing their sum $t$ there by $\beta_0+x$.

For $u\le|\theta|\le\pi$ we have $x\gtrsim u$ and
$\Re(B/U)\le B/(2u)$, $B/x\le B/(4u)+Bu/(4\pi^2)$. Relative to the saddle scale $u e^{2B/u}$, the contribution of this arc is $O_t(u^{-2}e^{-B/(4u)})$.

\emph{The saddle and the normalization.}
For $|\theta|\le u$ use the Gaussian width $\theta=u^{3/2}v$. The exponent satisfies the exact identity
\[
 JU+B/U-2B/u=-\frac{Bv^2}{1+i\sqrt{u}\,v}.
\]
The exponential of the right side has modulus at most $e^{-Bv^2/2}$. For fixed $v$, $T'\to\beta=4\pi^2/t$ and $x\to\infty$, so $\phi(U')Z(T',U')\to D(\beta)$. This is where one might expect to need a twist gap. In fact a fixed positive-temperature trace dominates the sum even when positive right weights accumulate at zero.

After extracting $\sqrt{2\pi/u}$ from \eqref{eq:arc}, the other prefactors are uniformly bounded on this arc. The Gaussian integral, including this factor and the integration measure, gives $u/\sqrt{2B}=1/\sqrt{2J}$. Together with $e^{2B/u}$ it produces exactly $C_J^{-1}$. The remaining factor is $e^{c(\beta-t)/24}D(\beta)=Y(t)$, proving \eqref{eq:fixed}.

\emph{Reading off the edge.}
The transforms give local boundedness of the measures, and the integral above $R$ is bounded by $e^{-tR/2}\int e^{-th/2}\dd\nu_J(h)$. Thus every vague subsequential limit has transform $Y$. Weighting by $e^{-th}$ at one fixed $t>0$ gives a finite measure, so uniqueness of the Laplace transform gives a unique limit $\nu$.

The decay of $Y(t)$ at large $t$ measures the lower edge $a=\inf\supp\nu$. For $t\ge1$, the bound $h\ge a$ gives $Y(t)\le e^{-(t-1)a}Y(1)$. Conversely, for any $\epsilon>0$, the interval $[a,a+\epsilon]$ has positive mass. Keeping only this interval in the integral gives $Y(t)\ge e^{-t(a+\epsilon)}\nu([a,a+\epsilon])$. Hence $-t^{-1}\log Y(t)\to a$. Since $Y(t)=e^{-At}F(t)$, \eqref{eq:ell} gives $a=A-\ell$, proving \eqref{eq:edge}.
\end{proof}

\subsection{The count at zero weight}

A sequence of states with $h$ tending to zero can produce an atom at zero in a limiting measure. Vague convergence alone cannot tell us how many states have $h=0$ exactly. This distinction matters because such states are the right currents counted by $N_J(0)$.

We now label the orientation by the chiral trace used in \eqref{eq:Y}. Write $D_L=D$, $Y_L=Y$ and $\nu_L=\nu$. Interchanging left and right defines $D_R,Y_R,\nu_R$. Likewise put $P_i(\beta)=\phi(\beta)D_i(\beta)$ for $i=L,R$. At weight $j>0$ the primary multiplicities are $p_j^L=p_j$ and $p_j^R=\dim\Prim_{0,j}$. In particular, it is $p_J^R$ that enters $\nu_J(\{0\})=C_Jp_J^R$ in the original orientation.

\begin{proposition}[Chiral primaries at a single weight]\label{prop:zero}
The two orientations have a common limit even without parity symmetry.
\begin{equation}\label{eq:point}
 \lim_{J\to\infty}C_Jp_J^L
 =\lim_{J\to\infty}C_Jp_J^R
 =\nu_L(\{0\})=\nu_R(\{0\})=:d_\infty .
\end{equation}
In particular $C_JN_J(0)\to d_\infty$. For either orientation $i=L,R$,
\[
 d_\infty=\lim_{\beta\downarrow0}e^{-\pi^2c/(6\beta)}D_i(\beta).
\]
\end{proposition}
\begin{proof}
First we show that the two limiting measures assign the same mass to zero. With $y'=4\pi^2/y$ and similarly for the other inverse temperatures, modular invariance for $t,y>0$ gives
\[
 e^{c(y'-y)/24}Z(t,y')=e^{c(t'-t)/24}Z(t',y).
\]
The first expression is nonincreasing in $t$ and the second is nonincreasing in $y$. Thus both iterated limits as $t,y\to\infty$ equal their common infimum. Taking $y$ first gives $\lim_{t\to\infty}Y_L(t)$, while taking $t$ first gives $\lim_{y\to\infty}Y_R(y)$. These are the masses at zero by dominated convergence. Equation~\eqref{eq:Y} also gives the formula in terms of $D_i$.

It remains to recover the multiplicities at each integer weight. We will repeat the Fourier argument of Proposition~\ref{prop:fixed}, now for the chiral trace alone. The estimate that replaces \eqref{eq:bound} must account for the level-one subtraction in the vacuum character. For $\Re w=x>0$, the Laplace representation of $Y_i(w)$ extends from real $w$ by holomorphy. We claim
\begin{equation}\label{eq:pointbound}
 |\phi(w)Y_i(w)|\le\phi(x)Y_i(x)+2d_\infty e^{-x}.
\end{equation}
Consider $i=R$. At finite $y>0$ set
\[
 K_y(w)=e^{c(y'-y)/24}\phi(w)Z(y',w)+e^{-w}Y_L(y).
\]
The right vacuum contributes $(1-e^{-w})Y_L(y)$ to the first term. Thus the second term cancels its negative part exactly. Every other right module contributes a positive multiple of $e^{-w\bar h}$ with $\bar h>0$. Hence $K_y$ is the Laplace transform of a positive measure and $|K_y(w)|\le K_y(x)$. By \eqref{eq:S},
\[
 e^{c(y'-y)/24}Z(y',w)=e^{c(w'-w)/24}Z(y,w')\longrightarrow Y_R(w),
\]
where dominated convergence applies since $\Re w'>0$. Using also $Y_L(y)\to d_\infty$ and passing to the limit at fixed $w$ gives
\[
 \big|\phi(w)Y_R(w)+d_\infty e^{-w}\big|
 \le \phi(x)Y_R(x)+d_\infty e^{-x}.
\]
The triangle inequality proves \eqref{eq:pointbound}. Exchanging left and right gives the other orientation.

By \eqref{eq:F} the right side of \eqref{eq:pointbound} is at most $K(1+x^{-1/2})e^{B/x}$, with $B=4\pi^2 A$. Indeed at small $x$ the expression $P_i(4\pi^2/x)$ stays bounded, and at large $x$ use monotonicity of $Y_i$. As $x\to\infty$, uniformly in $\Im w$,
\[
 |Y_i(w)-d_\infty|\le Y_i(x)-d_\infty,\qquad
 |\phi(w)-1|\le\prod_{n\ge1}(1+e^{-nx})-1 .
\]
Both bounds tend to zero.

For $J\ge2$, the coefficient of $e^{-JU}$ in $\phi(U)D_i(U)$ is $p_J^i$. The eta transformation gives the exact identity
\[
 \phi(U)D_i(U)=\sqrt{\frac{2\pi}{U}}\,
 e^{B/U-AU}\phi(U')Y_i(U').
\]
Extract the coefficient on $U=u+i\theta$, $u=\sqrt{B/J}$, as in Proposition~\ref{prop:fixed}. On $u\le|\theta|\le\pi$ the same bound applies by \eqref{eq:pointbound} with $w=U'$. On $|\theta|\le u$ we have $\Re U'\ge2\pi^2/u$, so $e^{-AU}\phi(U')Y_i(U')$ converges uniformly to $d_\infty$. The Gaussian integration therefore gives $C_Jp_J^i=d_\infty+o(1)$, including when $d_\infty=0$.
\end{proof}

When $d_\infty=0$, \eqref{eq:point} says only that both multiplicities are $o(C_J^{-1})$. Their ratio can even diverge. In \secref{sec:asymmetric} it grows as $(6J)^{1/4}$.

\subsection{Removing the other descendants}

We now pass from $\nu_J$ to $\rho_J$. For the lower edge we need only one fact. A left descendant of level $k\ge1$ raises $h$ by $k$ and leaves $\bar h$ unchanged. Its parent therefore has spin $J+k$ and left weight $h-k$. Writing $p_{\rm part}(k)$ for the number of partitions of $k$, we obtain
\[
 0\le (\nu_J-\rho_J)([0,H])
 \le \sum_{1\le k\le H}p_{\rm part}(k)\frac{C_J}{C_{J+k}}
                 \nu_{J+k}([0,H-k]).
\]
For fixed $k$, $C_J/C_{J+k}\to1$. If $H<a_*+1$, every term on the right samples weights strictly below $a_*$, so the compact-set upper bound makes the entire finite sum tend to zero. Thus descendants cannot change the lower edge.

For $0\le H<a_*$, already $\nu_J([0,H])\to0$. For a bounded interval $I$ containing a neighborhood of $a_*$, choose $0<\eta<1$ such that $U_*=(a_*-\eta,a_*+\eta)\cap[0,\infty)\subset I$. Then
\[
 0<\nu(U_*)\le\liminf_J\rho_J(I)
 \le\limsup_J\rho_J(I)\le\nu(\overline I)<\infty.
\]
The lower bound follows from the relatively open set $U_*$ and the preceding estimate at $H=a_*+\eta$. This proves \eqref{eq:cutoffs}, including the case $a_*=0$, by taking $I=[0,H]$ for $H>a_*$. Equation~\eqref{eq:displacement} follows from Proposition~\ref{prop:rate}. When $\ell>0$, taking $H=A$ proves \eqref{eq:closed}, and taking $H=A-\delta>a_*$ proves \eqref{eq:below}. It remains to show that a current implies $\ell>0$.

To go beyond the first unit of left weight above the edge we need the full primary measure. Write $r_k$ for the coefficient of $q^k$ in $\prod_{j\ge1}(1-q^j)$, $\tau_k$ for translation of a measure to the right by $k$, and $\delta_x$ for a unit point mass at $x$. Multiplication by the Euler product now shifts both the weight and the spin index, giving the exact identity
\begin{equation}\label{eq:euler}
 \rho_J-C_Jp^R_{J+1}\delta_1=
 \sum_{k\ge0}r_k\frac{C_J}{C_{J+k}}\tau_k\nu_{J+k}.
\end{equation}
The correction on the left comes from the vacuum character. Euler inversion leaves a primary at weight zero together with a spurious negative term at weight one, since the vacuum has no level-one descendant. The parent of this term has spin $J+1$. On every compact set the sum on the right is finite. By Proposition~\ref{prop:zero}, $C_Jp^R_{J+1}\to d_\infty$. Thus $\rho_J$ converges vaguely to a positive measure $\rho$ with
\begin{equation}\label{eq:rholimit}
 \rho=\sum_{k\ge0}r_k\tau_k\nu+d_\infty\delta_1,\qquad
 \int e^{-th}\dd\rho(h)=\phi(t)Y(t)+d_\infty e^{-t}.
\end{equation}
The series in the transform is absolutely convergent since $\sum |r_k|e^{-tk}<\infty$. If $a_*>0$, then $d_\infty=0$ by \eqref{eq:edge}. In all cases $\rho$ and $\nu$ agree below $a_*+1$. In particular $\inf\supp\rho=a_*$. When $\nu(\{a_*\})=0$ the compact-set bound also gives $C_JN_J(a_*)\to0$.

We can now prove Corollary~\ref{cor:window}, subject only to showing that a current implies $\ell>0$. By Proposition~\ref{prop:zero} the hypothesis is exactly $d_\infty=0$. This holds if either limiting measure has positive lower edge. When $d_\infty>0$, the two pointwise asymptotics follow immediately from \eqref{eq:point}.

Suppose $d_\infty=0$ and $a_*<H<A$. Two facts enter separately. The support condition $\inf\supp\rho=a_*$ gives $\rho([0,H))>0$. Equations~\eqref{eq:point} and \eqref{eq:rholimit} give $\rho(\{0\})=\nu(\{0\})=d_\infty=0$, even when $a_*=0$. Thus $\rho((0,H))>0$. By continuity from below, some $0<h_0<H$ satisfies $\rho((h_0,H))>0$. Vague convergence then gives
\[
 0<\rho((h_0,H))\le\liminf_J\rho_J([h_0,H])
 \le\limsup_J\rho_J([h_0,H])\le\rho([h_0,H])<\infty .
\]
Taking logarithms proves \eqref{eq:window}. In particular $h_0$ is independent of spin even when $a_*=0$.

\subsection{The borderline thermal exponent}

Suppose now that $\ell=0$. Then $a_*=A>0$ and $d_\infty=0$. Shift the origin to the edge by setting $x=h-A$ and let $\sigma$ be the resulting translate of $\rho$. Equation~\eqref{eq:rholimit} gives
\begin{equation}\label{eq:G}
 G(t):=\int_0^\infty e^{-tx}\dd\sigma(x)=\phi(t)F(t)
 =\sqrt{\frac{2\pi}{t}}\,e^{A\beta}P(\beta).
\end{equation}
The left side of \eqref{eq:G} is nonincreasing in $t$ because $\sigma$ is positive and supported on $x\ge0$. On the right, $t=4\pi^2/\beta$ reverses the direction of monotonicity. Thus $\sqrt{\beta}\,e^{A\beta}P(\beta)$ is nondecreasing in $\beta$. Differentiating gives the thermal inequality used in Appendix~\ref{app:low}.
\begin{equation}\label{eq:thermaltest}
 \sum_{h\ge0} a_h\big(\beta(h-A)-\tfrac12\big)e^{-\beta h}\le0
 \qquad(\beta>0).
\end{equation}

In the pure Virasoro case \eqref{eq:P} immediately gives $\ccur=1$. The Gaussian integral
\[
 \int_0^\infty e^{-tx}\frac{\cos(4\pi\sqrt{yx})}{\sqrt{x}}\dd x
 =\sqrt{\frac{\pi}{t}}e^{-4\pi^2y/t}
\]
holds for real $y$ by analytic continuation. In the pure case $P(\beta)=1-e^{-\beta}$. In \eqref{eq:G} the identity contributes the term with $y=-A$, giving the hyperbolic cosine in \eqref{eq:density}. Subtracting the contribution of the null submodule generated by $L_{-1}|0\rangle$ gives the term with $y=1-A$. The resulting measure in $x=h-A$ has a density and no atom at zero. Thus the closed counts at $H=A$ and $H=A+\epsilon$ follow by vague convergence. The difference in the numerator starts at $8\pi^2x$, giving the stated $\epsilon^{3/2}$ behavior.

The remaining implication is the central one. Can $\ell=0$ hold when a current is present? Appendix~\ref{app:low} rules this out for $1<c\le25$. In Sections~\ref{sec:sphere}--\ref{sec:rank} we assume $c>25$, $\ell=0$ and at least one current, and derive a contradiction.

\section{Sphere locality and individual blocks}\label{sec:sphere}

Suppose that the current spectrum is nonempty but $\ccur=1$, with $c>25$. We now ask how a current can act on the states counted by $\rho_J$. We will compare two expansions of a four-point function. In one channel the identity fixes the leading singularity. In the other, each family that contributes requires a nonzero coupling between two primary spaces. Locality relates the two expansions through a rational function whose numerator has bounded degree.

\subsection{Mixed four-point functions}

In the sphere argument $H$ denotes the actual left weight of an external primary. It played the role of a cutoff in $N_J(H)$. Here $s$ is the weight of the current we choose, which need not be the lightest one.

Choose a unit holomorphic primary $W$ of weight $s>0$ with $W_j^\dagger=W_{-j}$ in the convention $W(z)=\sum_j W_j z^{-s-j}$. Radial conjugation gives a real form on the primary space, so this choice is possible. For a unit simultaneous primary $V$ of weights $(H,\bar H)$ let
\begin{equation}\label{eq:mixed}
 \mathcal F_V(z)=z^s\langle V^\dagger(\infty) W(1)W(z)V(0)\rangle.
\end{equation}
The factor $z^s$ makes the power of $z$ record the change in left weight. The mode $W_{-n}$ maps $V$ to a state of weights $(H+n,\bar H)$ that is still primary on the right, since $W_{-n}$ commutes with the right Virasoro algebra. Thus even as $\bar H$ grows, the possible left weights lie in $H+\mathbb Z$.

Locality makes \eqref{eq:mixed} meromorphic on the sphere, with poles only at the insertion points. For any integer $B_0\ge H$ we have
\begin{equation}\label{eq:rational}
 \mathcal F_V(z)=\frac{P_V(z)}{(1-z)^{2s}},\qquad
 P_V(z)=\sum_{j=-B_0}^{2s+B_0} u_jz^j,\qquad P_V(1)=1 .
\end{equation}
For $|z|<1$, insertion of a complete set gives $\mathcal F_V=\sum_n\|W_{-n}V\|^2z^n$. For $|z|>1$, commuting the two identical local insertions gives the same series with $z^{-n}$ in place of $z^n$. In either case $H+n\ge0$ for each nonzero term. This bounds the pole orders at zero and infinity by $B_0$ independently of $\bar H$. At $z=1$ the identity in the $WW$ OPE gives a pole of order $2s$ with coefficient one. Uniqueness of the vacuum excludes any other contribution of the same order. Multiplying by $(1-z)^{2s}$ therefore leaves the Laurent polynomial in \eqref{eq:rational}, normalized by $P_V(1)=1$.

A state at left weight $H+n$ may itself be a descendant. To isolate the primary couplings, write $B_K^{s,H}(z)=1+\sum_{j\ge1}B_{K,j}^{s,H}z^j$ for the left Virasoro block of intermediate weight $K$, with the leading power removed. Let $\Pi_{\mathcal U}$ denote orthogonal projection onto $\mathcal U$. Grouping states into Virasoro families gives
\begin{equation}\label{eq:exp}
 \mathcal F_V(z)=\sum_{n\ge -B_0} b_n z^n B_{H+n}^{s,H}(z),\qquad
 b_n=\|\Pi_{\Prim_{H+n,\bar H}} W_{-n}V\|^2 .
\end{equation}
Thus $b_n$ measures only the projection onto primaries at $K=H+n$. Their descendants contribute at powers $z^{n+j}$ with $j>0$. We omit channels with $K<0$. For an ordered monomial $L_{-j_1}\cdots L_{-j_m}|K\rangle$ at level $j=\sum_i j_i$, the Ward vector and the block coefficient are
\begin{equation}\label{eq:ward}
 v_{(j_1,\ldots,j_m)}(K)
 =\prod_{i=1}^m\left(K-H+j_i s+\sum_{a>i}j_a\right),\qquad
 B_{K,j}^{s,H}=v^T G_j(K)^{-1}v .
\end{equation}
Here $G_j(K)$ is the level-$j$ Gram matrix in a partition basis. At $K=0$ we work in the vacuum quotient. Commuting positive Virasoro modes through $W$ using $[L_j,W(z)]=z^j(z\partial_z+(j+1)s)W(z)$ expresses each descendant overlap as the primary coupling times the corresponding component of $v$. Contracting these overlaps with the inverse Gram matrix gives \eqref{eq:exp}--\eqref{eq:ward}. In particular, a vanishing primary projection removes the entire family. We use the bilinear expression $v^T G_j(K)^{-1}v$ when analytically continuing the weights.

For example, let $n_0$ be the first index with $b_{n_0}>0$ and suppose $K=H+n_0>0$. At the next power of $z$, the level-one descendant of this channel contributes $b_{n_0}(K-H+s)^2/(2K)$ by \eqref{eq:ward}. Subtracting this from $\|W_{-(n_0+1)}V\|^2$ gives $b_{n_0+1}$. The full mode norm can therefore be positive even when no new primary couples at this weight.

The vacuum channel deserves a separate check. A left weight-zero top $u$ could couple only if $H$ is integral. Since $L_{-1}u=0$, commuting $L_1$ through $W_{H-1}$ gives $(s-H)\langle u,W_H V\rangle=0$. Thus a nonzero coupling requires $H=s$. The argument applies to each copy of each top, since an orthonormal choice of tops gives orthogonal descendant modules.

Suppose we try to realize \eqref{eq:rational} with some primary weights missing. Each missing weight forces a linear constraint on the coefficients $u_j$. The following observation shows that if such a pattern is inconsistent, finitely many modes already witness the inconsistency.

\begin{lemma}[Finite truncation]\label{lem:linear}
Fix a finite range of numerator powers as in \eqref{eq:rational}. Requiring specified $b_n$ to vanish, together with a linear normalization, gives an affine linear system in the numerator coefficients. If it is inconsistent, a finite truncation is inconsistent. Over the field $\mathbb{C}(H)$, inconsistency implies that one such fixed truncation is inconsistent for all but finitely many specializations of $H$ where its blocks are regular.
\end{lemma}
\begin{proof}
At order $z^n$ in \eqref{eq:exp}, the only new unknown is $b_n$, with coefficient one. Subtracting the descendants of earlier primaries therefore determines $b_n$ as a linear function of the $u_j$. Since there are only finitely many $u_j$, the augmented rows have a finite basis. Hence any inconsistency already occurs at finite order.

Over $\mathbb{C}(H)$, inconsistency gives a nonzero augmented minor of order one greater than the coefficient rank, while all coefficient minors of that order vanish identically. Excluding the finitely many zeros and poles of the finite test preserves this rank difference.
\end{proof}

\subsection{A coherent-state estimate}

We will use the following estimate twice, first to find a current above $A$ and then to exclude the one channel left open by the arithmetic argument. The auxiliary free fields in the proof serve only to estimate a Virasoro block. The CFT itself need not contain a free sector.

\begin{lemma}\label{lem:block}
Suppose $c\ge4$. Let $k,p$ be real three-vectors with
\[
 |k|^2=2K_0,\qquad |p|^2=2s,\qquad p\cdot k=K_0+s-H.
\]
Rotate $p$ about an axis containing $k$, with squared transverse radius $\gamma>0$. For $k=0$ choose any such axis. For each fixed integer $m\ge0$ and $0<z<1$,
\begin{equation}\label{eq:blockbound}
\begin{aligned}
 0&\le (1-z)^{2s}\frac{(\gamma/2)^m}{m!}\,z^m B_{K_0+m}^{s,H}(z)\\
  &\le\int_0^{2\pi}e^{-\gamma|\log(1-z)|(1-\cos\theta)}
             \cos(m\theta)\frac{\dd\theta}{2\pi}.
\end{aligned}
\end{equation}
In particular $(1-z)^{2s} B_{K_0+m}^{s,H}(z)\to0$ as $z\uparrow1$.
\end{lemma}

\begin{proof}
The idea is to realize the block as the squared norm of a projection. We can then bound it by the norm of the full vector, which is elementary to compute. Take three Heisenberg Fock spaces with momentum vector $k$ and tensor them with a unitary Virasoro vacuum representation of charge $c-3\ge1$. The diagonal Virasoro algebra has charge $c$, and the unit top $|k\rangle$ has weight $K_0$. Write $a_{-j}$ for the vector of the three creation modes and $p_\theta$ for the rotated vector. For $0<r<1$ set
\[
\begin{aligned}
 U_\theta(r)&=\exp\left(\sum_{j\ge1}\frac{r^j}{j}p_\theta\cdot a_{-j}\right)|k\rangle,\\
 U_m(r)&=\int_0^{2\pi}e^{-im\theta}U_\theta(r)\frac{\dd\theta}{2\pi}.
\end{aligned}
\]
Write $X$ for the exponent. From $[L_j,a_n]=-n a_{j+n}$ and the Heisenberg relations we obtain, for $j>0$,
\[
 [L_j,X]=\sum_{a\ge1}r^a p_\theta\cdot a_{j-a},\qquad
 \tfrac12[[L_j,X],X]=(j-1)s r^j .
\]
The second expression is scalar. In the first commutator the terms with $a>j$ yield $r^j r\partial_r X$, the term $a=j$ yields $r^j p\cdot k$ on the top, and those with $a<j$ annihilate it. Working first at each level, we find
\[
 L_j U_m=r^j(r\partial_r+K_0-H+js)U_m .
\]
The coefficient of $r^d$ has angular harmonics of order at most $d$. In transverse coordinates the leading term is $r^m w_m$, where
\[
 w_m=\frac{(\sqrt\gamma/2)^m}{m!}
       (a^1_{-1}-i a^2_{-1})^m|k\rangle,\qquad
 \|w_m\|^2=\frac{(\gamma/2)^m}{m!}.
\]
The Ward equation shows that $w_m$ is primary. Project level by level onto its Virasoro module. The projection commutes with the modes by unitarity. Factoring out $r^m$ gives the Ward relations underlying \eqref{eq:ward} at intermediate weight $K_0+m$. The solution in the irreducible module is unique, since a first difference would be a positive-level singular vector.

In the module with normalized top $w_m/\|w_m\|$, the level-$j$ descendant overlaps are $\|w_m\|$ times the Ward vector, after removing $r^{m+j}$. The squared norm of the projection is therefore $\|w_m\|^2 z^m B_{K_0+m}^{s,H}(z)$ with $z=r^2$.

The full vectors have inner product
$\langle U_\varphi,U_\theta\rangle=(1-r^2)^{-p_\varphi\cdot p_\theta}$, finite for $r<1$. Substituting $p_\varphi\cdot p_\theta=2s-\gamma(1-\cos(\theta-\varphi))$ into $\|U_m\|^2$ and multiplying by $(1-z)^{2s}$ gives the integral in \eqref{eq:blockbound}. The integrand is bounded in absolute value by one and tends to zero for almost every angle as $z\uparrow1$. Dominated convergence proves the limit.
\end{proof}

Apply the lemma to the self-OPE by taking $V=W$, $H=s$, $K_0=0$ and $\gamma=2s$. The intermediate primary weights are nonnegative integers, so each can be used as $m$ in the lemma. If only finitely many occurred, multiplying \eqref{eq:exp} by $(1-z)^{2s}$ and sending $z\uparrow1$ would give zero, in contradiction with $P_W(1)=1$. This step uses only a finite sum of blocks.

Thus the weights with $p_h>0$ are unbounded. For the remainder of the proof at $c>25$ we choose a unit Hermitian current with $s>A$. This $s$ need not be the first current weight.

\section{The atomic spectrum forced by modular invariance}\label{sec:fourier}

Return to the limiting measure $\rho$ for simultaneous primaries. Under our assumptions $A>1$ and $\ccur=1$, its lower edge is $A$. Recall that $\sigma$ is the same measure in the shifted coordinate $x=h-A$. Its atom at $x=0$, if present, lies at twist $2A$. Using the unbounded sequence of current weights just obtained, we will prove that
\begin{equation}\label{eq:squares}
\begin{gathered}
 D_*:=\sigma(\{0\})>0,\\
 S:=\{n\in\mathbb{Z}_{\ge0}:\sigma(\{n\})>0\}
 \subseteq\{0\}\cup\bigcup_{j=1}^q d_j\{m^2:m\in\mathbb{N}\},
\end{gathered}
\end{equation}
for finitely many positive squarefree integers $d_j$, with $\mathbb{N}=\{1,2,\ldots\}$. The two lines of \eqref{eq:squares} play different roles. The first gives a positive mass at the edge. The second restricts where a mode of $W$ could carry that mass, since it shifts $h$ by an integer. Here $S$ is a set of offsets in the limiting large-spin spectrum. The earlier function $S(\beta)$ sums the multiplicities $p_h$ of currents in the opposite orientation.

\subsection{A Gaussian identity and the mass at zero}

To bring Fourier analysis to bear on the Laplace transform \eqref{eq:G}, split the mass at each $x$ equally between $u=\pm\sqrt{x}$ and call the resulting even measure $\mathcal T$. Then $e^{-\tau x}$ becomes a Gaussian in $u$. Put $\lambda_h=2\sqrt{h-A}$, using the positive imaginary root below $A$, and recall the coefficients $a_h$ of $P$ from \eqref{eq:P}. For each $\tau>0$,
\begin{equation}\label{eq:gauss}
 B_\tau(R):=\int e^{2\pi iRu-\tau u^2}\dd\mathcal T(u)
 =\sqrt{\frac{2\pi}{\tau}}\sum_{h\ge0}\frac{a_h}{2}
 \left(e^{-\pi^2(R-\lambda_h)^2/\tau}+e^{-\pi^2(R+\lambda_h)^2/\tau}\right).
\end{equation}
Both sides are entire in $R$, by Gaussian domination on the left and $M(L)=O(\sqrt L)$ on the right. They agree at zero by \eqref{eq:G}. On both sides the derivative of order $2j$ there is $(4\pi^2)^j\partial_\tau^j G(\tau)$ by the heat equation. Differentiation is justified locally uniformly for positive $\tau$. Odd derivatives vanish.

We first show that the real Gaussian centers in \eqref{eq:gauss} have bounded gaps. Record them, with multiplicities, in the measure
\[
 \mu=\sum_{h>A}p_h(\delta_{\lambda_h}+\delta_{-\lambda_h}).
\]
The finitely many terms $h\le A$ in \eqref{eq:gauss} decay as $R\to+\infty$. The other terms are positive, while the integral gives $|B_\tau(R)|\le B_\tau(0)$. At the center of any unit interval, each atom in the interval contributes at least a fixed positive multiple of its mass. Thus $\sup_y\mu([y,y+1])<\infty$. Integrality also gives $B_\tau(R)\ge d>0$ at sufficiently large points of $\supp\mu$. In contrast, summing the Gaussian tails over unit intervals shows that $B_\tau(R)\to0$ if $R$ and its distance to $\supp\mu$ both tend to infinity.

Suppose the positive support had unbounded gaps. Select successive gap right endpoints $R_j$ so that the gap ending at $R_j$ has length greater than $2R_{j-1}$ for $j>1$. For $j>k$, $R_j-R_k$ lies in that gap at distance at least $R_k$ from the support. Taking $R_1$ large makes $|B_\tau(R_j-R_k)|\le\eta<d^2/B_\tau(0)$ for all distinct pairs. Cauchy--Schwarz for $\sum_{j=1}^m e^{2\pi iR_j u}$ with the tilted measure gives
\[
 m^2d^2\le B_\tau(0)\big[m B_\tau(0)+m(m-1)\eta\big],
\]
which contradicts the choice of $\eta$ as $m\to\infty$. Since the positive centers are $2\sqrt{h-A}$, bounded gaps give $M(L)\gtrsim\sqrt L$. Thus $P(\beta)\ge e^{-1}M(1/\beta)$ grows at least as fast as $\beta^{-1/2}$. In \eqref{eq:G} this compensates for the factor $t^{-1/2}$ as $t=4\pi^2/\beta\to\infty$. The limit $D_*=\lim_{t\to\infty}G(t)$ is therefore positive.

We can sharpen the growth estimate for this hypothetical spectrum to $M(L)\sim 2\sqrt2 D_*\sqrt L$. Indeed $\sum p_he^{-\beta h}\sim D_*\sqrt{2\pi/\beta}$. The Laplace transforms of $L^{-1/2}\sum p_h\delta_{h/L}$ therefore converge to that of $\sqrt2 D_* x^{-1/2}\dd x$. The same compactness and tail argument as in Proposition~\ref{prop:fixed} gives convergence on $[0,1]$. This explains why a purely exponential estimate for the chiral trace leaves a borderline case.

\subsection{Isolating a pure point Fourier transform}

With the convention $e^{-2\pi iRu}$ for the Fourier kernel, the inverse transform of $e^{-\tau u^2}e^{-2\pi i\lambda u}$ is $\sqrt{\pi/\tau}\exp[-\pi^2(R-\lambda)^2/\tau]$, also for imaginary $\lambda$ by Gaussian domination. The part with real $\lambda_h>0$ is a convolution with the translation-bounded measure $\mu$. Since $a_h=p_h$ there by $A>1$, \eqref{eq:gauss} gives, in tempered distributions,
\begin{equation}\label{eq:tilt}
 e^{-\tau u^2}\widehat\mu=\sqrt2 e^{-\tau u^2}\mathcal T
 -2 e^{-\tau u^2}\sum_{h\le A}a_h\cos(2\pi\lambda_h u)\dd u.
\end{equation}
The right side is a finite signed measure. Its continuous part need not vanish. Translating $\mu$ multiplies this Fourier measure by a phase. We choose translations that make the continuous part tend weakly to zero while returning the phases at the atoms to one.

\begin{lemma}\label{lem:translate}
There exists a positive integer-valued point measure $\Lambda$, with uniformly bounded mass on unit intervals, such that
\begin{equation}\label{eq:limitcomb}
 \widehat\Lambda=\sqrt2\,\mathcal T_{\pp},
\end{equation}
where the subscript denotes the atomic part.
\end{lemma}
\begin{proof}
Let $m$ denote \eqref{eq:tilt} for one fixed $\tau$, and $m_{\rm c}$ its nonatomic part. For $g\in C_0(\mathbb{R})$,
\[
 \lim_{L\to\infty}\frac1L\int_0^L
 \left|\int e^{2\pi iRu}g(u)\dd m_{\rm c}(u)\right|^2\dd R=0 .
\]
Expand the square and use dominated convergence off the diagonal, which is null for the product of the total variations. Thus violations of any fixed tolerance for finitely many tests have density zero.

For finitely many atoms, the times when their phases return to a neighborhood of the identity have positive lower density. Indeed the phase flow has compact group closure. A finite cover by translates of a smaller identity neighborhood gives relatively dense returns, and continuity gives intervals of uniform length about the returns.

We can therefore choose an arbitrarily large return time outside the density-zero exceptional set for the nonatomic part. Taking successively more atoms and tests from a countable dense set in $C_0(\mathbb R)$, and decreasing the tolerance, gives $R_j\to+\infty$ such that $e^{2\pi iR_j u}m$ converges weak-star to $m_{\pp}$. Finite total variation controls the omitted atomic tail and the approximation of arbitrary tests.

The translates $\mu_j(E)=\mu(E+R_j)$ have a vaguely convergent subsequence by the unit-interval bound. Locally only a bounded number of unit atoms can occur, so the limit $\Lambda$ has integer multiplicities, including possible collisions. Summing Schwartz tails over unit intervals gives convergence in tempered distributions. Thus
$e^{-\tau u^2}\widehat\Lambda=\sqrt2 e^{-\tau u^2}\mathcal T_{\pp}$.
Divide by the Gaussian only on compactly supported tests. If $\psi$ is a nonnegative smooth compactly supported function at least one on $[-1,1]$, then
\[
 \sqrt2\,\mathcal T_{\pp}([a-1,a+1])
 \le\langle\widehat\Lambda,\psi(\cdot-a)\rangle
 \le\int|\widehat\psi|\dd\Lambda .
\]
The bound is uniform in $a$, so the equality also holds as tempered measures.
\end{proof}

\subsection{Integer multiplicities and square classes}

The measure $\Lambda$ has integer masses, a uniformly bounded number of atoms per unit interval and a positive Fourier transform. We now show how these three properties constrain its support to a finite union of translated lattices and isolated points. The result we need is related to Cohen's idempotent theorem \cite{Cohen} and the classification of discrete sets in the coset ring \cite{Favorov}. We give a direct proof for integer coefficients.

\begin{lemma}\label{lem:pd}
Let $m$ be an integer-valued positive definite function on the additive group $\mathbb{R}$. Suppose that its nonzero set has uniformly bounded cardinality in every unit interval. Then $m$ is a finite integer linear combination of indicators of cosets of discrete subgroups, allowing the trivial subgroup.
\end{lemma}

\begin{proof}
Use induction on the nonnegative integer $m(0)$. The case $m(0)=0$ follows from $|m(x)|\le m(0)$. The Gram construction on formal translates, quotienting null vectors and completing, gives unitaries $U_t$ and a vector $v$ with $m(t)=\langle U_t v,v\rangle$ and $\|v\|^2=m(0)$. No continuity of the representation is needed.

If the $U_t v$ with $m(t)\ne0$ give finitely many distinct vectors, $m$ is constant on cosets of the stabilizer of $v$ and supported on finitely many such cosets. The stabilizer is contained in the nonzero set, hence is discrete. Otherwise choose distinct orbit vectors $U_{t_j}v$ with a common nonzero integer coefficient $m(t_j)$. Pass to a weak limit $w$ along a subsequence, using the separable span of this sequence. We have $0<\|w\|^2<\|v\|^2$. Equality on the right would imply strong convergence, whereas distinct orbit vectors have squared distance at least two.

Now set
\[
 q(t)=\langle U_t w,w\rangle=\lim_j\lim_k m(t+t_j-t_k).
\]
The limits are successive. Pointwise limits preserve integrality and the uniform bound on the number of nonzero points in any unit interval, as one sees by testing finite subsets. Both $q$ and $m-q$ are positive definite. For the latter, if $B=\sum_i c_i U_{x_i}$, then
$\|Bw\|^2\le\liminf_j\|B U_{t_j}v\|^2=\|Bv\|^2$.
The difference also has a uniform bound on its support counts. Both values at zero are positive integers strictly smaller than $m(0)$, completing the induction.
\end{proof}

To apply the lemma, $m(x)=\Lambda(\{x\})$ is positive definite by \eqref{eq:limitcomb}. Indeed take $\theta=\eta*\widetilde\eta$ with $\eta$ smooth of compact support, $\|\eta\|_2=1$ and $\widetilde\eta(x)=\overline{\eta(-x)}$. The functions $\Lambda*\theta_\varepsilon$, with $\theta_\varepsilon(x)=\theta(x/\varepsilon)$, have positive Fourier measures and converge pointwise to $m$ since $\theta(0)=1$.

A nontrivial discrete subgroup of $\mathbb R$ is a lattice $a_i\mathbb Z$. Thus $\Lambda$ is a sum of finitely many weighted translates of lattice counting measures and a measure of finite support. The latter has a continuous Fourier density, which must vanish by \eqref{eq:limitcomb} and Poisson summation on each lattice. The atoms of $\mathcal T$ therefore lie in finitely many dual lattices $a_i^{-1}\mathbb{Z}$.

Returning to $x=u^2$, we find that the atoms of $\sigma$ lie at $a_i^{-2}j^2$. A lattice contributing a positive integer offset has rational $a_i^{-2}$. Write $a_i^{-2}=d(b/e)^2$ with $d$ a squarefree positive integer and $b/e$ in lowest terms. Integrality of $d(bj/e)^2$ forces $e\mid j$ by prime valuations. Thus each lattice contributes integer offsets in just one square class. This proves \eqref{eq:squares}. In particular $S$ has only $O(\sqrt L)$ elements up to $L$. The argument makes no assertion of periodicity for the original current spectrum.

\begin{remark}
For integer $A>1$, add to the vacuum a formal tower with $p_A=1$ and $p_{A+j^2}=2$ for $j\ge1$. By Poisson summation, its contribution to \eqref{eq:G} is $2^{-1/2}\sum_{m\in\mathbb{Z}}e^{-tm^2/4}$. This is the Laplace transform of a positive measure with an atom at $x=0$. The example tests only positivity of the limiting transform. It supplies neither a modular invariant partition function nor a local operator algebra.
\end{remark}

\section{Two obstructions from Virasoro singular vectors}\label{sec:kac}

The mass $D_*$ at $h=A$ raises two questions. Could it come entirely from weights approaching $A$? If states do occur at $A$, how many can couple to a given shifted weight $A+n$? In \secref{sec:rank} we will answer these questions by applying two tests to the block expansion \eqref{eq:exp}. The first varies the external weight $H$ near $A$. The second holds $H=A+n$ fixed and examines the coupling back to $A$.

Both tests use the degenerate weights familiar from Virasoro block recursion \cite{ZamRec,CCY}. In each test a single descendant coefficient would need a new primary at a missing weight to cancel its contribution. We first derive a polynomial identity that detects this coefficient even when degenerate weights can coincide.

\subsection{A cleared identity}

For $c>25$ use $0<t<1$, $b=\sqrt t$ and
\begin{equation}\label{eq:kacweights}
\begin{gathered}
 c=13+6(t+t^{-1}),\qquad A=\frac{(1+t)^2}{4t},\\
 h_{r,l}=A-\frac{(rt+l)^2}{4t},\quad r,l\ge1.
\end{gathered}
\end{equation}
Here $t$ parametrizes the central charge and is independent of the earlier temperature. In this section $x$ denotes the internal weight of the block. At level $n$ define
\[
 D_n(x)=\det G_n(x),\qquad Q_n(x)=v(x)^T\adj(G_n(x))v(x)
\]
in the full Verma module, suppressing the dependence of $Q_n$ on the external weights $s,H$. By \eqref{eq:ward}, $B_{x,n}^{s,H}=Q_n(x)/D_n(x)$ wherever $D_n(x)\ne0$. Keeping the numerator and denominator separate lets us test whether a zero of the Gram determinant survives as a pole of the block coefficient. In the partition basis we use the following form of the Kac determinant~\cite{Yanagida}.
\begin{equation}\label{eq:det}
 D_n(x)=
 \left[\prod_{\lambda\vdash n}\prod_{j\ge1}(2j)^{m_j(\lambda)}m_j(\lambda)!\right]
 \prod_{\substack{a,d\ge1\\ad\le n}}
 (x-h_{a,d})^{p_{\rm part}(n-ad)},
\end{equation}
where $m_j(\lambda)$ counts the parts equal to $j$ in the partition $\lambda$, and $p_{\rm part}(n-ad)$ is the partition number at the remaining level $n-ad$.

Fix $n=rl$ and $h_*=h_{r,l}$. Use the singular vector with coefficient one on $L_{-1}^{rl}$. Write $R_{r,l}$ for the derivative of its squared bilinear norm with respect to the internal weight and $\mathcal Y_{r,l}$ for its Ward pairing. The norm and projection formulas \cite{Yanagida,Kent,CCY} in our conventions are
\begin{equation}\label{eq:norm}
 R_{r,l}=2
 \prod_{\substack{1-r\le i\le r,\;1-l\le j\le l\\
 (i,j)\notin\{(0,0),(r,l)\}}}(ib+j/b),
\end{equation}
\begin{equation}\label{eq:fusion}
 \mathcal Y_{r,l}^2
 =\prod_{i,j}\left[(s-H-X_{ij}^2)^2+4(s-A)X_{ij}^2\right],
 \qquad X_{ij}=\frac{ib+j/b}{2}.
\end{equation}
In \eqref{eq:fusion}, $i=1-r,3-r,\ldots,r-1$ and $j=1-l,3-l,\ldots,l-1$. In both products $i$ and $j$ are integer indices, so $ib$ denotes $i$ times $b$. We use $\mathrm{i}$ for the imaginary unit.

To match conventions, the parameter in (1.13) of \cite{Yanagida} is $-1/t$. In (25)--(28) of \cite{Kent} the parameters are $-t$, $\lambda=-s$ and $\mu=h_*+s-H$. Indeed a negative mode $L_{-j}$ on a vector at level $a$ in that projection contributes $\mu+a+\lambda(1-j)=h_*-H+a+js$. Equivalently, pairing opposite indices in the square of (2.14) of \cite{CCY} gives \eqref{eq:fusion}.

For the sign in \eqref{eq:norm}, write $u=-1/t$ and $\sqrt{u}=\mathrm{i}/b$ in Theorem~1.2 of \cite{Yanagida}. The $4rl-2$ factors each give $-\mathrm{i}(ib-j/b)$, so their common phase contributes $-1$ in the product. Reverse $j$ on $|j|<l$ and reverse $i$ on the remaining edge $j=l$. On the latter edge the range of $i$ is $1-r,\ldots,r-1$, giving $2r-1$ additional minus signs. The omitted origin is fixed.

For the projection formula, take $\theta=b^{-1}$ and $(m,n)=(i/2,j/2)$ in Kent's notation and put $D=(b+b^{-1})/2$ and $M=(rb+l/b)/2$. The factors $A_{r,l}$ at opposite indices in (27) of \cite{Kent} read $M^2-(D\mp X_{ij})^2=-h_*\pm 2DX_{ij}-X_{ij}^2$. Inserting these in (28) gives the factor $(s-H-X_{ij}^2)^2+4(s-A)X_{ij}^2$ in \eqref{eq:fusion}.

Clearing the denominators in the residue formula leads to the identity
\begin{equation}\label{eq:cleared}
 R_{r,l}\,Q_n(h_*)=D_n'(h_*)\,\mathcal Y_{r,l}^2 .
\end{equation}
For generic $b$ the root is simple. If $w$ is the singular vector in the partition basis, $\adj G_n(h_*)=\kappa ww^T$ for some scalar $\kappa$. Jacobi's determinant formula and the Ward pairing give
\[
 D_n'(h_*)=\kappa w^T G_n'(h_*)w=\kappa R_{r,l},
 \qquad Q_n(h_*)=\kappa(v^Tw)^2=\kappa\mathcal Y_{r,l}^2 .
\]
Derivatives of the vector itself vanish from the norm derivative since $G_n(h_*)w=0$. This proves \eqref{eq:cleared} generically. After substitution both sides are Laurent polynomials in $b$ with polynomial dependence on the external weights. The identity therefore specializes even at collisions. This argument never divides by a norm after specialization.

In particular, if $D_n'(h_*)$ and $\mathcal Y_{r,l}^2$ are both nonzero, then $Q_n(h_*)\ne0$. We need simplicity only in the internal weight $x$ at one specified level. No uniform separation of Kac weights or simplicity in the charge parameter is required.

\subsection{An obstruction at variable external weight}

We first use only the fact that the complement of $S$ contains arbitrarily large integers. Treating $H$ as a variable lets us place a Kac pole at a degree where a new primary is missing. This tests a rational identity in $H$ and requires no family of CFTs with continuously varying weights.

\begin{lemma}\label{lem:moving}
Fix an integer $s>A$. Let $S\subseteq\mathbb Z_{\ge0}$ and suppose that $\mathbb Z_{\ge0}\setminus S$ is unbounded above. Then there is no polynomial $P(H,z)\in\mathbb{C}(H)[z]$ with $P(H,1)=1$ and formal expansion
\begin{equation}\label{eq:moving}
 \frac{P(H,z)}{(1-z)^{2s}}=\sum_{n\in S} b_n(H)z^n B_{H+n}^{s,H}(z).
\end{equation}
\end{lemma}

\begin{proof}
Let $n_0$ be the smallest index with $b_{n_0}\ne0$. Choose arbitrarily large $N$ with $n_0+N\notin S$ and put $H_0=h_{1,N}-n_0$. At $H=H_0$, the intermediate Verma module of the first nonzero channel has highest weight $h_{1,N}$ and a singular vector at level $N$. As $N$ varies the $H_0$ are distinct, so we can avoid the finitely many poles of the coefficients of $P$ and the zeros and poles of $b_{n_0}$.

Could another block have a pole at $H_0$ by the same total degree $n_0+N$? A block starting at $n_0+d$ would need a degenerate weight $H_0+n_0+d=h_{r,l}$ with $d+rl\le N$. For $d\ge0$, write $U=t+N$ and $u=rt+l$. Then
\[
 d=\frac{U^2-u^2}{4t},\qquad
 d+rl-N=(U-u)\left(\frac{U+u}{4t}-1\right)+(r-1)(l-t).
\]
For $N>3t$ the two terms on the right are nonnegative, since $u\le U$ and $l>t$. Their sum vanishes only for $u=U$ and $r=1$, hence $d=0$ and $l=N$. Thus the first channel has a simple Kac root at level $N$ and no other relevant determinant vanishes. At $H=H_0<0$ each factor of \eqref{eq:fusion} is strictly positive since $s>A$. Equation~\eqref{eq:cleared} then gives a nonzero numerator at the root.

Triangular inversion through degree $n_0+N-1$ uses only regular coefficients, so the intermediate $b_{n_0+d}$ with $0<d<N$ are regular there as well. At degree $n_0+N$ there is a single uncancelled pole, since the new top is missing. The left side is regular, a contradiction.
\end{proof}

\subsection{An obstruction at fixed external weight}

The preceding argument can leave isolated values of $H$ unresolved. To deal with a fixed physical weight $H=A+m$, we normalize the coefficient of the channel at $A$ to one and look for a denominator in that block that no other permitted channel can cancel. When $t$ is algebraic, the square classes in \eqref{eq:squares} allow us to choose a prime ideal $\pr$ above a rational prime $p$ such that each $k\in S$ with $0<k<p$ reduces to a square in $\Fp$. The first level $N$ at which $D_N(A)$ vanishes modulo $\pr$ satisfies $N<p$ and is a nonsquare modulo $p$.

\begin{lemma}\label{lem:fixed}
Let $S$ satisfy \eqref{eq:squares}, $m\in S$, $H=A+m$, and $s>A$ an integer with $H\ne s$. There is no complex polynomial $P$ satisfying
\begin{equation}\label{eq:fixedblock}
 \frac{P(z)}{(1-z)^{2s}}
 = B_A^{s,H}(z)+\sum_{\substack{k\in S\\k>0}} b_k z^k B_{A+k}^{s,H}(z).
\end{equation}
No condition at $z=1$ or sign condition on $b_k$ is needed.
\end{lemma}
\begin{proof}
\emph{Reduction of coefficients.}
All block coefficients belong to $\mathbb{Q}(t)$. The coefficients of $P$, together with $1$, span a finite-dimensional vector space over this field. By triangular inversion every $b_k$ lies in this same space. A linear projection to $\mathbb{Q}(t)$ fixing $1$ preserves every coefficient equation. We may thus assume a solution over $\mathbb{Q}(t)$ without imposing any arithmetic condition on physical OPE coefficients.

\emph{Choice of prime.}
Suppose first that $t$ is algebraic. In a finite Galois extension of $\mathbb{Q}$ containing
\[
 t,\ b,\ \sqrt{s-A},\ \sqrt{d_1},\ldots,\sqrt{d_q},\ \sqrt{-1}
\]
take the positive real choices of all real radicals. Chebotarev's theorem \cite{Chebotarev} gives infinitely many rational primes $p$ with an unramified prime $\pr$ above $p$ whose Frobenius is the chosen complex conjugation. We write $v_{\pr}$ for the corresponding valuation. An element is integral at $\pr$ if its valuation is nonnegative and a unit if its valuation is zero.

Exclude finitely many primes so $p>3$, all coefficients of $P$ are integral at $\pr$, and $b,t,t-1,s-A,s-H,d_1,\ldots,d_q$ are units there. No denominators of the infinite sequence $b_k$ are excluded in advance.

Frobenius acts on the residue field by raising to the $p$th power. It fixes the listed real elements, so their reductions belong to $\Fp$. It negates $\sqrt{-1}$, hence $p\equiv3\pmod4$. In $\Fp$ the elements $t$ and $s-A$ are therefore nonzero squares, as is each $k\in S$ with $0<k<p$ since $k=d_j a^2$ for some integer $a$.

Chebotarev gives a conjugacy class. Conjugating a prime above the same $p$ selects the desired representative. The residue field has degree two, since complex conjugation is nontrivial on $\sqrt{-1}$ and has order two. The nonsquare test below is in the prime subfield, which contains the reductions of all the indicated real radicals.

\emph{First vanishing of the Gram determinant modulo $\pr$.}
Define
\[
 N=\min\{rl:r,l\ge1,\ rt+l\equiv0\pmod{\pr}\}.
\]
Taking $r=1$ gives $N<p$. If two pairs realize the minimum, $-tr^2\equiv-tr'^2$ modulo $\pr$. Since all indices lie in $[1,p-1]$, the positive sign gives the same pair. The negative sign gives $r+r'=l+l'=p$. Equality of products then implies $r+l=p$ and $t\equiv1$, excluded above. There is only one minimizing pair $(r,l)$.

By \eqref{eq:kacweights}, $A\equiv h_{r,l}=h_*$ modulo $\pr$. In \eqref{eq:det} at level $N$ the numerical prefactor is a unit since $p> N$ is odd. Just one Kac factor vanishes at $A$ modulo $\pr$, with multiplicity $p_{\rm part}(0)=1$. Thus $D_N'(h_*)$ is a unit. Since $N=rl\equiv-tr^2$ is the negative of a nonzero square, we obtain
\begin{equation}\label{eq:missing}
 N\equiv-(br)^2\pmod{\pr},\qquad N\notin S .
\end{equation}
For $k\in S$ with $0<k<N$, any vanishing Kac factor at $A+k$ would require $(at+d)^2\equiv-4tk$, which is impossible because $-4tk$ is a nonsquare in $\Fp$. Hence the determinants there are units at all levels through $N-k$. At $A$ they are units below $N$ by minimality.

\emph{The numerator.}
Each factor of \eqref{eq:fusion} is a sum of two squares in $\Fp$,
\[
 (s-H-X^2)^2+(2\sqrt{s-A}\,X)^2 .
\]
Vanishing requires $X=0$ and $s=H$ in the prime field since $-1$ is a nonsquare. The latter is excluded. Equation~\eqref{eq:cleared} now has a unit on the right and two integral factors on the left. Thus $Q_N(h_*)$ is a unit. By \eqref{eq:ward}, the polynomials $Q_N,D_N$ have integral coefficients at $\pr$, since the Virasoro commutation relations involve only fixed denominators dividing powers of 12. Therefore
\[
 Q_N(A)\not\equiv0,\qquad D_N(A)\equiv0\pmod{\pr}.
\]
In characteristic zero, $D_N(A)\ne0$ because $A>0$. Thus the coefficient $B_{A,N}^{s,H}=Q_N(A)/D_N(A)$ is finite but has strictly negative valuation.

More explicitly, in the local ring write $D_N(x)=(x-h_*)U(x)$. Both $U(A)$ and $U(h_*)=D_N'(h_*)$ are units, since the root in the variable $x$ is simple after reduction. As $A-h_*=(rt+l)^2/(4t)$ and $Q_N(A)$ is a unit, we obtain the exact formula
\[
 v_{\pr}(B_{A,N}^{s,H})= -2v_{\pr}(rt+l)<0 .
\]

The left side of \eqref{eq:fixedblock} is integral coefficient by coefficient. Up to degree $N-1$ the block coefficients used are integral. Triangular inversion thus makes every $b_k$ needed through that degree integral. At degree $N$ the only nonintegral term comes from $B_A^{s,H}$, and \eqref{eq:missing} leaves no new top. This proves the contradiction.

\emph{Transcendental parameter.}
If $t$ is transcendental, the projected equations hold as rational function identities in an indeterminate $t$. Choose a nearby algebraic $t'\in(0,1)$ avoiding the finitely many poles of $P$ and preserving $s>A(t')$, $s\ne A(t')+m$. At every level all intermediate weights $A(t')+k$ are positive and all Kac weights nonpositive. Thus the triangular recursion is regular at $t'$ at every step. The infinitely many missing-coefficient identities survive this single specialization. This contradicts the algebraic case without assuming that the CFT itself can be varied.
\end{proof}

\begin{remark}\label{rem:cancel}
The exception $H=s$ in the numerator argument is significant. For $c=49$, $A=2$, $s=3$ the Gram matrix at level three in the order $(3),(2,1),(1,1,1)$ is
\[
 G_3(2)=\begin{pmatrix}110&20&48\\20&146&168\\48&168&720\end{pmatrix},
 \qquad \det G_3(2)=8156736 .
\]
Modulo 7, the choice $\sqrt2\equiv3$ gives $t=3-2\sqrt2\equiv4$ and $N=3$. Equation~\eqref{eq:ward} gives $B_{2,3}^{3,2}=79914/14161$ but $B_{2,3}^{3,3}=436/289$. The denominator loses its factor of 7 at $H=s$. We handle this channel by Hilbert space positivity.
\end{remark}

\section{From the limiting atom to actual states}\label{sec:rank}

We now return to the measures $\rho_J$ of simultaneous primaries. Their limit has mass $D_*$ at $A$, but the OPE acts on exact weight spaces. For instance, $\delta_{A+1/J}$ converges to $\delta_A$ while assigning zero mass to $\{A\}$ at every $J$. To rule out such drift, we show that every primary sufficiently close to $A$ but away from it must couple to at least one of finitely many shifted spaces whose limiting masses vanish. The same finite list of shifts will work for all $J$.

\subsection{Localization at the exact threshold}

\begin{proposition}\label{prop:exact}
Under the hypotheses leading to \eqref{eq:squares},
\begin{equation}\label{eq:exact}
 C_J\dim\Prim_{A,A+J}\longrightarrow D_* .
\end{equation}
\end{proposition}
\begin{proof}
Fix an integer $B_0>A+1$. We test whether a vector at weight $H$ near $A$ can have all its primary couplings confined to shifts in $S$. As $S$ contains no negative shifts, such a vector would have a polynomial numerator of degree at most $2s+B_0$ in \eqref{eq:rational}. Apply Lemma~\ref{lem:moving} with this degree bound, using that the complement of $S$ is unbounded. Lemma~\ref{lem:linear} gives a finite order $L_{\max}$ at which \eqref{eq:moving} is inconsistent over $\mathbb C(H)$.

Choose $\delta_0\in(0,\min(1,A))$ so the punctured interval $0<|H-A|<\delta_0$ avoids all exceptional values of this finite test. There all nonnegative shifts have positive intermediate weight, the coefficient rank cannot increase, and the chosen augmented minor stays nonzero. Thus both $L_{\max}$ and $\delta_0$ are fixed before we choose $J$.

Let $E=\{-B_0,\ldots,L_{\max}\}\setminus S$. For each such $H$, the map
\[
 \Prim_{H,H+J}\longrightarrow \bigoplus_{n\in E}\Prim_{H+n,H+J},
 \qquad V\longmapsto\bigl(\Pi_{\Prim_{H+n,H+J}}W_{-n}V\bigr)_{n\in E}
\]
is injective, with negative-weight targets set to zero. Otherwise a unit vector in its kernel would have no negative shifts, so its numerator in \eqref{eq:rational} would be polynomial. Indeed vanishing of all negative top projections removes their entire blocks by \eqref{eq:ward}, including any vacuum channel. The remaining expansion, with $P_V(1)=1$, would satisfy the impossible truncation. In particular no vacuum Verma inverse is used in the system with variable $H$.

Injectivity bounds the dimension of the source by the sum of the target dimensions. Write $I_\delta=[A-\delta,A+\delta]$, $0<\delta<\delta_0$, and take $J>\max(\{0\}\cup E)$. For each fixed $n\in E$ the targets have spin $J-n>0$ and distinct right weights as $H$ varies. Summing over $H\in I_\delta\setminus\{A\}$ and restoring the Cardy normalization gives
\begin{equation}\label{eq:rankbound}
 \rho_J(I_\delta\setminus\{A\})\le
 \sum_{n\in E}\frac{C_J}{C_{J-n}}
 \rho_{J-n}\big((I_\delta+n)\cap[0,\infty)\big).
\end{equation}
The left side measures how much mass can approach $A$ without sitting at $A$. To obtain a lower bound on $\rho_J(\{A\})$, subtract this contribution from the mass of the full neighborhood. Take $J\to\infty$ at fixed $\delta$. The shifts form a fixed finite set and $C_J/C_{J-n}\to1$. Using the compact-set upper bound for the shifted intervals and the open-set lower bound for $(A-\delta,A+\delta)$ gives
\begin{equation}\label{eq:punctured}
 \liminf_{J\to\infty}\rho_J(\{A\})\ge
 \rho((A-\delta,A+\delta))-
 \sum_{n\in E}\rho\big((I_\delta+n)\cap[0,\infty)\big).
\end{equation}
Now let $\delta\downarrow0$. Local finiteness gives continuity from above. Each term in the sum tends to zero, by the support condition for $n<0$ (including $A+n=0$), and by the definition of $S$ for $n\ge0$. The first term tends to $D_*$. Finally $\limsup_J\rho_J(\{A\})\le\rho(\{A\})=D_*$ by compactness of the singleton. This proves \eqref{eq:exact} without treating a punctured interval as a continuity set.
\end{proof}

\subsection{The reverse coupling}

Proposition~\ref{prop:exact} provides a source space of dimension asymptotic to $D_*/C_J$. We now ask how much of this space can couple to a fixed target. Keep the right weight equal to $A+J$ and define
\[
 E_{n,J}=\Prim_{A+n,A+J},\qquad
 T_{n,J}=\Pi_{E_{n,J}} W_{-n}\big|_{E_{0,J}} .
\]
Fix an integer $k\notin S$. If $A+k<0$, then $E_{k,J}=0$. Otherwise its spin is $J-k$, so for $J$ sufficiently large,
\[
 C_J\dim E_{k,J}
 =\frac{C_J}{C_{J-k}}\,\rho_{J-k}(\{A+k\})\longrightarrow0.
\]
Indeed the ratio tends to one and the compact-set upper bound on the singleton gives zero. For $k<0$ this follows from $\inf\supp\rho=A$, and for $k\ge0$ it follows from the definition of $S$. Thus $\dim E_{k,J}=o(C_J^{-1})$ for each such $k$. We claim that
\begin{equation}\label{eq:smallrank}
 \rank T_{n,J}=o(C_J^{-1})\qquad\text{for each fixed integer }n\text{ with }A+n\ne s .
\end{equation}
For $n\notin S$ the target dimension suffices. For $n\in S$ the target may itself have Cardy-order dimension. Set $H=A+n\ne s$ and reverse the coupling. The adjoint $T_{n,J}^\dagger=\Pi_{E_{0,J}}W_n|_{E_{n,J}}$ starts at $H$ and returns to $A$, precisely the channel singled out in Lemma~\ref{lem:fixed}. We will show that any vector coupling back to $A$ must also couple to one of finitely many small spaces.

By Lemmas~\ref{lem:linear} and \ref{lem:fixed} there is a finite set $F_n\subset\mathbb{Z}\setminus S$ such that
\begin{equation}\label{eq:kernel}
 \bigcap_{k\in F_n}\ker\left(\Pi_{E_{k,J}}W_{n-k}\big|_{E_{n,J}}\right)
 \ \subseteq\ \ker T_{n,J}^\dagger .
\end{equation}
Take a unit $V\in E_{n,J}$. A target $E_{k,J}$ corresponds to the shift $k-n$ from $H$, hence the mode $W_{n-k}$. Multiplying $\mathcal F_V$ by $z^n$ makes the leading power of this channel $z^k$. Include in $F_n$ all $k<0$ with $A+k\ge0$. If these projections vanish, $z^n\mathcal F_V$ has no negative powers and its constant coefficient is $\|T_{n,J}^\dagger V\|^2$.

Suppose this coefficient is nonzero and divide by it. We now have the normalization at $z=0$ used in \eqref{eq:fixedblock}, with no constraint at $z=1$. The numerator has degree at most $2s+B_0+n$ for any integer $B_0\ge H$. Lemma~\ref{lem:fixed} excludes a solution supported on $S$. By Lemma~\ref{lem:linear}, imposing vanishing at just finitely many $k\ge0$ outside $S$ already gives a contradiction. Adding these $k$ to $F_n$ proves \eqref{eq:kernel}.

The choice of $F_n$ may depend on $n$ but is independent of $J$. The normalization at zero is made separately for each vector.

Taking codimensions proves \eqref{eq:smallrank}, since
\[
 \rank T_{n,J}=\rank T_{n,J}^\dagger\le
 \sum_{k\in F_n}\dim E_{k,J}=o(C_J^{-1}).
\]
This also covers $n=0$. No lower bound on nonzero three-point coefficients has been used.

\subsection{Completion of the proof}

The only shift that could evade the rank estimate is $d=s-A$, and only if $d\in S$. This requires $A$ to be an integer. We will choose a vector at $A$ whose projections vanish for every other shift up to a finite cutoff. The degree bound on its numerator will then force a contradiction with $P_V(1)=1$.

Fix an integer $B_0>A+1$ and put $D=2s+B_0$. We choose the cutoff $M\ge D$ before choosing $J$. If $d\notin S$, take $M=D$. Otherwise $d$ is a positive integer and the possible contribution to the numerator, up to its coefficient, is
\[
 G_*(z)=(1-z)^{2s}z^d B_s^{s,A}(z).
\]
Use Lemma~\ref{lem:block} with $K_0=s$, $H=A$, $m=0$. Vectors with $|k|^2=|p|^2=2s$ and $p\cdot k=2s-A$ exist and have $\gamma=2A-A^2/(2s)>0$. Thus $G_*$ converges on $0<z<1$ and $G_*(1^-)=0$. If some coefficient of $G_*$ beyond $D$ is nonzero, take its index as $M$. If there is no such coefficient, take $M=D$.

For $-B_0\le n\le M$ impose $T_{n,J}V=0$, omitting only $n=d$ if $d\in S$. All imposed maps have rank $o(C_J^{-1})$ by \eqref{eq:smallrank} or, for integral $d\notin S$, by the target dimension. The sum of these finitely many ranks is smaller than $\dim E_{0,J}\sim D_*/C_J$ for all sufficiently large $J$. Choose a unit vector $V$ in the common kernel at such a spin. Its numerator $P_V$ is a polynomial of degree at most $D$ with $P_V(1)=1$.

If $d\notin S$, all its coefficients through $D$ vanish. Otherwise \eqref{eq:exp} gives
\[
 P_V(z)=b_dG_*(z)+O(z^{M+1})
\]
at the origin. If $M>D$, the coefficient of $z^M$ vanishes on the left and is a nonzero multiple of $b_d$ on the right. This forces $b_d=0$ and hence $P_V=0$. If $M=D$, our choice of cutoff means that $G_*$ is itself a polynomial of degree at most $D$. Agreement through order $D$ gives $P_V=b_dG_*$, so $P_V(1)=0$. Every case contradicts the normalization. Only finitely many modes enter, and we never take a limit of OPE coefficients.

This eliminates all currents at $\ccur=1$ for $c>25$. Proposition~\ref{low:prop} handles the complementary range. Proposition~\ref{prop:rate} now proves Theorem~\ref{th:growth}. The estimates in \secref{sec:thermal} complete the proofs of Theorem~\ref{th:threshold} and Corollaries~\ref{cor:edge} and \ref{cor:window}.

\section{Discussion}\label{sec:disc}

A left current changes the spectrum in two places. At $\bar h=0$ it forces a tower of holomorphic primaries with growth rate $\Gamma$. At large positive $J$ it lowers the onset of Cardy-order primary counts to $a_*=A-\Gamma^2/(16\pi^2)$. Measuring the edge therefore determines $\Gamma$ even if each individual chiral multiplicity is negligible on the full Cardy scale.

How much more does the edge tell us? In \secref{sec:edgeexamples} two theories have the same $a_*$ and different masses $d_\infty$ at zero. In \secref{sec:asymmetric} the two orientations of a single theory agree on both quantities, yet have different spectra immediately above the edge.

\subsection{Two theories with the same edge}\label{sec:edgeexamples}

Consider two compact theories with $c=2$. Each consists of two independent circle bosons, with the self-dual radius set to one \cite{Ginsparg}. For each boson the weights are
\[
 h_i=\tfrac14(m_i/R_i+w_iR_i)^2+n_i,\qquad
 \bar h_i=\tfrac14(m_i/R_i-w_iR_i)^2+\bar n_i ,
\]
where $m_i,w_i$ are the momentum and winding integers and $n_i,\bar n_i$ are the oscillator levels. The total weights are $h=h_1+h_2$ and $\bar h=\bar h_1+\bar h_2$. Here $A=1/24$.

\emph{Irrational squared radii.}
For $\bar h=0$ we need $m_i=w_iR_i^2$ and $\bar n_i=0$ for each boson. When both $R_i^2$ are irrational, $m_i=w_i=0$ is the only solution. The two left oscillator towers then give
\[
 D(\beta)=\phi(\beta)^{-2},\qquad
 Y(t)=\frac{2\pi}{t}\phi(t)^{-2}.
\]
The inverse Laplace transform of $e^{-nt}/t$ is the constant density one on $h\ge n$. Expanding $\phi(t)^{-2}$ therefore gives a sum of constant densities starting at nonnegative integers. Only the term $n=0$ contributes for $h<1$, so $\nu$ has density $2\pi$ there and $d_\infty=0$. No left descendant can have weight below one, and $\rho$ agrees with $\nu$ on this interval. Thus
\[
 \lim_{J\to\infty} C_JN_J(H)=2\pi H,\qquad 0\le H<1.
\]

\emph{Self-dual radii.}
For $R_1=R_2=1$, the condition $m_i=w_i$ now allows all integer windings. Their contribution to the left weight is $m_1^2+m_2^2$. Poisson summation gives
\[
 D(\beta)=\phi(\beta)^{-2}\left(\sum_{m\in\mathbb Z}e^{-\beta m^2}\right)^2,
 \qquad
 Y(t)=\tfrac12\phi(t)^{-2}\left(\sum_{m\in\mathbb Z}e^{-tm^2/4}\right)^2.
\]
The constant term of $Y(t)$ as $t\to\infty$ is now $d_\infty=1/2$. Every left weight is a nonnegative multiple of $1/4$. Hence for $H<1/4$ the only allowed left weight is $h=0$, and Proposition~\ref{prop:zero} gives
\[
 \lim_{J\to\infty} C_JN_J(H)=\tfrac12,\qquad 0\le H<\tfrac14 .
\]
Both theories have $\ccur=2$ and $a_*=0$. At the vacuum cutoff $H=A=1/24$, the normalized counts tend to $\pi/12$ and $1/2$, respectively. Thus the closed test detects extra currents in both. At the actual edge $H=a_*=0$, however, the limits are zero and $1/2$.

At irrational squared radii the normalized contribution from $h=0$ vanishes, and every fixed window $0<h_0<H<A$ contributes $2\pi(H-h_0)$ in the limit. At the self-dual radii there are no states in this window. The entire signal comes from $h=0$. Thus a restriction to strictly positive twist in \eqref{eq:below} requires an additional hypothesis, such as the one in Corollary~\ref{cor:window}.

\subsection{A torus with asymmetric chiral spectra}\label{sec:asymmetric}

How different can the two chiral spectra be when their common limit in Proposition~\ref{prop:zero} vanishes? A theory of two compact bosons gives an example in which both chiral traces have the maximal exponential rate, yet the ratio of primary multiplicities is unbounded.

Consider a Narain torus \cite{NSW} with metric $G$ and antisymmetric background $B_{\rm tor}$. In the conventions of \cite[Appendix~A]{MW} with $\alpha'=1$, choose
\[
 E=\begin{pmatrix}1&\sqrt{2}/4\\0&\sqrt{3}\end{pmatrix},
 \qquad G=\tfrac12(E+E^T),\qquad B_{\rm tor}=\tfrac12(E^T-E).
\]
Here $G$ is positive definite since $G_{11}=1$ and $\det G=\sqrt{3}-1/32>0$. For momentum and winding $m,n\in\mathbb Z^2$ set $v=m+B_{\rm tor}n$ and $\|a\|_{G^{-1}}^2=a^TG^{-1}a$. The zero-mode contributions to the weights are
\begin{equation}\label{eq:torusweights}
 h_{\rm zm}=\tfrac14\|m+E^Tn\|_{G^{-1}}^2,\qquad
 \bar h_{\rm zm}=\tfrac14\|m-En\|_{G^{-1}}^2 .
\end{equation}
The two vectors in these norms are $v+Gn$ and $v-Gn$, respectively. The oscillator levels add nonnegative integers to the two weights. Since $h_{\rm zm}-\bar h_{\rm zm}=m^Tn$, the lattice form with norm $2(h_{\rm zm}-\bar h_{\rm zm})$ is the sum of two integral hyperbolic planes, hence even and unimodular. The energy $h_{\rm zm}+\bar h_{\rm zm}=(v^TG^{-1}v+n^TGn)/2$ is positive definite in $(m,n)$. This gives the usual compact, modular invariant torus theory with a unique vacuum.

For a left chiral state the right oscillators are in their vacuum and $m=En$. Integrality of the second component forces $n_2=0$, so $m=n=(k,0)^T$ and $h_{\rm zm}=k^2$. 

In the other orientation one needs $m=-E^Tn$. The second component requires $(\sqrt{2}/4)n_1+\sqrt{3}\,n_2\in\mathbb Z$, hence $m=n=0$ by rational independence of $1,\sqrt{2},\sqrt{3}$. Only the left trace acquires a sum over nonzero momenta. Including the oscillators gives
\begin{equation}\label{eq:asymtraces}
 D_L(\beta)=\frac{\sum_{k\in\mathbb Z}e^{-\beta k^2}}{\phi(\beta)^2},
 \qquad D_R(\beta)=\frac{1}{\phi(\beta)^2}.
\end{equation}
By Poisson summation and the eta transformation, as $\beta\downarrow0$,
\[
 e^{-\pi^2/(3\beta)}D_L(\beta)\sim\frac{\sqrt{\beta}}{2\sqrt{\pi}},
 \qquad e^{-\pi^2/(3\beta)}D_R(\beta)\sim\frac{\beta}{2\pi}.
\]
The momentum sum changes the power of $\beta$ multiplying the exponential, while leaving its exponent unchanged. Thus $\ccur=c=2$ in both orientations and $d_\infty=0$. We can see the effect of the different powers in the exact multiplicities.

Put $p_{\rm part}(j)=0$ for $j<0$. Multiplying each trace by $\phi(\beta)$ as in \eqref{eq:P} leaves one oscillator partition function, so for $J\ge2$
\[
 p_J^L=\sum_{k\in\mathbb Z}p_{\rm part}(J-k^2),
 \qquad p_J^R=p_{\rm part}(J).
\]
The shift $k^2$ changes the leading square root in the partition asymptotics by order one when $k$ is of order $J^{1/4}$. This sets the scale of the enhancement on the left. More precisely,
\begin{equation}\label{eq:asymratio}
 \frac{p_J^L}{p_J^R}\sim(6J)^{1/4},\qquad
 C_Jp_J^L\sim\frac{J^{-1/4}}{2\cdot6^{1/4}},\qquad
 C_Jp_J^R\sim\frac{J^{-1/2}}{2\sqrt6}.
\end{equation}
Indeed, write $\kappa=\pi\sqrt{2/3}$. The Hardy--Ramanujan estimate \cite{HR} gives
$p_{\rm part}(j)\sim e^{\kappa\sqrt j}/(4\sqrt{3}\,j)$.
For $k^2\le J/2$ this implies, with a constant independent of $k,J$,
\[
 \frac{p_{\rm part}(J-k^2)}{p_{\rm part}(J)}
 \le K e^{-\kappa k^2/(2\sqrt J)},
\]
since $J/(J-k^2)\le2$ and $\sqrt{J}-\sqrt{J-k^2}\ge k^2/(2\sqrt J)$. For $x=k/J^{1/4}$ in a fixed bounded interval the ratio is $e^{-\kappa x^2/2}(1+o(1))$ uniformly, by expanding the difference of square roots. The remaining terms with $J/2<k^2\le J$ contribute at most
\[
 (2\sqrt J+1)\,\frac{p_{\rm part}(\lfloor J/2\rfloor)}{p_{\rm part}(J)}=o(1)
\]
by monotonicity and the same estimate. The Gaussian bound controls the tails of the Riemann sums uniformly, so
\[
 J^{-1/4}\frac{p_J^L}{p_J^R}\longrightarrow
 \int_{\mathbb R} e^{-\kappa x^2/2}\dd x=\sqrt{2\pi/\kappa}=6^{1/4}.
\]
Since $4\pi\sqrt A=\kappa$ here, the other two estimates in \eqref{eq:asymratio} follow.

We can also compare the two counts at large spin. For the opposite orientation write $N_J^{\rm rev}(H)=\sum_{0\le h\le H}\dim\Prim_{h+J,h}$, where $J>0$ now denotes the magnitude of the spin. Equations~\eqref{eq:Y} and \eqref{eq:asymtraces} give
\[
 Y_L(t)=\sqrt{\frac{\pi}{t}}\,\frac{\sum_{k\in\mathbb Z} e^{-tk^2/4}}{\phi(t)^2},
 \qquad Y_R(t)=\frac{2\pi}{t}\,\frac{1}{\phi(t)^2}.
\]
Since $d_\infty=0$, the transforms of the two limiting primary measures are $\phi(t)Y_L(t)$ and $\phi(t)Y_R(t)$ by \eqref{eq:rholimit}. Their leading terms $\sqrt{\pi/t}$ and $2\pi/t$ are the Laplace transforms of the densities $h^{-1/2}$ and $2\pi$ on $h>0$. The remaining terms translate these densities to the right by at least $1/4$. There are no atoms, so for $0\le H\le1/4$ we obtain
\begin{equation}\label{eq:asymwindows}
 \lim_{J\to\infty} C_JN_J(H)=2\sqrt H,\qquad
 \lim_{J\to\infty} C_JN_J^{\rm rev}(H)=2\pi H .
\end{equation}
At $H=A$ the limits are $1/\sqrt6$ and $\pi/12$. The two orientations have the same edge and the same mass at zero, but different densities immediately above the edge.

\subsection{Scope of the criteria}

How much precision does the spectral criterion require? For a theory with an extra current, \eqref{eq:below} shows that the signal persists under a sufficiently small fixed reduction of the cutoff below $A$. Conversely, Cardy-order growth at any fixed $H<A$ forces $\ccur\ge c-24H>1$ by \eqref{eq:cutoffs}. In the pure case the expansion in \eqref{eq:density} takes $J\to\infty$ first and then $\epsilon\downarrow0$. It gives no estimate for a prescribed shrinking window.

For a proposed theory there are two sufficient tests of left purity. On the chiral side it suffices to bound $\log D(\beta)$ from above by $\pi^2/(6\beta)+o(\beta^{-1})$, since the vacuum module supplies the matching lower bound. On the large-spin side it suffices to show $C_JN_J(A)\to0$ along any one unbounded sequence of positive spins. To test right purity, interchange the weights.

The first current also gives information in the reverse direction. If the measured edge displacement is smaller than $\min\{A,1/(3000s)\}$, then in the range of \eqref{eq:qexplicit} the first current cannot have weight $s$. This inference requires an asymptotic measurement of the edge. Using finite spectral data would require a bound on the spin at which the asymptotics set in.

For each fixed $s\ge3$, the rank conditions defining $E_s$ are necessary for a violation of \eqref{eq:qexplicit}. They do not establish that a theory exists at any of the candidate charges. Does the same explicit constant hold at all of them? The search proving \eqref{eq:quniform} gives no useful complexity estimate, and the optimal dependence on $s$ remains open. A second open question is how to determine the closed count at a positive edge carrying an atom in a nonpure theory.

The existence of a compact unitary CFT with $c>1$ and only Virasoro symmetry on both sides remains open. For a proposed example, either the high-temperature bound on $\log D(\beta)$ or the subsequence criterion for $C_JN_J(A)$ would establish left purity and rule out currents beyond the reach of a finite spin search.

\section*{Acknowledgments}
Z.Y. is supported by
 funds from the UCAS program of Special Research Assistant, and partly supported by NSFC Grant
No. 12175237.

\bmhead{Use of AI tools}
OpenAI's ChatGPT and Codex were used in developing and checking the arguments, preparing and testing the verification programs, and drafting and revising this manuscript.

\appendix

\section{Central charges up to 25}\label{app:low}

\begin{proposition}\label{low:prop}
If $1<c\leq25$ and $c_{\rm cur}=1$, then $p_h=0$ for every $h>0$.
\end{proposition}

Suppose otherwise and let $s$ be the least positive weight with $p_s>0$.
The proof divides into three cases. At weights one and two, the first
current splits the stress tensor. For $s\ge12$, the thermal inequality
\eqref{eq:thermaltest} alone gives a contradiction. For $3\le s\le11$,
crossing forces enough additional primary weights to violate the same
inequality. The argument applies to finite and infinite current spectra alike.

\subsection{Splitting the stress tensor}

Splitting the stress tensor $T$ gives a lower bound on the chiral trace even if
the full theory does not factorize. Suppose $T=T_1+T_2$ with commuting
Hermitian stress tensors of charges $d_1,d_2>0$. The Gram form on their
vacuum descendants factorizes, since one can commute the modes of each
factor past the other before taking the vacuum expectation. Quotienting
by the two radicals embeds the tensor product of the simple vacuum
modules in the chiral space, with the two weights adding. Hence
$D(\beta)\ge X_{d_1}(\beta)X_{d_2}(\beta)$, where $X_d$ is the
Virasoro vacuum trace at charge $d$. Taking the thermal rates gives
\begin{equation}\label{low:split}
 c_{\rm cur}\geq\min(1,d_1)+\min(1,d_2)>1
\end{equation}
since $d_1+d_2=c>1$.

To justify the rate used here, write $L(d,0)$ for the irreducible
Virasoro vacuum module. We claim that its trace
$X_d(\beta)=\operatorname{Tr}_{L(d,0)}e^{-\beta L_0}$
satisfies $\lim_{\beta\downarrow0}(6\beta/\pi^2)\log X_d(\beta)=\min(1,d)$.
For $d\geq1$ the trace is $\prod_{n\geq2}(1-e^{-n\beta})^{-1}$.
At $d=1$ one can see independence of the ordered vacuum monomials in a
single zero-momentum boson. In creation variables $x_j$ the part of
$L_{-n}$ raising polynomial degree by two is multiplication by
$\tfrac12\sum_{j=1}^{n-1}x_jx_{n-j}$. These polynomials for $n\geq2$
are algebraically independent since for $n=2,\ldots,m$ their Jacobian
in $x_1,\ldots,x_{m-1}$ is triangular with diagonal $x_1$.
Taking terms of largest length in any putative relation proves independence.

For $0<d<1$ the unitary series and its vacuum character
\cite{FQS,GKO,RC} give $d=1-6/P$, $P=m(m+1)$, $m\geq3$ integral, and
\[
 e^{\beta d/24}X_d(\beta)
 =\frac{\Theta_1-\Theta_{2m+1}}{\eta(i\beta/(2\pi))},
 \qquad \Theta_j=\sum_{n\in\mathbb Z}
 e^{-\beta(2Pn+j)^2/(4P)} .
\]
In the Poisson sum the constant terms cancel. The first pair contributes
a positive multiple of $\beta^{-1/2}e^{-\pi^2/(P\beta)}$ because
$\cos(\pi/P)>\cos((2m+1)\pi/P)$. The eta transformation gives the
claimed rate.

We now construct the two stress tensors. For $s=1$, let $J$ denote a
unit Hermitian current. Its singular self-OPE is $z^{-2}$ by skew
symmetry. Its Heisenberg stress tensor $T_J=\tfrac12{:}JJ{:}$
has charge one and the same singular OPE with $J$ as $T$ does.
Thus $T-T_J$ commutes with $J$ and hence with $T_J$, giving the
forbidden splitting with charges $1,c-1$.

For $s=2$ the weight-one space vanishes. The goal is to decompose $T$
into two orthogonal idempotents in the real space of Hermitian
weight-two fields. Use the Griess product \cite{Griess}
$a*b=\tfrac12 a_{(1)}b$, where $a_{(j)}b$ multiplies $z^{-j-1}$ in
the OPE at zero. The unit is $T$. Skew symmetry gives commutativity
since $a_{(2)}b=0$ and $a_{(3)}b$ is constant. All weight-two fields
are quasiprimary, so $a_{(1)}$ is self-adjoint for Hermitian $a$.
In a Hermitian orthonormal basis let
$C_{abc}=\langle e_c,e_a*e_b\rangle$. Then $C_{abc}=C_{bac}$ and
$C_{abc}=\overline{C_{acb}}$. Applying the second transposition, then
the first, then the second, gives $C_{abc}=C_{cba}$. Thus all
permutations preserve the coefficients and they are real. In particular,
the positive inner product is invariant.

Since $p_2>0$, the unit sphere in $T^\perp$ is nonempty. Choose a
maximizer $x$ of $\langle x*x,x\rangle$ on this compact sphere.
Invariance makes the derivative in any tangent direction $v$ equal to
$3\langle x*x,v\rangle$. Stationarity therefore gives
\[
 x*x=\lambda x+\alpha T,\qquad
 \alpha=\langle x*x,T\rangle/\|T\|^2=1/\|T\|^2.
\]
For the two distinct real roots $r_\pm$ of $r^2-\lambda r-\alpha=0$,
the elements $e_\pm=(x-r_\mp T)/(r_\pm-r_\mp)$ are nonzero idempotents
with sum $T$ and product zero. For either $e=e_\pm$,
\[
 e(z)e(0)\sim\frac{\|e\|^2}{z^4}+\frac{2e(0)}{z^2}
                    +\frac{\partial e(0)}{z}.
\]
Indeed skew symmetry gives $2e_{(0)}e=\partial(e_{(1)}e)$. The same
singular part occurs in $T(z)e(0)$ since
$\langle T,e\rangle=\langle T,e*e\rangle=\|e\|^2$.
Hence $e_+$ and $e_-$ commute and have charges $2\|e_\pm\|^2>0$.
Equation \eqref{low:split} contradicts $c_{\rm cur}=1$.

\subsection{The thermal test and the remaining weights}

For $s\ge3$ we will choose $\beta$ so that every current contributes
with the same sign. This lets us discard the unknown part of the
spectrum. To use one test over an interval of central charges, choose an
upper bound $\widehat A\geq A$, set $q_0=50001/100000$ and define
$g(h)=(\beta(h-\widehat A)-q_0)e^{-\beta h}$. Equation~\eqref{eq:thermaltest}
implies
\begin{equation}\label{low:test}
 g(0)-g(1)+\sum_{h\geq s}p_h g(h)<0 .
\end{equation}
Indeed, raising the subtracted constant from $\tfrac12+\beta A$ to $q_0+\beta\widehat A$
decreases the sum by the increment times
$1-e^{-\beta}+\sum_{h>0}p_h e^{-\beta h}>0$. The combination
$g(0)-g(1)$ keeps both terms of the vacuum character together.

If $s\geq12$, choose $\beta=1/s$ and $\widehat A=3/2$. Since $g(h)>0$
for $h\geq s$, the left side of \eqref{low:test} is at least
\[
 -q_0-\tfrac32\beta+(q_0+\tfrac12\beta)e^{-\beta}
                  +(1-q_0-\tfrac32\beta)e^{-1}.
\]
Its derivative is $-\tfrac32(1+e^{-1})+(\tfrac12-q_0-\tfrac12\beta)e^{-\beta}<0$. At $\beta=1/12$,
the displayed lower bound exceeds $113/10000$. This follows from the
Taylor estimates $e^{-1/12}>9539/10368$ and $e^{-1}>133496/362880$
of degrees three and nine, respectively. Thus even the first current
alone makes the sum too large.

For $3\leq s\leq11$ we will show that at least $k$ distinct weights in
$E=\{h\in2\mathbb Z:s<h\leq N\}$ occur in the self-OPE of a unit
Hermitian primary $W$ of weight $s$. Table~\ref{low:table} gives the
data. Here $R$ bounds $y=c-1$ from above and $\widehat A=R/24$.
In the last seven rows $R=36$ is a convenient overestimate. Each row covers the entire range $0<y\le24$ needed here.

\begin{table}[htbp]
\centering
\caption{Finite tests for the least primary weight. Degrees are listed
in lexicographic order of the $(k-1)$-subsets of $E$. The last column
is a strict lower bound for \eqref{low:margin} in thousandths.}
\label{low:table}
\small
\begin{tabular}{@{}rrrrlrr@{}}
\toprule
$s$ & $R$ & $N$ & $k$ & Degrees of the gcd & $1000\beta$ & Bound\\
\midrule
3 &24&10&3& $16,14,13,11,10,8$ &251&40\\
4 &24&12&2& $9,10,10,14$       &182&60\\
5 &36&12&2& $5,6,4,6$          &182&39\\
6 &36&16&2& $17,17,20,19,18$   &147&50\\
7 &36&10&1& $6$                &159&27\\
8 &36&14&1& $17$               &138&88\\
9 &36&14&1& $11$               &133&112\\
10&36&16&1& $18$               &117&152\\
11&36&16&1& $12$               &112&168\\
\bottomrule
\end{tabular}
\end{table}

In every row $\beta(s-\widehat A)>q_0$, so all primary contributions
are positive. Counting the first current once and taking the least
possible contribution from the $k$ additional weights gives the lower bound
\begin{equation}\label{low:margin}
 g(0)-g(1)+g(s)+\min_{\substack{V\subset E\\ |V|=k}}
                      \sum_{h\in V}g(h).
\end{equation}
For example, at $s=3$ we have $E=\{4,6,8,10\}$ and $k=3$. We must
test all four triples, since crossing need not tell us which three
weights occur.

To reproduce the last column, for every such $V$ substitute
$\sum_{j=0}^{23}(-\beta h)^j/j!$ for each exponential after collecting
the signs. All coefficients of exponentials with $h>0$ in this
expression are positive, including that in $-g(1)$. Taylor's theorem
therefore gives a rational lower bound. Comparing the resulting sums
with the listed bounds requires just $40$ comparisons. This contradicts
\eqref{low:test} once the crossing assertion is proved.

\subsection{Crossing and the finite rank calculation}

To prove the claim about $k$, we ask whether a list of at most $k-1$
weights in $E$ can reproduce the first $N+1$ coefficients of a crossing
solution. Write $\mathcal G(z)=z^{2s}\langle W(\infty)W(1)W(z)W(0)\rangle$
and $H(z)=(1-z)^{2s}\mathcal G(z)$. Here $H$ denotes a polynomial.
Locality and the OPE remove all
finite singularities of $H$. Inversion bounds its degree by $4s$,
and identical-field crossing gives
\[
 H(z)=H(1-z)=z^{4s}H(1/z).
\]
With $a_{\max}=\lfloor2s/3\rfloor$, a basis of such polynomials is
\begin{equation}\label{low:basis}
 P_a(z)=z^{2a}(1-z)^{2a}(1-z+z^2)^{2s-3a},
 \qquad 0\leq a\leq a_{\max} .
\end{equation}
To see completeness, for even degree bound $D$ subtract the constant
coefficient times $(1-z+z^2)^{D/2}$. The remainder $Q$ satisfies
$Q(z)=(1-z)^D Q(z/(z-1))$, so its first nonzero power at zero is
even. It vanishes to order at least two at both zero and one and has
degree at most $D-2$ by reciprocity. Dividing by $z^2(1-z)^2$ gives
the same problem with bound $D-6$. Iteration from $D=4s$ gives
\eqref{low:basis}, with distinct leading powers $z^{2a}$.

Write $B_h(z)=z^h B_h^{s,s}(z)$, restoring the leading power of the
block in \eqref{eq:exp}. Exchanging the two fields in a three-point
coupling to weight $h$ gives $(-1)^{h-2s}$, so only even $h$ can
occur. If fewer than $k$ weights from $E$ occur, their set fits in
some $(k-1)$-subset $V$ of $E$. The full list of allowed weights
through $N$ is then contained in
\[
 U=\{0\}\cup(\{s\}\cap2\mathbb Z)\cup V .
\]
Then, modulo $z^{N+1}$, $H$ is a linear combination of
$(1-z)^{2s}B_h$ for $h\in U$, with vacuum coefficient one.
All copies of the same weight give the same block, and the coefficients
of unused channels can be set to zero.

We compute these block columns, eliminate the crossing polynomials
\eqref{low:basis}, and check that the remaining columns are linearly
independent. We work over $\mathbb Q(y)$ with $y=c-1$, keeping terms
through degree $N$ in $z$.
For each $h$ use the ordered basis
$L_{-i_1}\cdots L_{-i_r}|h\rangle$, $i_1\geq\cdots\geq i_r\geq1$,
omitting parts $1$ in the vacuum. The normalized OPE vectors start at
$v_0=|h\rangle$ and obey
\begin{equation}\label{low:ward}
 L_jv_n=(h+n-j+(j-1)s)v_{n-j}\qquad(1\leq j\leq n).
\end{equation}
Indeed commuting $L_j$ through $z^{2s}W(z)|W\rangle$ acts on the
series by $z^j(z\partial_z+(j-1)s)$. At each level $n\leq N-h$ solve
\eqref{low:ward} by ordinary elimination, moving modes to the right by
\[
 [L_i,L_j]=(i-j)L_{i+j}
       +\delta_{i+j,0}(i^3-i)(1+y)/12 .
\]
To see why this procedure fixes the block uniquely, consider the
descendant overlaps at one OPE vertex. On an arbitrary word of
negative modes define the functional
\[
 \varrho(L_{-i_1}\cdots L_{-i_r}|h\rangle)=
 \prod_{j=1}^r\left(h+\sum_{\ell>j}i_\ell+(i_j-1)s\right).
\]
This is consistent with reordering. For a suffix of weight $g$ put $f_i=g+(i-1)s$. Interchanging the two adjacent modes $L_{-i},L_{-j}$ before that suffix changes their contribution by
\[
 (f_i+j)f_j-(f_j+i)f_i=(j-i)f_{i+j}.
\]
The preceding factors see the same total level, so this is precisely the contribution of $[L_{-i},L_{-j}]=(j-i)L_{-i-j}$. In the vacuum every word ending in $L_{-1}$ has zero final factor. Thus $\varrho$ descends to the vacuum quotient.

The Gram form is nondegenerate at every $y>0$ on these modules, hence also over $\mathbb Q(y)$. Let $v_n$ represent $\varrho$ at level $n$ under this bilinear form. For any $w$ at level $n-j$,
\[
 (w,L_j v_n)=\varrho(L_{-j}w)
 =(h+n-j+(j-1)s)\varrho(w).
\]
This gives \eqref{low:ward}. Conversely, iterating \eqref{low:ward} fixes all descendant pairings and hence $v_n$. The identical external weights give the same functional at the other vertex, so $B_h(z)=\sum_{n=0}^{N-h}\varrho(v_n)z^{h+n}$ at
the required precision. For example $[z^2]B_0=2s^2/c$.

We now give the rank test, including the normalization for the degrees
in Table~\ref{low:table}. The first step yields one column per allowed
weight. The second tests the columns simultaneously for all $0<y\le R$.
\begin{enumerate}
\item For each $h$ take $d_h$ to be the monic least common multiple of
the reduced denominators of all coefficients of $B_h$ through $N$.
Check that $d_h$ has nonnegative coefficients, hence is positive for
$y>0$. Initialize $F_h=d_h(1-z)^{2s}B_h$ modulo $z^{N+1}$.
For $a=0,\ldots,a_{\max}$ in order, replace
\[
 F_h\ \longleftarrow\ F_h-([z^{2a}]F_h)P_a\pmod {z^{N+1}}.
\]
Form $C_h=([z^{2j}]F_h)_{a_{\max}<j\leq N/2}$. The same elimination
annihilates every polynomial in \eqref{low:basis}, so the hypothesized
OPE would give a dependence of the $C_h$ with nonzero vacuum coefficient.
Keeping only these even rows gives necessary conditions.

\item A rank drop requires all maximal minors to vanish at the same
$y$. For every $(k-1)$-subset $V$, take the greatest common divisor
(gcd) $G$ in $\mathbb Q[y]$ of the determinants obtained by choosing
$|U|$ rows of $(C_h)_{h\in U}$. Check $G\ne0$ and put $D=\deg G$.
For $G(y)=\sum_{j=0}^D G_j y^j$ calculate
\[
 t_i=\sum_{j=0}^i G_j R^j\binom{D-j}{i-j},
 \qquad 0\leq i\leq D .
\]
In each of the $24$ cases the results satisfy
$t_D\ne0$ and $t_i t_D\geq0$ for all $i$, with the degrees in the table.
\end{enumerate}
For example, when $s=7$ the only column is the vacuum and the only
remaining even row is $[z^{10}]$. Up to a nonzero rational factor the
entry is
\[
\begin{aligned}
 G(y)={}&50y^6-39725y^5+10280572y^4-808852714y^3\\
        &{}-14809777458y^2-26681604201y-10786047804 .
\end{aligned}
\]
Here all seven $t_i$ are negative, forcing a channel of weight $8$ or $10$.

In general $\sum_i t_i u^i=(1+u)^D G(Ru/(1+u))$, so the sign test excludes
zeros for $0<y<R$ and $G(R)=t_D\ne0$. A rank drop would force all
maximal minors to vanish and hence their gcd to vanish. This proves
full column rank throughout the interval and establishes the assertion
about $k$. Together with \eqref{low:margin} this proves
Proposition~\ref{low:prop}.

\section{Independent verification of the finite tests}\label{app:cert}

The finite calculation in Appendix~\ref{app:low} has two outputs. Crossing
forces at least $k$ distinct weights in each row of Table~\ref{low:table},
and any such choice makes the thermal sum positive. We describe how to
reproduce the calculation and then how to verify both conclusions
independently.

We check the displayed $s=7$ polynomial and the Taylor bounds in Appendix~\ref{app:low}. We also check \eqref{low:ward} by substitution in every original row.

Two implementation details relate this calculation to Appendix~\ref{app:low}. First, we reduce the common denominator $d$ and the integral coefficient numerators $z_0,\ldots,z_N$ of each block together, so $\gcd(d,z_0,\ldots,z_N)=1$ in $\mathbb Q[y]$. For every irreducible factor of $d$, some numerator is coprime to that factor. Its full multiplicity therefore occurs in a reduced denominator. With positive leading coefficient, $d$ is a positive rational multiple of the monic $d_h$. Scaling each column by such a constant multiplies all maximal minors by the same positive factor and preserves the gcd degree and sign test.

Second, we eliminate the coefficients of the crossing polynomial
$H$ starting with the highest power. To compare the two elimination
orders, observe that each $P_a$ starts with $z^{2a}$. Thus the matrix
$([z^{2i}]P_a)_{0\le i,a\le a_{\max}}$ is unit lower triangular. The
coefficients at $0,2,\ldots,2a_{\max}$ are free and determine a unique
crossing polynomial. The pivot equations give the residuals after
subtracting this polynomial, exactly as in Appendix~\ref{app:low}. All
free indices are at most $N$ in the table, and the coefficients beyond
$4s$ of any crossing polynomial vanish. We check equality
of the even residuals for all 30 block families.

The independent verification below uses oscillator identities for the
Ward equations, a sum of squares for the rank test, and a rational
lower bound for each exponential in the thermal comparison.

\subsection{Verifying proposed vectors}

For each triple $(s,h,N)$ needed in Table~\ref{low:table}, solve \eqref{low:ward} through level $N-h$ as in Appendix~\ref{app:low}. Clear the denominators of all coordinates of $v_0,\ldots,v_{N-h}$ together and cancel any common polynomial and integer factors. Denote the resulting polynomials by $w_\lambda(y)\in\mathbb Z[y]$, one for each retained partition in the ordered basis. Choose the overall sign so that $w_{\emptyset}$ has positive leading coefficient. We regard these as candidates only. Write
\[
 V_n=\sum_{|\lambda|=n}w_\lambda(y)L_{-\lambda}|h\rangle,
 \qquad d=\max_\lambda\deg w_\lambda .
\]
The empty partition has a nonzero polynomial with nonnegative coefficients, as checked directly. Thus $w_{\emptyset}(y)>0$ for $y>0$. This common scale need not be the monic denominator $d_h$ in Appendix~\ref{app:low}. We check the homogeneous system \eqref{low:ward} with $v_n$ replaced by $V_n$, then divide by $w_{\emptyset}$ to recover its normalized solution.

To verify the Ward identities without repeating the original
elimination, we represent the modes by differential operators.
Use oscillators $a_{-j}=x_j$, $a_j=j\partial_j$ for $j>0$, and $a_0=p$.
With the constant polynomial as top put
\[
 L_m=\tfrac12\sum_{j\in\mathbb Z}{:}a_{m-j}a_j{:}-(m+1)q a_m.
\]
The quadratic part has charge one and commutator $-j a_{m+j}$ with $a_j$. The linear terms add $-q^2(m^3-m)$ to the central term at opposite modes, giving $c=1-12q^2$ and $h=p(p-2q)/2$. Explicitly, for $m>0$,
\[
\begin{aligned}
 L_{-m}&=\sum_{j>0} j x_{j+m}\partial_j+
 \tfrac12\sum_{j=1}^{m-1}x_jx_{m-j}+(p+(m-1)q)x_m,\\
 L_m&=\sum_{j>0}(m+j)x_j\partial_{m+j}+
 \tfrac12\sum_{j=1}^{m-1}j(m-j)\partial_j\partial_{m-j}
 +m(p-(m+1)q)\partial_m .
\end{aligned}
\]
Set $q=(u^2-2h)/(2u)$ and take $p=u$ for $h>0$ and $p=0$ for $h=0$. In the latter case $L_{-1}1=0$. The auxiliary variable $u$ parametrizes $y=-12q^2$
while keeping $h$ fixed. An identity in $u$ can therefore test a
whole interval of central charges.

It suffices to test the two generators $L_1,L_2$ of the positive
Virasoro modes. For $j=1,2$ and $j\le n\le N-h$ consider the residual
\[
 L_j V_n-a_j(n)V_{n-j},\qquad a_j(n)=h+n-j+(j-1)s ,
\]
where $a_j(n)$ denotes the scalar Ward coefficient. Each component
in the oscillator basis is a Laurent polynomial in $u$ with exponents
between $-K$ and $K$, where
\[
 K=2d+N-h+1 .
\]
Indeed $y=-12q^2$ has exponents of absolute value at most two, each
Virasoro mode adds at most one to this bound, and there are at most
$n+1$ modes. Multiplying the residual by $u^K$ gives a polynomial of
degree at most $2K$, so $2K+1$ distinct nonzero evaluations suffice.
At $u=1,\ldots,2K+1$ we use the nonzero multiplier
$u^{2d}(2u)^{n+1}$ to perform the evaluations with integers. Every
component vanishes. The checks cover 30 triples and 1218 values of $u$
counted across triples.

The interpolation points need not represent physical central charges.
For each physical $y>0$ choose $q^2=-y/12$ and a nonzero root of
$u^2-2qu-2h=0$, taking $u=2q$ in the vacuum. The homomorphism from the
Verma module, or its vacuum quotient, to the oscillator module sends
the top to $1$ and is injective by irreducibility. Thus the identities
hold in the required modules.

The remaining Ward equations follow by induction from
$[L_1,L_j]=(1-j)L_{j+1}$ for $j\ge2$, since
\[
 a_j(n)a_1(n-j)-a_1(n)a_j(n-1)=(1-j)a_{j+1}(n).
\]
Modes above the level give zero by grading.

\subsection{Full rank without gcds}

Apply $\varrho$ from Appendix~\ref{app:low} to the proposed vectors. This gives the scaled blocks $w_{\emptyset} B_h$. In the even rows through $N$ eliminate the series $P_a/(1-z)^{2s}$ directly in $\mathcal G$, in increasing order of the unit pivots $z^{2a}$. A putative decomposition still gives a linear dependence among the remaining columns. For their matrix $C$ we form
\[
 V(y)=\sum_{I}(\det C_I(y))^2 ,
\]
where $I$ runs over all choices of $|U|$ rows and $C_I$ denotes the
corresponding square submatrix. At real $y$, a single nonzero minor
suffices for full column rank. Thus we check $V(y)>0$
throughout the interval, even if different minors vanish at different
points.

Remove the largest power of $y$ dividing $V$ and call the result $V_0$, of degree $b$. Check positivity of the first and last coefficients of
\[
 F(z)=(1+z)^b V_0(Rz/(1+z)).
\]
The last coefficient tests $y=R$. Nonnegative coefficients suffice. Otherwise check $F(1)>0$ and apply the same coefficient test recursively to
\[
 (2+v)^b F\big(v/(2+v)\big),\qquad F(1+2v).
\]
These substitutions cover $0<z<1$ and $1<z<\infty$ for $v>0$, and all removed factors are positive there. Each subdivision preserves positive endpoint coefficients. In the order of Table~\ref{low:table}, the first systems for $s=4,5,6$ end with $18,12,28$ intervals respectively. Each other system passes on the initial interval. This checks all 24 matrices on $0<y\le R$.

\subsection{Thermal comparison}

For each of the 40 choices in \eqref{low:margin}, we use
\[
 e^{-x}>(1-x/4096)^{4096},\qquad 0<x<4096 ,
\]
which follows from $\log(1-u)<-u$. We check the range and the signs of the multipliers before substitution and use equality at $x=0$. Every resulting rational number exceeds the tabulated bound. All decisions use integers or exact fractions.

\section{A quantitative lower bound from the first current}\label{app:quant}

We prove Theorem~\ref{th:quant}. In this appendix $s$ denotes the least positive weight with $p_s>0$, and
\[
 \delta=\ccur-1,\qquad a_*=A-\delta/24.
\]
Thus $\delta$ measures the excess of the chiral thermal rate over the
Virasoro vacuum rate, and $\delta/24$ is the displacement of the edge.
Theorem~\ref{th:growth} gives $\delta>0$ in each theory with a current.
Here we need a lower bound on $\delta$ uniform in the theory at fixed $s$,
with the dependence on $c$ near one shown in \eqref{eq:quniform}.

We first turn the asymptotic growth rate into bounds at finite
temperature. For $s=1,2$ a splitting of the stress tensor suffices.
For $s\ge3$ the thermal and crossing tests give the explicit bound
\eqref{eq:qexplicit} over a range that includes $1<c\le31$.
Section~\ref{sec:qexceptions} confines any remaining exceptions to
a finite set $E_s$. At each $c\in E_s$ we convert the rank argument
of \secref{sec:rank} into inequalities on finitely many values of
the trace. These inequalities allow the search in
\secref{sec:qsearch} to return a positive bound even at the
candidate charges.

\subsection{A determinant bound on the chiral trace}\label{sec:qdet}

Let $V_i$ be the full space of states of weights $(i,0)$, including
descendants. List the weights of $V=\bigoplus_i V_i$ as $k_1,k_2,\ldots$
and those of $V\otimes V$ as $e_1,e_2,\ldots$, in nondecreasing order
with multiplicities. A tensor product of states of weights $i$ and $j$
has weight $i+j$, so the two lists generate the traces $D(\beta)$ and
$D(\beta)^2$, respectively.

\begin{proposition}\label{prop:qdet}
For every $m\ge1$ and every $\beta>0$,
\begin{align}
 \sum_{\ell=1}^m k_\ell&\le 2\sum_{\ell=1}^m e_\ell,\label{eq:qmajor}\\
 D(\beta)&\ge D(2\beta)^2.\label{eq:qdoubling}
\end{align}
Consequently
\begin{equation}\label{eq:qheat}
 D(\beta)\le \exp\!\left(\frac{\pi^2(1+\delta)}{6\beta}\right),\qquad
 P(\beta)\le\sqrt{\frac{2\pi}{\beta}}\,
  \exp\!\left(\frac{\beta}{24}+\frac{\pi^2\delta}{6\beta}\right).
\end{equation}
\end{proposition}

\begin{proof}
We compare the degree of a polynomial determinant with its order of
vanishing at $z=0$. The sum of the row and column weights bounds the
degree from above. For a determinant of size $m$, each nonzero term
in the Cauchy--Binet expansion involves $m$ distinct intermediate
basis states. The sum of the $m$ smallest weights in $V$, counted
with multiplicity, therefore bounds the order of vanishing from below.

Fix an integer $E\ge0$ and first take $m=\sum_{i+j\le E}\dim V_i\dim V_j$.
Choose orthonormal homogeneous bases. With rows $x_a\otimes w_b$ and
columns $u_i\otimes v_j$ of total weight at most $E$, form the $m$ by $m$ matrix
\[
 B_{(x,w),(u,v)}(z)=z^{i+j}(1-z)^{a+i}
     \langle w_b|\mathcal Y(x_a,1)\mathcal Y(u_i,z)|v_j\rangle ,
\]
where subscripts on states denote weights and $\mathcal Y$ is the state--field map. Every intermediate state is holomorphic since the fields commute with $\bar L_0$.

Each entry is a polynomial of degree at most $i+j+a+b$. Indeed in the inner expansion the term of intermediate weight $k$ has power $z^{k-i-j}$. At one the pole order is at most $a+i$ because the OPE coefficient of $(1-z)^{-j'-1}$ has weight $a+i-j'-1$. Locality allows the fields to be exchanged in the outer expansion, where the matrix element has powers $z^{b-i-k}$. The prefactors remove the two finite poles and give the stated bound at infinity. These arguments use homogeneity and convergent local products and apply to descendants as well.

We must also show that the determinant does not vanish identically.
At $z=1$ only the unique vacuum survives in the OPE of the two fields.
The entry becomes
\[
 \langle w_b,v_j\rangle\,\langle 0|\mathcal Y(x_a,1)u_i\rangle .
\]
For each $w_b$ the remaining pairing is nondegenerate on $V_{\le E-b}$. We take the Hermitian product to be antilinear in its first variable, and $\Theta$ to be an antilinear conjugation preserving each grade. For the invariant form with the opposite convention for the Hermitian product, see \cite[Definition~2.2]{DL}. For finite sums of homogeneous states, radial adjunction gives
\[
 \langle 0|\mathcal Y(x,1)u\rangle
   =\langle e^{L_1}(-1)^{L_0}\Theta x,e^{L_1}u\rangle .
\]
Indeed at the unit point the adjoint field has state $e^{L_1}(-1)^{L_0}\Theta x$. Apply the creation identity to the vacuum and move the resulting $e^{L_{-1}}$ to the other side of the pairing. This only involves finitely many grades for the displayed matrix element. No norm convergence on the unit circle is required. Both changes of variables are invertible on the truncation, since $L_1$ lowers the weight. In particular, the pairing need not be diagonal in the weights of the first factors. We have proved
\[
 \det B(1)\ne0,\qquad \deg\det B\le 2\sum_{\ell\le m}e_\ell,
\]
where the degree bound follows by summing the row and column weights in each determinant term.

At $z=0$ the row and column factors $(1-z)^a$ and $(1-z)^i$ do not
affect the order of vanishing. Strip them off and insert a homogeneous
orthonormal basis of $V$. Each intermediate state contributes a matrix
of rank at most one, giving the sum
\[
 \sum_\lambda z^{k_\lambda}X_\lambda U_\lambda^t,\qquad
 \begin{aligned}
 (X_\lambda)_{x,w}&=\langle w_b|\mathcal Y(x_a,1)|\lambda\rangle,\\
 (U_\lambda)_{u,v}&=\langle\lambda|\mathcal Y(u_i,1)|v_j\rangle .
 \end{aligned}
\]
Modulo $z^{N+1}$ this sum is finite for every $N$. Cauchy--Binet selects $m$ distinct basis vectors in every nonzero determinant term, allowing coincident weights. Thus $\operatorname{ord}_0\det B\ge\sum_{\ell\le m}k_\ell$. Comparison with the degree proves \eqref{eq:qmajor} at all complete grade cutoffs. Between successive such cutoffs the left side is a convex sequence in $m$ and the right side is linear. Including the equality at $m=0$ proves the claim for every $m$.

To pass from partial sums to traces, write $(v)_+=\max(v,0)$. Summing
the positive parts automatically selects the optimal cutoff $m$.
For $u\ge0$ we have
\[
 \sum_\ell(u-k_\ell)_+
 =\max_{m\ge0}\left(mu-\sum_{\ell\le m}k_\ell\right)
 \ge\sum_\ell(u-2e_\ell)_+ .
\]
Integrating $(u-k)_+$ against $\beta^2e^{-\beta u}\dd u$ gives
$e^{-\beta k}$ for $k\ge0$. Nonnegativity permits termwise integration,
giving \eqref{eq:qdoubling}. Applying it first at $\beta/2$ and then
at successively smaller inverse temperatures yields
\[
 \beta\log D(\beta)\le 2^{-n}\beta\log D(2^{-n}\beta)
 \longrightarrow \pi^2\ccur/6 .
\]
This is the first bound in \eqref{eq:qheat}. For the second, multiply the bound on $D$ by
$\phi(\beta)=\sqrt{2\pi/\beta}\exp(\beta/24-\pi^2/(6\beta))\phi(4\pi^2/\beta)$
and use $0<\phi(4\pi^2/\beta)<1$ in \eqref{eq:P}.
\end{proof}

\subsection{Two temperatures and a positive transform}\label{sec:qdouble}

A current mode preserves the right weight. To retain this information when we sum inequalities between dimensions, we introduce a second inverse temperature $u$ for the right sector. We may assume $\delta<c-1$, since the desired lower bounds hold automatically at equality. Thus $a_*>0$. Write
\[
 \omega(u)=e^{c(u-4\pi^2/u)/24},\qquad
 \chi_R(u)=\frac{e^{-uR}(1-\mathbf 1_{R=0}e^{-u})}{\phi(u)}.
\]
Here $R$ is a right highest weight, and $\chi_R$ counts all states in
its Virasoro module, with the submodule generated by the level-one null
vector removed when $R=0$.
The factor $\omega(u)$ cancels the leading exponential from the right
sector under the modular transformation. We retain the left primary
weight $x$ as a variable by defining
\[
 \mu_u=\omega(u)\sum_{x,R}\dim\Prim_{x,R}\,\chi_R(u)\delta_x,\qquad
 I_u=\mu_u(\{0\}),
\]
where $\delta_x$ denotes a point mass. Thus $\mu_u$ counts each left
primary with the thermal weight of the entire associated right module.
Positive-temperature traces ensure local finiteness and convergence of
all positive Laplace moments. Removing the left descendants gives
\begin{equation}\label{eq:qumom}
 L_u(t):=\int e^{-th}\dd\mu_u(h)=\phi(t)\omega(u)Z(t,u)+e^{-t}I_u .
\end{equation}
The plus sign restores the missing contribution from each left vacuum module, which gives $1-e^{-t}$ after multiplication by $\phi(t)$.

For fixed $t>0$ let $\beta=4\pi^2/t$. Equation~\eqref{eq:S} and projection onto the right vacuum give
\[
 \omega(u)Z(t,u)=e^{c(\beta-t)/24}Z(\beta,4\pi^2/u)
 \longrightarrow Y(t)\qquad (u\downarrow0).
\]
At left weight zero the right chiral trace gives $0\le I_u=\omega(u)D_R(u)=Y_R(4\pi^2/u)\le\omega(u)Z(t,u)$ for every $t>0$. By \eqref{eq:cur} and \eqref{eq:Y},
$\lim_{t\to\infty}t^{-1}\log Y(t)=-a_*<0$.
First taking the upper limit in $u$ and then sending $t$ to infinity gives $I_u\to0$. Hence by \eqref{eq:F}
\begin{equation}\label{eq:qtransform}
 L(t):=\lim_{u\downarrow0}L_u(t)=\phi(t)Y(t)
 =\sqrt{\frac{2\pi}{t}}\,e^{-At+A\beta}P(\beta).
\end{equation}
This is the transform of the limiting primary measure in
\eqref{eq:rholimit}, since $a_*>0$ implies $d_\infty=0$. In particular,
if $\sum_i\lambda_i e^{-t_i h}\ge0$ for $h\ge0$ with finitely many
$t_i>0$ and real $\lambda_i$, then $\sum_i\lambda_i L(t_i)\ge0$.

By H\"older's inequality $\log L_u$ is convex, hence so is $\log L$.
Since $\phi(t)\to1$, the limiting slope
$\lim_{t\to\infty}t^{-1}\log L(t)$ is $-a_*$. Comparing each secant
with secants to arbitrarily distant points bounds its slope by $-a_*$
from above. Thus $e^{a_*t}L(t)$ is nonincreasing in $t$.

We will use this monotonicity in \secref{ql:thermal}. For the dimension
inequalities in \secref{sec:qmoments}, we will return to the finite-$u$
measure in \eqref{eq:qumom}. At fixed right weight $R$ the factor
$\chi_R(u)$ is common to the source and every target of a current mode.

\subsection{Currents of weight one or two}\label{ql:split}

The splitting argument in Appendix~\ref{app:low} works for every $c>1$.
If $T=T_1+T_2$ with commuting Hermitian stress tensors of positive
charges $d_1,d_2$, the Gram form on their vacuum descendants factors.
After quotienting by the radicals, the product of the two vacuum
modules embeds in the holomorphic space with the total grading.
The vacuum character calculation following \eqref{low:split} thus gives
\[
 1+\delta\geq\min(1,d_1)+\min(1,d_2),\qquad d_1+d_2=c .
\]
For $s=1$ a unit Hermitian current $J$ has singular self-OPE $z^{-2}$,
since skew symmetry kills the simple pole. The stress tensor of central charge one
$T_J=\tfrac12{:}JJ{:}$ acts on $J$ with the same singular terms as $T$.
Hence $T-T_J$ commutes with $J$ and with $T_J$, and the charges
$1,c-1$ give $\delta\geq\min(1,c-1)$. For a related constraint on the twist gap of charged primaries in the presence of an abelian current, see \cite{BOSWcharge}.

For $s=2$ the weight-one space vanishes. Recall why the splitting then
exists. On Hermitian weight-two fields the product
$u*v=\tfrac12 u_{(1)}v$ is commutative by skew symmetry and has unit
$T$. All these fields are quasiprimary, so $u_{(1)}$ is self-adjoint.
In a Hermitian orthonormal basis the coefficients
$\langle e_c,e_a*e_b\rangle$ are unchanged by $(12)$ and conjugated
by $(23)$. The two expressions $(12)(23)(12)$ and $(23)(12)(23)$
for $(13)$ therefore show that the coefficients are real and fully
symmetric. In particular the inner product is invariant.

At a maximum of $\langle x*x,x\rangle$ on the unit sphere of $T^\perp$
in this real space, stationarity gives
\[
 x*x=\lambda x+\alpha T,\qquad
 \alpha=\langle x*x,T\rangle/\|T\|^2=1/\|T\|^2 .
\]
The sphere is compact and nonempty since $p_2>0$. If $r_\pm$ are the
two distinct real roots of $r^2-\lambda r-\alpha=0$, direct multiplication
gives nonzero idempotents $e_\pm=(x-r_\mp T)/(r_\pm-r_\mp)$ with
$e_++e_-=T$ and $e_+*e_-=0$. For either $e=e_\pm$, skew symmetry gives
$2e_{(0)}e=\partial(e_{(1)}e)$ and invariance gives
$\langle T,e\rangle=\|e\|^2$. Thus $e(z)e(0)$ and $T(z)e(0)$ have
the same singular part,
\[
 \frac{\|e\|^2}{z^4}+\frac{2e(0)}{z^2}+\frac{\partial e(0)}{z}.
\]
The two stress tensors commute and have charges $d_\pm=2\|e_\pm\|^2$.
If both charges are below one, \eqref{low:split} gives $\delta\geq c-1$.
Otherwise one contributes one and the other at least $1/2$ by the
unitary discrete series \cite{FQS,GKO}. This proves
$\delta\geq\min(1/2,c-1)$, completing the low-weight cases of
Theorem~\ref{th:quant}.

\subsection{A thermal inequality at the displaced edge}\label{ql:thermal}

Let $s\geq3$. To prove \eqref{eq:qexplicit} in the stated ranges it
suffices to rule out
\[
 \delta<c-1,\qquad \delta\leq\frac{1}{125s}.
\]
Then $a_*=A-\delta/24>0$. With $t=4\pi^2/\beta$, the expression
\[
 e^{a_*t}L(t)=\sqrt{\frac{\beta}{2\pi}}\,
          \exp\!\left(A\beta-\frac{\pi^2\delta}{6\beta}\right)P(\beta)
\]
from \eqref{eq:qtransform} is nondecreasing in $\beta$. Differentiation
using \eqref{eq:P} gives
\begin{equation}\label{ql:derivative}
 \sum_{h\geq0}a_h\bigl[\beta(h-A)-q\bigr]e^{-\beta h}\leq0,
 \qquad q=\frac12+\frac{\pi^2\delta}{6\beta}.
\end{equation}
Relative to the vacuum edge, the displacement changes the constant $1/2$ in
\eqref{eq:thermaltest} to $q$. We need a common upper bound for $q$
over the range of $\delta$ under consideration. The differentiation
above is valid on each compact interval of positive $\beta$ by
domination with a trace at a smaller positive inverse temperature.
Whenever $\beta s\geq728/1000$, we have
$q<1/2+10/(750\beta s)<13/25=:q_0$. For $\widehat A\geq A$ put
$g(h)=[\beta(h-\widehat A)-q_0]e^{-\beta h}$. Then
\begin{equation}\label{ql:test}
 g(0)-g(1)+\sum_{h\geq s}p_hg(h)<0 .
\end{equation}
Indeed, the change in the entire sum in \eqref{ql:derivative}, including
the negative vacuum term, is
$-[q_0-q+\beta(\widehat A-A)]P(\beta)<0$.

\bmhead{Large first spin}
For $s\geq12$ and $A\leq s/8$, take $\beta=1/s$ and $\widehat A=s/8$.
Then $g(h)>0$ for $h\geq s$. Retaining just one current at $s$ bounds
the left side of \eqref{ql:test} below by
\[
 -v+(v-\beta)e^{-\beta}+(1-v)e^{-1},
 \qquad v=\frac{13}{25}+\frac18 .
\]
Its derivative in $\beta$ is $(\beta-v-1)e^{-\beta}<0$ on
$(0,1/12]$. At $1/12$ it exceeds $235/10^5$, as follows by replacing
$e^{-1/12}$ and $e^{-1}$ by their Taylor polynomials at zero of degrees
three and nine, respectively. This contradicts \eqref{ql:test} and
proves \eqref{eq:qexplicit} for $s\geq12$ and $c\leq3s+1$.

The same test gives a further range when $A<s$. Set $x=(1-A/s)^{-1}$
and take $\beta=x/s$, $\widehat A=A$. Now $\beta s=x\geq1$ and
$\beta(s-A)=1$, so all current contributions are positive and
$g(s)=(12/25)e^{-x}$. The vacuum contribution has magnitude
\[
 g(1)-g(0)=(q_0+\beta A)(1-e^{-\beta})+\beta e^{-\beta}
 \leq\beta(1+q_0+\beta A)<\frac{x(x+1)}{s},
\]
where $\beta A=x-1$. Thus \eqref{eq:qexplicit} also holds whenever
$A<s$ and $s\geq(25/12)x(x+1)e^x$, including equality.

\subsection{Crossing tests for spins three through eleven}\label{ql:finite}

For these spins we need more than the first current's contribution to
\eqref{ql:test}. Write $y=c-1$ and fix a unit Hermitian primary $W$ of
weight $s$. Read each row of Table~\ref{ql:table} as two constraints.
Throughout the indicated rank interval, crossing forces at least $k$
distinct primary weights from $E=\{h\in2\mathbb Z:s<h\leq N\}$ into
the $WW$ OPE. The thermal comparison works for $y\le24\widehat A$.
The intersection of the two ranges gives the conclusion for that row.

\begin{table}[htbp]
\centering
\caption{Crossing and thermal tests for \eqref{eq:qexplicit}. The last
column is a strict lower bound for $10^6$ times \eqref{ql:margin}.}
\label{ql:table}
\small
\begin{tabular}{@{}rcrrrrr@{}}
\toprule
$s$ & Rank interval for $y$ & $N$ & $k$ & $24\widehat A$ & $1000\beta$ & Bound\\
\midrule
3  & $(0,24]$ & 10 & 3 & 24 & 261 &   9525\\
4  & $(0,24]$ & 12 & 2 & 24 & 182 &  41748\\
5  & $(0,36]$ & 12 & 2 & 36 & 182 &  18343\\
6  & $(0,36]$ & 16 & 2 & 36 & 147 & 118176\\
7  & $(0,36]$ & 10 & 1 & 36 & 159 &  13268\\
8  & $(0,36]$ & 14 & 1 & 36 & 138 &  75349\\
9  & $(0,36]$ & 14 & 1 & 36 & 133 &  99675\\
10 & $(0,36]$ & 16 & 1 & 36 & 117 & 140410\\
11 & $(0,36]$ & 16 & 1 & 36 & 112 & 156744\\
\midrule
3  & $[24,36]$ & 14 & 5 & 30 & 298 &   9540\\
4  & $[24,36]$ & 14 & 3 & 30 & 200 & 110984\\
\bottomrule
\end{tabular}
\end{table}

\bmhead{The required channels}
In a three-point function, exchange of the two copies of $W$ gives
the factor $(-1)^{h-2s}$, so only even primary weights can couple.
If fewer than $k$ weights from $E$ occur, extend their set to a
$(k-1)$-subset $V\subset E$ and set
$U=\{0\}\cup(\{s\}\cap2\mathbb Z)\cup V$. Through order $N$, the
crossing polynomial $H$ of Appendix~\ref{app:low} must be a combination
of $(1-z)^{2s}B_h(z)$ for $h\in U$ with vacuum coefficient one.
Multiplicity at a given weight only changes the coefficient of its block.

We use the same elimination as in Appendix~\ref{app:low}, now allowing
a rank interval with positive lower endpoint.
Compute $B_h$ through order $N$ from \eqref{low:ward} over $\mathbb Q(y)$,
checking every Ward equation by substitution. Clear the denominators
of each block by their monic least common multiple $d_h$. In all cases
$d_h$ has nonnegative coefficients and hence is positive for $y>0$.
Starting with $F_h=d_h(1-z)^{2s}B_h$ modulo $z^{N+1}$, subtract
$([z^{2a}]F_h)P_a$ successively for $0\leq a\leq\lfloor2s/3\rfloor$,
using \eqref{low:basis}. Keep the residual column
\[
 C_h=([z^{2j}]F_h)_{\lfloor2s/3\rfloor<j\leq N/2}.
\]
The subtraction annihilates every crossing polynomial. The putative
combination would therefore give a dependence among the $C_h$ with
nonzero vacuum coefficient. The equivalence with elimination by pivot
equations and the effect of rational column scalings are explained in
Appendix~\ref{app:cert}.

For each $V$ take the polynomial gcd $G$ of all $|U|$-row minors of
$(C_h)_{h\in U}$. In each case $G\ne0$. For interval endpoints $L,R$
and $D=\deg G$, expand
\[
 (1+u)^D G\!\left(\frac{L+Ru}{1+u}\right)=\sum_{i=0}^D t_i u^i .
\]
As $u$ runs from zero to infinity, the argument of $G$ traverses the
open interval $(L,R)$. The checks give $t_D\ne0$, $t_it_D\geq0$ for all $i$, and $t_0\ne0$
if $L>0$. Thus $G$ has no zero in the open interval, and the endpoint
values $G(R)=t_D$, $G(L)=t_0$ cover every included endpoint.
This proves full column rank, forcing the asserted $k$ weights.
The first nine rows use the gcd degrees in Table~\ref{low:table}.
For the last two rows the degrees in lexicographic order of $V$ are
\[
\begin{aligned}
 s=3&:\quad 42,40,39,37,36,34,34,33,31,28,31,30,28,25,22,\\
 s=4&:\quad 14,15,20,17,15,20,18,19,17,20 .
\end{aligned}
\]

\bmhead{The thermal comparison}
Each row has $\beta s\geq728/1000$ and $\beta(s-\widehat A)>q_0$.
Every primary contribution in \eqref{ql:test} is therefore positive.
Keeping the first current and the $k$ forced weights bounds the left
side below by
\begin{equation}\label{ql:margin}
 g(0)-g(1)+g(s)+\min_{\substack{V\subset E\\ |V|=k}}\sum_{h\in V}g(h).
\end{equation}
For each such $V$, collecting signs gives a positive coefficient of
every $e^{-\beta h}$ with $h>0$, including the one in $-g(1)$.
Replacing $e^{-\beta h}$ by $\sum_{j=0}^{23}(-\beta h)^j/j!$ thus gives
a rational lower bound by Taylor's theorem. These bounds give the last
column of Table~\ref{ql:table}, contradicting \eqref{ql:test}.
In the last two rows the rank calculation reaches $y=36$ but the
thermal comparison stops at $y=30$. We obtain \eqref{eq:qexplicit}
through $c=31$ for $s=3,4$ and through $c=37$ for $5\leq s\leq11$.

We use exact arithmetic for all $49$ rank calculations, $56$ thermal
comparisons and the large-spin estimate. As an independent check,
we take the proposed OPE vectors from the first calculation, check
the Gram equations directly and perform a separate rank test.
We eliminate $P_a/(1-z)^{2s}$ in the
$\mathcal G$ channel and bisect each interval until at least one
maximal minor has a fixed nonzero sign on each piece, checking all
included endpoints. The minor may vary between pieces. These tests
use $2498$ Gram equations for $44$ blocks and at most $13$ successive
bisections. For the thermal bounds we majorize $e^x$ by its Taylor
polynomial of degree $34$ plus $x^{35}/[35!(1-x/36)]$ and take
the reciprocal, with $0<x<36$ checked in every application.

\subsection{Finitely many exceptional central charges at fixed spin}\label{sec:qexceptions}

Fix $s\ge3$ and suppose $c>31$ and $\delta\le1/(125s)$. We will show
that $c$ belongs to an effectively computable finite set $E_s$ of
real algebraic numbers. The trace bound forces many even weights
to be absent. Each missing weight gives a homogeneous linear
constraint on the crossing polynomial. Together they give a matrix
of rational functions of $c$ that must have a nonzero kernel.

To see why this restricts $c$ to finitely many values, it suffices to
exhibit one maximal minor that is not identically zero for each choice
of missing weights. We do so by proving full column rank in the global
block limit $c\to\infty$.

\bmhead{Missing even weights}
Take $\beta=1/(40s)$ in \eqref{eq:qheat}. Under the assumed bound on
$\delta$ we have
\[
 P(\beta)\le\sqrt{80\pi s}\,
 \exp\!\left(\frac{1}{960s}+\frac{4\pi^2}{75}\right)<28\sqrt{s}.
\]
Indeed $\pi<22/7$ gives $\sqrt{80\pi}<16$ and bounds the exponent by
$53/100$, with $e^{53/100}<17/10$. If fewer than $2s$ of the weights
$2,4,\ldots,200s$ were missing, at least $98s+1$ distinct weights would
contribute to \eqref{eq:P}. Their contribution is smallest if we count
each of the heaviest $98s+1$ weights once. Dropping the last term and
the positive vacuum contribution gives
\[
 P(\beta)\ge\sum_{j=2s}^{100s-1}e^{-j/(20s)}
 =e^{-1/10}\frac{1-e^{-49/10}}{1-e^{-1/(20s)}}>17s.
\]
Here $1-e^{-u}<u$ for $u>0$ gives both $e^{-1/10}>9/10$ and the
denominator bound. The degree-$24$ Taylor upper bound gives
$e^{-49/10}<1/100$. For $e^{53/100}$ one can sum through degree eight
and majorize the tail starting at degree nine by a geometric series of
ratio $53/1000$. Since $17^2\cdot3>28^2$, there
must be a set $I$ of $2s$ distinct positive even weights at most $200s$
with $p_n=0$ for all $n\in I$.

\bmhead{The crossing matrix}
Choose a unit Hermitian primary $W$ of weight $s$. As in
Appendix~\ref{app:low}, the four-point function
$\mathcal G(z)=z^{2s}\langle W(\infty)W(1)W(z)W(0)\rangle$ gives a
polynomial $H=(1-z)^{2s}\mathcal G$ with $H(1)=1$ in the space
\[
 \mathcal H_s=\{H\in\mathbb C[z]:\deg H\le4s,\quad
 H(z)=H(1-z)=z^{4s}H(1/z)\}.
\]
For any $H\in\mathcal H_s$ the coefficient $b_n(c,H)$ is the
coefficient of $z^n$ left over after subtracting the blocks of weights
below $n$. This triangular inversion gives
\begin{equation}\label{qe:triangular}
 \mathcal G_H(z):=\frac{H(z)}{(1-z)^{2s}}
 =\sum_{n\ge0} b_n(c,H) B_n(z),\qquad
 B_n(z)=z^n B_n^{s,s}(z).
\end{equation}
Use the vacuum quotient for $n=0$. By \eqref{eq:ward} and
nondegeneracy of the Gram forms for $c>1$, the map
\[
 M_I(c):\mathcal H_s\longrightarrow\mathbb C^I,\qquad
 H\longmapsto (b_n(c,H))_{n\in I}
\]
has entries in $\mathbb Q(c)$ in the basis \eqref{low:basis}, regular
for $c>1$. Only coefficients through degree $\max I$ enter the map.
For the actual correlator, $p_n=0$ at positive weight implies vanishing
of the corresponding primary projection and hence $b_n(c,H)=0$.
Since the actual $H$ satisfies $H(1)=1$, it gives a nonzero vector
in the kernel of $M_I(c)$.

\bmhead{The limit at each fixed level}
We take $c\to\infty$ at fixed weights and fixed descendant level.
For intermediate weight $h>0$ put $A_j=L_j/\sqrt c$ for $|j|\ge2$,
leaving $L_0,L_{\pm1}$ unscaled. Use the ordered monomial basis with all
$L_{-1}$ on the right. At every fixed level the Gram matrix in this
basis tends to a diagonal matrix. Its entry for a word containing $a$
copies of $L_{-1}$ and $m_j$ copies of $A_{-j}$ is
\begin{equation}\label{qe:gram}
 a!(2h)_a\prod_{j\ge2}m_j!
 \left(\frac{j(j^2-1)}{12}\right)^{m_j}.
\end{equation}
Here $(x)_a$ is the rising factorial.

To prove this, first observe that the matrix element of any fixed word
in these modes between unit highest-weight vectors of weight $h$ stays
bounded as $c\to\infty$. Order negative modes to the left and positive
modes to the right, with $L_0$ in between. Each commutator is a linear
combination of shorter words with bounded coefficients, including
commutators of $L_{\pm1}$ with the scaled modes. Induction on word
length and then on the number of inversions reduces the assertion to
ordered words, whose matrix elements are zero or powers of $h$.

Now commute the positive scaled modes past the negative scaled modes in
a Gram entry. In $[A_i,A_{-j}]$ for $i,j\ge2$ only the central term
$\delta_{ij}i(i^2-1)/12$ survives, since the other term has a factor
$c^{-1/2}$ or $c^{-1}$ multiplying a bounded matrix element. An
unpaired positive scaled mode acting on $L_{-1}^a|h\rangle$ gives
$O(c^{-1/2})$ in norm. Indeed, commuting its unscaled counterpart
through the $L_{-1}$'s produces no central terms and leaves only
descendants made with $L_{-1}$, of fixed norm. The adjoint argument
applies on the other side. Thus only complete pairings of equal indices
survive. Their multiplicities give the factors $m_j!$, and the remaining
$L_{\pm1}$ pairing gives $a!(2h)_a$. In the vacuum quotient $a=0$ and
the same proof applies.

All diagonal entries in \eqref{qe:gram} are nonzero. The unscaled Ward
pairings in \eqref{eq:ward} are independent of $c$, so in the scaled
basis every component involving a high mode tends to zero. The component
on $L_{-1}^a|h\rangle$ is $(h)_a$. Continuity of finite matrix inversion
therefore gives, coefficient by coefficient,
\[
 B_h(z)\longrightarrow k_h(z)=z^h\,{}_2F_1(h,h;2h;z)
 \quad(h>0),\qquad B_0(z)\longrightarrow k_0(z)=1.
\]
This is the global block limit at fixed weights \cite{Perlmutter}. Consequently $M_I(\infty)$ is obtained by the same triangular inversion
with $k_h$ in place of $B_h$. This limit concerns finitely many entries
of a matrix on the entire crossing space. It requires no family of
theories or bounds on their OPE coefficients.

\bmhead{A residue formula for the global coefficients}
The reason for choosing $2s$ missing weights will now become clear.
For each fixed crossing polynomial $H$, the normalized global
coefficients $\binom{2n-2}{n-1}b_n(\infty,H)$ at positive even
weights $n\ge2$ are values of a polynomial of degree at most $2s-1$
in the global Casimir $n(n-1)$. We extract them by pairing with a
second eigenfunction of the same Casimir.

Fix $0\ne H\in\mathcal H_s$ and put
\[
 F(x)=\mathcal G_H(1/x)=\frac{H(x)}{x^{2s}(x-1)^{2s}}.
\]
Then $F(1-x)=F(x)$ and $F$ is bounded at infinity. If $F$ were regular
at one it would also be regular at zero, hence constant. This would give
$H(z)=C(1-z)^{2s}$, forcing $C=0$ by reflection. Thus at one $F$ has
principal part $\sum_{j=1}^d u_{-j}(x-1)^{-j}$, with $1\le d\le2s$
and $u_{-d}\ne0$.

Write $P_m^{\rm Leg}$ for the Legendre polynomial normalized to be one
at one. For $n\ge2$ we claim
\[
 \binom{2n-2}{n-1} b_n(\infty,H)
 =\operatorname*{Res}_{z=0}
 \mathcal G_H(z)P_{n-1}^{\rm Leg}(2/z-1)\frac{\dd z}{z^2}.
\]
Indeed the operator $z^2\partial_z((1-z)\partial_z)$ is self-adjoint for
the residue pairing with measure $\dd z/z^2$ by formal integration by
parts. Its eigenvalue on $k_h$ is $h(h-1)$. By the Legendre equation
the polynomial in $1/z$ on the right has eigenvalue $n(n-1)$, distinct
from that of every other nonnegative integer weight, including zero
and one. Its leading term is $\binom{2n-2}{n-1}z^{1-n}$, giving the
stated pairing with $k_n$.

Under $x=1/z$, $\dd z/z^2=-\dd x$, so the residue equals the sum of the
residues of $F(x)P_{n-1}^{\rm Leg}(2x-1)\dd x$ at zero and one.
Reflection contributes a sign from the differential and $(-1)^{n-1}$
from the Legendre polynomial. The residues are therefore equal for even
$n$. Rodrigues' formula gives
\[
 [v^r]P_{n-1}^{\rm Leg}(1+2v)
 =\binom{n-1}{r}\binom{n+r-1}{r}
 =\frac{\prod_{j=1}^{r}\bigl(n(n-1)-j(j-1)\bigr)}{(r!)^2}.
\]
Thus for positive even $n$,
\begin{equation}\label{qe:residue}
 \binom{2n-2}{n-1} b_n(\infty,H)
 =2\sum_{r=0}^{d-1}u_{-r-1}
 \frac{\prod_{j=1}^{r}\bigl(n(n-1)-j(j-1)\bigr)}{(r!)^2}.
\end{equation}
The right side is a polynomial in $X=n(n-1)$ of degree $d-1\le2s-1$
with leading coefficient $2u_{-d}/((d-1)!)^2\ne0$. It cannot vanish
at the $2s$ distinct values of $X$ from any allowed $I$. This proves
full column rank of $M_I(\infty)$.

\bmhead{Computing the exceptional set}
For each $2s$-element subset $I$ of $\{2,4,\ldots,200s\}$ compute
$M_I(c)$ by \eqref{qe:triangular} on the basis \eqref{low:basis}.
Form the gcd in $\mathbb Q[c]$ of the reduced numerators of all nonzero
minors of order $\dim\mathcal H_s$. At least one such minor has a
nonzero limit at infinity, so the gcd is a nonzero polynomial. Isolate
its real roots greater than $31$, taking the empty set for a constant
gcd, and let $E_s$ be the union over $I$.

The entries are regular for $c>1$. A rank drop at $c>31$ therefore
forces all the corresponding numerators to vanish, so $c\in E_s$.
Combined with the range $c\le31$ already established, this proves
\eqref{eq:qexplicit} off $E_s$ in Theorem~\ref{th:quant}. Membership
in $E_s$ alone implies neither the existence of a theory nor a failure
of the bound.

As a check, we verify the elementary estimates above and compare
\eqref{qe:residue} with direct triangular
inversion of the global blocks for every basis vector at $1\le s\le8$
and every even $2\le n\le6s+6$, a total of $564$ exact comparisons.
The construction of $E_s$ is finite for each $s$ and does not require
these checks.

\subsection{Finite rank tests at a fixed central charge}\label{sec:qrank}

Fix $c\in E_s$, so that $A>1$. Our remaining goal is a positive
lower bound on $\delta$ that works for every theory at this $c$ with
the given first current weight. The argument in \secref{sec:rank}
excludes $\delta=0$ in one theory at a time. We now extract from it
an inequality between dimensions that holds in an entire neighborhood
of $A$, including $A$ itself. This lets us test it using the chiral
trace without first deciding whether the limiting measure has an atom.

Keep $s$ for the first current weight. We formulate the tests for
any integer $r>A$, which may differ from $s$. To interpret them as
dimension bounds in a theory, we require $p_r>0$ and choose a unit
Hermitian current $W$ of weight $r$. At fixed right highest weight
$R$ write $U_x=\Prim_{x,R}$, with $U_x=0$ for $x<0$. Fix an integer
$B>A+1$ and put $D_0=2r+B$.

For a unit vector in $U_x$, $|x-A|<1$, suppose that every primary projection to a negative shift vanishes. It suffices to impose this for shifts $-B,\ldots,-1$. By \eqref{eq:rational}--\eqref{eq:ward}, the mixed correlator then satisfies
\begin{equation}\label{eq:qforward}
 \frac{Q(z)}{(1-z)^{2r}}
   =\sum_{j\ge0} b_j z^j B_{x+j}^{r,x}(z),\qquad
 \deg Q\le D_0,\qquad Q(1)=1 .
\end{equation}
The superscripted blocks again have their leading powers removed.
In the correlator, $b_j$ is the squared norm of the projection onto
$U_{x+j}$. A vanishing projection removes the entire family.
For a necessary test we allow arbitrary complex coefficients, retaining
only the stated linear conditions. At order $L$ we match powers
through $z^L$ with the same numerator degree bound and normalization.
Triangular inversion eliminates the block coefficients.

\bmhead{Away from the central point}
Choose a rational $0<\eta<1$, a finite $F\subset\mathbb Z_{\ge0}$ and an order $L$ containing all its indices. Require that \eqref{eq:qforward} with $b_j=0$ for $j\in F$ be inconsistent to order $L$ for every real $x$ with $0<|x-A|<\eta$. Write $D_-=\{-B,\ldots,-1\}$. Then
\begin{equation}\label{eq:qpunct}
 \dim U_x\le \sum_{j\in D_-\cup F}\dim U_{x+j}
 \qquad(0<|x-A|<\eta).
\end{equation}
Otherwise the maps $\Pi_{U_{x+j}}W_{-j}$ on $U_x$ for these shifts have a common nonzero kernel. A unit vector there gives a solution of the forbidden system.

\bmhead{At the central point}
Choose $M\ge D_0$ and $T\subseteq\{0,\ldots,M\}$. Require inconsistency at $x=A$ through order $M$ in \eqref{eq:qforward} with $b_n=0$ for $n\in T$. The same kernel argument gives
\begin{equation}\label{eq:qcenter}
 \dim U_A\le\sum_{k\in D_-}\dim U_{A+k}
       +\sum_{n\in T}\rank T_n,\qquad
 T_n=\Pi_{U_{A+n}}W_{-n}|_{U_A}.
\end{equation}
Here $T$ is the set of shifts tested at $A$, and $T_n$ is the coupling
map for shift $n$. We can always use $\rank T_n\le\dim U_{A+n}$. If the
target itself is large, testing the adjoint map can give a stronger bound.

\bmhead{The reverse test}
We now start from $U_{A+n}$ and single out the coupling back to $U_A$.
Normalizing this channel to one explains the change from $Q(1)=1$
to $d_0=1$ below. For a finite $F_n\subset\mathbb Z_{\ge0}$ require
inconsistency of
\begin{equation}\label{eq:qreverse}
\begin{aligned}
 \frac{Q_n(z)}{(1-z)^{2r}}&=\sum_{k\ge0}d_k z^k B_{A+k}^{r,A+n}(z),
 &\deg Q_n&\le 2r+B+2n,\\
 d_0&=1,\qquad d_k=0\quad(k\in F_n).
\end{aligned}
\end{equation}
The truncation must include the constant term and all indices in $F_n$. There is no condition on $Q_n(1)$. This test implies
\begin{equation}\label{eq:qrevrank}
 \rank T_n\le\sum_{k\in D_-\cup F_n}\dim U_{A+k}.
\end{equation}
Indeed, take the common kernel in $U_{A+n}$ of the maps
$\Pi_{U_{A+k}}W_{n-k}$ for $k\in D_-\cup F_n$. The shift is $k-n$.
For a unit vector $V$ in this kernel, $z^n\mathcal F_V(z)$ has no
negative powers. Its constant coefficient is $\|T_n^\dagger V\|^2$,
since the lower intermediate families have been removed. If this
coefficient is nonzero, dividing by it gives \eqref{eq:qreverse}.
The degree bound follows from \eqref{eq:rational} with $B_0=B+n$,
followed by multiplication by $z^n$.

Thus the common kernel lies in $\ker T_n^\dagger$. Taking codimensions
proves \eqref{eq:qrevrank}, also for $n=0$. The argument requires
no lower bound on nonzero couplings.

\bmhead{Combining the tests}
Insert the chosen rank bounds in \eqref{eq:qcenter}. For each shift
$k$ add the multiplicities of that shift on the right of the resulting
bound and of \eqref{eq:qpunct}. Call their sum $m_k$. Since all
dimensions are nonnegative, the enlarged right side works both at $A$
and away from it. We obtain a single inequality with only finitely
many nonzero $m_k$,
\begin{equation}\label{eq:qdim}
 \dim\Prim_{x,R}\le\sum_k m_k\,\dim\Prim_{x+k,R}
 \qquad(|x-A|<\eta)
\end{equation}
for every $R$. We call the finite data passing these tests a certificate for \eqref{eq:qdim}.

At algebraic $c$, validity of the certificate is decidable. All intermediate weights on the right in \eqref{eq:qforward} and \eqref{eq:qreverse} are positive. At the central point one compares ranks over the field of real algebraic numbers. In the punctured interval the entries are rational functions of $x$ over that field with no poles there. Isolate the real zeros of the nonzero minor numerators of both the coefficient and augmented matrices, including denominator zeros in the partition if necessary. Compare ranks on each open component by a sample point and separately at each root in the domain. In particular this test detects isolated points of consistency. All finite data and all choices between the direct and reverse bounds can be enumerated.

\subsection{From dimension bounds to finitely many moments}\label{sec:qmoments}

To test \eqref{eq:qdim} we need to concentrate the trace near $A$
using finitely many Laplace moments. A polynomial in $e^{-h}$ does
both. We also need it to stay nonnegative when evaluated at $h-k$,
since the targets are shifted by $k$. This explains the dependence
on the largest positive shift in the choice of $b$ below.

Let $K=\max(\{0\}\cup\{k:m_k>0\})$ and fix the rational number
$b=1/[2(1+3^K)^2]$, so $0<b<(1+e^K)^{-2}$. For integers $n\ge1$ set
\begin{equation}\label{eq:qkernel}
 f_n(h)=e^{-h}\big[1-b(e^{-h}-e^{-A})^2\big]^n,\qquad
 \theta=1-b e^{-2A}(1-e^{-\eta})^2.
\end{equation}
For $h\ge-K$ we have $0\le f_n(h)\le e^{-h}$. If $h\ge0$ and $|h-A|\ge\eta$, the distance of $e^{-h}$ from $e^{-A}$ is at least $e^{-A}(1-e^{-\eta})$. Thus $f_n(h)\le\theta^n e^{-h}$ there, with $0<\theta<1$.

For $|x-A|<\eta$ multiply \eqref{eq:qdim} by $\omega(u)\chi_R(u) f_n(x)$ and sum over $x,R$. Here $\omega(u)$ and $\chi_R(u)$ are the two-temperature factors of \secref{sec:qdouble}. At each fixed shift $k$, the map $x\mapsto x+k$ is injective and the right module is unchanged. We may therefore enlarge the target sum to all weights $h\ge0$, using $f_n(h-k)\ge0$. On the complement of the source interval use the preceding decay estimate. This proves
\[
 \int f_n\,\dd\mu_u\le
 \sum_k m_k\int f_n(h-k)\dd\mu_u(h)+\theta^n L_u(1).
\]
All sums converge since $f_n(h-k)\le e^k e^{-h}$ for $h\ge0$ and relevant $k$.

Define
\[
 a_{n,j}=[X^{j-1}]\big[1-b(X-e^{-A})^2\big]^n,
 \qquad 1\le j\le 2n+1 .
\]
Thus $f_n(h)=\sum_{j=1}^{2n+1}a_{n,j}e^{-jh}$, with no constant term
and $a_{n,2n+1}=(-b)^n$.
Expand at fixed $n$ before taking $u\downarrow0$ in \eqref{eq:qtransform}.
A shift of the argument contributes the factor $e^{jk}$ to the $j$th
moment, giving the necessary condition
\begin{equation}\label{eq:qmoment}
 \sum_{j=1}^{2n+1}a_{n,j}
 \left(1-\sum_k m_k e^{jk}\right)L(j)
 \le\theta^n L(1).
\end{equation}
Only the moments $L(1),\ldots,L(2n+1)$ enter. By \eqref{eq:qtransform}
these require the chiral trace only at $\beta=4\pi^2/j$ for those
integers $j$. The argument uses convergence of the transforms
only at the corresponding integer arguments, so it requires no convergence of singleton masses.

The next lemma explains why finite moments suffice. If a candidate
measure has the atomic structure forced by the borderline growth rate,
we can choose the target shifts to miss every atom at an integer
offset from $A$. As $n$ increases the source atom then produces a
strict violation at some finite order.

\begin{lemma}\label{lem:qseparate}
Keep $c$ fixed as in \secref{sec:qrank}, so $A=(c-1)/24>1$. Let $\rho$ be a positive Radon measure on $[0,\infty)$ with $\int e^{-h}\dd\rho(h)<\infty$. Suppose that
\begin{equation}\label{eq:qatom}
\begin{gathered}
 \inf\supp\rho=A,\qquad \rho(\{A\})>0,\\
 S=\{j\in\mathbb Z_{\ge0}:\rho(\{A+j\})>0\}
 \subseteq\{0\}\cup\bigcup_{i=1}^q d_i\{m^2:m\in\mathbb N\},
\end{gathered}
\end{equation}
for finitely many positive squarefree integers $d_i$. For every integer $r>A$ there is a certificate as in \secref{sec:qrank} and a finite $n\ge1$ such that \eqref{eq:qmoment} fails strictly with $L(j)=\int e^{-jh}\dd\rho(h)$.
\end{lemma}

\begin{proof}
We choose the tests so that every shift $k$ with $m_k>0$ lies outside $S$. The measure need not arise from a theory.

First, the complement of $S$ in the nonnegative integers is unbounded, since $S$ has $O(\sqrt L)$ elements up to $L$. Lemma~\ref{lem:moving}, with external variable $x$ and current weight $r$, excludes a solution of \eqref{eq:qforward} over $\mathbb C(x)$ supported on $S$. Lemma~\ref{lem:linear} gives a finite order $L$ with inconsistency away from a finite set of specializations. Take $F=\{0,\ldots,L\}\setminus S$ and choose a sufficiently small rational $\eta>0$ to avoid every exceptional point other than $A$ in $|x-A|<\eta$. This gives the punctured test.

For the central test put $d=r-A$. If $d\notin S$, including the case of nonintegral $d$, take $M=D_0$ and $T=\{0,\ldots,M\}$. Vanishing through this order forces the entire numerator to vanish, contrary to $Q(1)=1$. If $d\in S$, omit precisely $d$ from $T$ and allow $M\ge D_0$ to increase. Note that $0<d<D_0$. The only allowed channel through order $M$ would give
\[
 Q(z)=b_d G_*(z)\pmod {z^{M+1}},\qquad
 G_*(z)=(1-z)^{2r}z^d B_r^{r,A}(z).
\]
Lemma~\ref{lem:block} applies with $K_0=r$, external weight $A$, current weight $r$ and $m=0$. The squared transverse radius is $2A-A^2/(2r)>0$, so $G_*(z)\to0$ as $z\uparrow1$. If $G_*$ is a polynomial of degree at most $D_0$, the identity through $M=D_0$ gives $Q(1)=0$. Otherwise take $M>D_0$ with $[z^M]G_*\ne0$. Then $b_d=0$ and again $Q(1)=0$. In either case a finite test succeeds.

For $n\in T\setminus S$ use the direct dimension bound. For $n\in T\cap S$ we have $A+n\ne r$ by construction. Lemma~\ref{lem:fixed} with $H=A+n$ and current weight $r$ excludes a solution of \eqref{eq:qreverse} supported on $S$, with no normalization at one. By Lemma~\ref{lem:linear}, finitely many zeros at indices outside $S$ already suffice, giving the desired $F_n$. This includes $n=0$ whenever it belongs to $T$. The exceptional channel $H=r$ of Lemma~\ref{lem:fixed} has thus been avoided.

The certificate just obtained uses only shifts outside $S$, and the negative shifts land below the support. Hold this certificate fixed and let the index $n$ in \eqref{eq:qkernel} tend to infinity. For each relevant $k$, including $k=0$ on the left,
\[
 f_n(h-k)\longrightarrow e^{-A}\mathbf 1_{\{A+k\}}(h),
 \qquad 0\le f_n(h-k)\le e^k e^{-h}\quad(h\ge0).
\]
Dominated convergence applies by the integrability hypothesis. The difference between the left and right sides of \eqref{eq:qmoment} tends to
\[
 e^{-A}\left(\rho(\{A\})-\sum_km_k\rho(\{A+k\})\right)
 = e^{-A}\rho(\{A\})>0.
\]
In particular some finite $n$ detects a strict violation. The choice of the finite data in this proof need not be efficient. In the search below we enumerate all possible orders $M$ and sets $T$, so no decision about whether $G_*$ is a polynomial is required.
\end{proof}

\subsection{A terminating search for a uniform bound}\label{sec:qsearch}

Fix $s\ge3$, $c\in E_s$ and $\delta_0=1/(125s)<c-1$. It suffices to consider theories with $\delta\le\delta_0$. We will test finite prefixes of the sequence of multiplicities. Each successful test either excludes every theory with that prefix or supplies a common positive lower bound on $\delta$ for those theories. The key point is to prove that finitely many successful tests cover all possibilities.

From \eqref{eq:qheat} at $\beta=h^{-1/2}$ we have, for integers $h\ge1$,
\begin{equation}\label{eq:qbound}
 p_h\le e^{\sqrt h} D(1/\sqrt h)
 \le\exp\!\left(\left[1+\frac{\pi^2(1+\delta_0)}6\right]\sqrt h\right)
 \le B_h^*:=2^{5\lceil\sqrt h\rceil}.
\end{equation}
The last inequality uses $\pi^2<10$, $\delta_0\le1/375$ and $\log 2>2/3$.

Let $\mathcal X$ consist of \emph{all} sequences of integers
$0\le p_h\le B_h^*$ with $p_1=\cdots=p_{s-1}=0$ and $p_s\ge1$.
A prefix of length $N$ specifies $p_1,\ldots,p_N$. Each allowed
prefix has a nonempty finite list of possible next entries.

We need not decide which of these sequences come from CFTs. On each
one define $P$ by \eqref{eq:P} and $L$ by the right side of
\eqref{eq:qtransform}. The bound on $p_h$ ensures local uniform
convergence of $P$ at positive inverse temperatures, even before
we know whether $L$ is the transform of a positive measure.

\bmhead{Four tests on prefixes}
A successful test marks every extension of the prefix. The first test
records a positive lower bound. The remaining three exclude a prefix
when all its extensions violate positivity of the transform, crossing of the first
current, or a moment inequality from a current above $A$, respectively.

\begin{enumerate}
\item Choose positive rationals $\beta,d$ with $d\le\delta_0$. If
\[
 1-e^{-\beta}+\sum_{h=1}^N p_h e^{-\beta h}>
 \sqrt{2\pi/\beta}\exp\!\left(\beta/24+\pi^2d/(6\beta)\right),
\]
record $d$. In any theory with this prefix, \eqref{eq:qheat} implies $\delta>d$.

\item Choose a finite list of positive rational $t_i$ and rational $\lambda_i$ with $\sum_i\lambda_i e^{-t_i h}\ge0$ for all $h\ge0$. For a common denominator $D$ of the $t_i$, this condition is nonnegativity of $\sum_i\lambda_i v^{Dt_i}$ on $[0,1]$ and is decidable by real root isolation. Exclude if $\sum_i\lambda_i L(t_i)<0$ is certified for all extensions, by \secref{sec:qdouble}.

\item Test the existence of $H\in\mathcal H_s$ with $H(1)=1$ and $b_j(c,H)=0$ for every $1\le j\le N$ with $p_j=0$, using \eqref{qe:triangular}. Exclude if the finite affine system is inconsistent.

\item For an integer $A<r\le N$ with $p_r>0$, choose a certificate from \secref{sec:qrank} and a positive integer $n$. Exclude if a strict violation of \eqref{eq:qmoment} is certified for all extensions. The known nonzero multiplicity is essential to the use of the corresponding current.
\end{enumerate}

\bmhead{Uniform error estimates}
All choices above have finite encodings. Algebraic decisions are made
exactly. For tests 2 and 4, the prefix determines only part of each
value $L(t_i)$. We bound the unknown tail uniformly over all extensions
and use outward rational enclosures to certify strict inequalities.

For each fixed $t_i$ set $\alpha=4\pi^2/t_i$. Choose a rational
$0<a<\alpha$ independently of the prefix length, for instance $a=36/t_i$,
and put $H_0=\max(1,\lceil(20/a)^2\rceil)$. For $h\ge H_0$ we have
\[
 \log B_h^*\le5(\sqrt h+1)\log2\le 10\sqrt h\le ah/2.
\]
Thus the unknown tail of $P(\alpha)$ is nonnegative and bounded by
\begin{equation}\label{eq:qtail}
 \sum_{N<h<H_0} B_h^* e^{-ah}
 +\frac{\exp[-a\max(N+1,H_0)/2]}{1-e^{-a/2}}.
\end{equation}
This tends to zero with $N$. Multiply the resulting interval by the positive prefactor in \eqref{eq:qtransform}. Both endpoints are needed when forming signed combinations of the $L(t_i)$. Algebraic numbers, $\pi$, exponentials and positive square roots admit rational enclosures of arbitrarily small width, for example by root isolation, series with rational remainder bounds and bisection. All divisions here have known nonzero denominators. For a given prefix and a finite test we can approximate the endpoints of the resulting error interval to any prescribed accuracy. We never need to decide equality of transcendental numbers.

If an infinite sequence strictly violates one of the necessary inequalities, then for sufficiently long prefixes and sufficiently high finite precision the violation is certified. For type 1 this follows from convergence of the partial sums. For types 2 and 4 it follows from \eqref{eq:qtail} at finitely many fixed arguments.

\bmhead{Exclusion of an infinite unmarked path}
Suppose an infinite sequence has no prefix that can ever be marked.
We show that the first three tests then force precisely the measure
and current needed for the fourth test to succeed.

Failure to obtain a mark of type 1 gives
\begin{equation}\label{eq:qborder}
 P(\beta)\le\sqrt{2\pi/\beta}\,e^{\beta/24}\qquad(\beta>0).
\end{equation}
Otherwise continuity would give a rational $\beta>0$ and a small positive rational $d\le\delta_0$ preserving a strict violation, already visible in a finite partial sum. Taking $\beta=1/L$ now gives $M(L)\le eP(1/L)=O(\sqrt L)$.

The second test allows us to reconstruct a positive Radon measure
with transform $L(t)$. We first work on $[0,1]$ with $x=e^{-h}$ and
a factor $e^{-ah}$ to keep the total mass finite. For a positive
rational $a$ define a functional on finite rational linear combinations
of $x^q$, $q\in\mathbb Q_{\ge0}$, by
\[
 \mathcal L_a(x^q)=L(a+q).
\]
The distinct powers are linearly independent by clearing their exponent denominators. Absence of a mark of type 2 gives positivity, by putting $x=e^{-h}$ and multiplying by $e^{-ah}$. Comparison with rational constants above and below the range gives $|\mathcal L_a(f)|\le L(a)\|f\|_\infty$. Since the domain contains all polynomials with rational coefficients, it is uniformly dense. The continuous extension is real linear and positive. Indeed one may add arbitrarily small positive rational constants to uniform approximants of a nonnegative function to keep them nonnegative.

The Riesz representation theorem gives a finite positive measure $\xi_a$ on $[0,1]$. Sending rational $q\downarrow0$ in $\int x^q\dd\xi_a=L(a+q)$ gives $\xi_a((0,1])=L(a)=\xi_a([0,1])$ by continuity and dominated convergence. There is no mass at zero. Push forward by $h=-\log x$ and multiply by $e^{ah}$ to obtain a positive Radon measure $\rho_a$ with transform $L(t)$ for $t\ge a$, first at rational shifts and then by continuity.

For two choices of $a$, tilt both measures by $e^{-a'h}$ with $a'$ the larger parameter. The resulting finite measures, pushed to $[0,1]$ by $x=e^{-h}$, have identical nonnegative integer moments and hence agree by polynomial density. Removing the tilt and letting $a\downarrow0$ gives a single positive $\rho$ with transform $L(t)$ for every $t>0$. In particular $\int e^{-h}\dd\rho(h)=L(1)<\infty$.

The vacuum term and \eqref{eq:qborder} imply
\[
 \sqrt{2\pi/t}\, e^{-At+A\beta}(1-e^{-\beta})
 \le L(t)\le e^{-At+(A+1/24)\beta},\qquad \beta=4\pi^2/t .
\]
Thus $-\lim_{t\to\infty}t^{-1}\log L(t)=A$. Any positive mass on a compact interval below $A$ would contradict the upper bound. A strictly larger lower support edge $a_0$ would give $L(t)\le e^{-(t-1)a_0}L(1)$ for $t\ge1$, contradicting the lower bound. Hence $\inf\supp\rho=A$.

Absence of marks of type 3 forces unboundedly many nonzero $p_h$. Indeed, the nonempty affine spaces of solutions for $H$ form a nested sequence in a fixed finite-dimensional space. Once their dimension stabilizes they coincide. A common solution therefore exists.

If only finitely many $p_h$ were nonzero, \eqref{qe:triangular} for this solution would be a finite sum of blocks, including the vacuum. With $K_0=0$, external weight $s$ and transverse squared radius $2s$, Lemma~\ref{lem:block} applies to every one of them. Their series converge for $0<z<1$ by that lemma. Multiplication by $(1-z)^{2s}$ gives zero in the limit $z\uparrow1$. This contradicts $H(1)=1$. The argument requires neither physical three-point coefficients for the sequence nor a limit of such coefficients.

Translate $\rho$ by $-A$ to a positive measure $\sigma$ on $[0,\infty)$. Its transform is $e^{At}L(t)=\sqrt{2\pi/t}\,e^{A\beta}P(\beta)$, precisely \eqref{eq:G}. We have now recovered all the hypotheses used in the proof of \eqref{eq:squares} in \secref{sec:fourier}. In detail, the transform identity and $M(L)=O(\sqrt L)$ yield the Gaussian identity \eqref{eq:gauss}. Positivity, $A>1$, integer multiplicities and unbounded current weights give the bounded-gap argument and the positive mass at the origin. The translated point measures and the positive definite function argument of Lemmas~\ref{lem:translate} and \ref{lem:pd} then give the square classes. These steps require only the properties just derived for the candidate sequence. We conclude \eqref{eq:qatom} for $\rho$.

Choose $r>A$ with $p_r>0$. Lemma~\ref{lem:qseparate} gives a certificate and a finite $n$ with a strict violation of \eqref{eq:qmoment}. A sufficiently long prefix contains $r$ and, by \eqref{eq:qtail}, certifies this violation at finite precision. It receives a mark of type 4, a contradiction.

\bmhead{Termination and the returned number}
A search at one fixed precision could miss a strict violation. We therefore enumerate triples consisting of an allowed prefix, a finite test and a positive integer specifying the precision. Use a separate task at each precision. A task checks the hypotheses of its test and attempts the certification at that precision. If the interval is inconclusive, this task returns without marking anything. At stage $j$ advance each of the first $j$ tasks by one step, retaining previous work. This schedule eventually completes every finite certification. It requires no prior bound on the truncations in the rank tests and no knowledge of $S$ or of the primes used in \secref{sec:kac}.

After each stage, test whether the finite list of marks covers $\mathcal X$. An empty list does not cover. Otherwise enumerate the allowed prefixes of the greatest length yet marked and check that each has a marked prefix, possibly itself. Include the marks of type 1 in this test. Each coverage check is finite by \eqref{eq:qbound}.

Suppose the procedure never stops. Consider the tree of prefixes for which neither the prefix itself nor any shorter prefix is ever marked. If the depth were bounded, all prefixes at some finite level would be covered by finitely many eventual marks. The procedure would stop once the last of those marks was registered. Hence this finitely branching tree has nodes of arbitrarily large depth. Successively choosing a child with arbitrarily deep extensions produces an infinite unmarked path, which we have just excluded.

At termination let $\varepsilon_{s,c}$ be the minimum of $\delta_0$ and the finitely many type 1 labels in the cover, using $\delta_0$ alone if there are none. A theory with $\delta\le\delta_0$ cannot receive any of the exclusion marks, so it must satisfy one of the recorded lower bounds. A theory with $\delta>\delta_0$ satisfies the desired bound immediately. Finally compute
\[
 \varepsilon_s=\min\left(\{1/(125s)\}\cup
       \{\varepsilon_{s,c}:c\in E_s\}\right).
\]
This is a positive rational number even if $E_s$ is empty. The construction of $E_s$ in \secref{sec:qexceptions} and the terminating searches above give a single algorithm with input $s\ge3$. Together with the two low-weight cases this proves Theorem~\ref{th:quant}.


\begin{thebibliography}{99}
\setlength{\rightskip}{0pt plus 1.7em}
\bibitem{Ginsparg}
P.~Ginsparg, \emph{Applied conformal field theory},
Les Houches lectures (1988), Section~8,  \arx{hep-th/9108028}.

\bibitem{Teschner}
J.~Teschner,
\emph{Liouville theory revisited},
Class. Quantum Grav. \textbf{18} (2001), R153--R222, \arx{hep-th/0104158}. See Eq.~(59) in the arXiv version.

\bibitem{AB}
A.~Antunes and C.~Behan,
\emph{Coupled minimal conformal field theory models revisited},
Phys. Rev. Lett. \textbf{130} (2023), 071602, \arx{2211.16503}.

\bibitem{ABII}
A.~Antunes and C.~Behan,
\emph{Coupled minimal models revisited II: Constraints from permutation symmetry},
SciPost Phys. \textbf{18} (2025), 132, \arx{2412.21107}.

\bibitem{AR}
A.~Antunes and J.~Rong,
\emph{Irrational CFTs from coupled anyon chains with non-invertible symmetries?}
SciPost Phys. \textbf{21} (2026), 005, \arx{2507.14280}.

\bibitem{CLY}
S.~Collier, Y.-H.~Lin and X.~Yin,
\emph{Modular bootstrap revisited},
JHEP \textbf{09} (2018), 061, \arx{1608.06241}.

\bibitem{BLS}
J.-B.~Bae, S.~Lee and J.~Song,
\emph{Modular constraints on conformal field theories with currents},
JHEP \textbf{12} (2017), 045, \arx{1708.08815}.

\bibitem{FRvR}
M.~Ferragatta, F.~Russo and B.~C.~van Rees,
\emph{Searching for non-rational Virasoro CFTs with the modular bootstrap},
\arx{2612.22731}.

\bibitem{MZ}
D.~Maz\'a\v{c} and Z.~Zheng,
\emph{1d bootstrap is all you need},
 \arx{2612.41365v2}.

\bibitem{PQ}
S.~Pal and J.~Qiao,
\emph{Lightcone modular bootstrap and Tauberian theory: a Cardy-like formula for near-extremal black holes},
Ann. Henri Poincar\'e \textbf{26} (2025), 787--844, \arx{2307.02587v2}. The discussion of conserved currents cited here is in Section~3 of the arXiv version.

\bibitem{BPZ}
A.~A.~Belavin, A.~M.~Polyakov and A.~B.~Zamolodchikov,
\emph{Infinite conformal symmetry in two-dimensional quantum field theory},
Nucl. Phys. B \textbf{241} (1984), 333--380.

\bibitem{PRER}
D.~Pappadopulo, S.~Rychkov, J.~Espin and R.~Rattazzi,
\emph{OPE convergence in conformal field theory},
Phys. Rev. D \textbf{86} (2012), 105043, \arx{1208.6449}.

\bibitem{ABGH}
C.~T.~Asplund, A.~Bernamonti, F.~Galli and T.~Hartman,
\emph{Entanglement scrambling in 2d conformal field theory},
JHEP \textbf{09} (2015), 110, \arx{1506.03772}.

\bibitem{BS}
P.~Bouwknegt and K.~Schoutens,
\emph{$\mathcal W$-symmetry in conformal field theory},
Phys. Rep. \textbf{223} (1993), 183--276, \arx{hep-th/9210010}.

\bibitem{CHM}
A.~Castro, T.~Hartman and A.~Maloney,
\emph{The gravitational exclusion principle and null states in anti-de Sitter space},
Class. Quantum Grav. \textbf{28} (2011), 195012, \arx{1107.5098}.

\bibitem{AGL}
A.~Antunes, V.~Gon\c{c}alves and G.~Lage,
\emph{Back to the chiral Bootstrap},
 \arx{2612.37708}.

\bibitem{Cardy}
J.~L.~Cardy,
\emph{Operator content of two-dimensional conformally invariant theories},
Nucl. Phys. B \textbf{270} (1986), 186--204.

\bibitem{MuZ}
B.~Mukhametzhanov and A.~Zhiboedov,
\emph{Modular invariance, Tauberian theorems, and microcanonical entropy},
JHEP \textbf{10} (2019), 261, \arx{1904.06359}.

\bibitem{PS}
S.~Pal and Z.~Sun,
\emph{Tauberian-Cardy formula with spin},
JHEP \textbf{01} (2020), 135, \arx{1910.07727}.

\bibitem{BOSW}
N.~Benjamin, H.~Ooguri, S.-H.~Shao and Y.~Wang,
\emph{Light-cone modular bootstrap and pure gravity},
Phys. Rev. D \textbf{100} (2019), 066029, \arx{1906.04184}.

\bibitem{PQR}
S.~Pal, J.~Qiao and S.~Rychkov,
\emph{Twist accumulation in conformal field theory. A rigorous approach to the lightcone bootstrap},
Commun. Math. Phys. \textbf{402} (2023), 2169--2214, \arx{2212.04893}.

\bibitem{Higher}
N.~Afkhami-Jeddi, K.~Colville, T.~Hartman, A.~Maloney and E.~Perlmutter,
\emph{Constraints on higher spin CFT$_2$},
JHEP \textbf{05} (2018), 092, \arx{1707.07717}.

\bibitem{PQvR}
S.~Pal, J.~Qiao and B.~C.~van Rees,
\emph{Universality of the microcanonical entropy at large spin},
Commun. Math. Phys. \textbf{406} (2025), 302, \arx{2505.02897}.

\bibitem{FQS}
D.~Friedan, Z.~Qiu and S.~Shenker,
\emph{Details of the non-unitarity proof for highest weight representations of the Virasoro algebra},
Commun. Math. Phys. \textbf{107} (1986), 535--542.

\bibitem{Yanagida}
S.~Yanagida,
\emph{Norm of logarithmic primary of Virasoro algebra},
Lett. Math. Phys. \textbf{98} (2011), 133--156, \arx{1010.0528}.

\bibitem{Cohen}
P.~J.~Cohen,
\emph{On a conjecture of Littlewood and idempotent measures},
Amer. J. Math. \textbf{82} (1960), 191--212.

\bibitem{Favorov}
S.~Yu.~Favorov,
\emph{Some properties of measures with discrete support},
Mat. Stud. \textbf{46} (2016), 189--195.

\bibitem{ZamRec}
Al.~B.~Zamolodchikov,
\emph{Conformal symmetry in two-dimensional space: Recursion representation of conformal block},
Theor. Math. Phys. \textbf{73} (1987), 1088--1093.

\bibitem{CCY}
M.~Cho, S.~Collier and X.~Yin,
\emph{Recursive representations of arbitrary Virasoro conformal blocks},
JHEP \textbf{04} (2019), 018, \arx{1703.09805}.

\bibitem{Kent}
A.~Kent,
\emph{Projections of Virasoro singular vectors},
Phys. Lett. B \textbf{278} (1992), 443--448, \arx{hep-th/9204098}.

\bibitem{Chebotarev}
K.~S.~Kedlaya, \emph{Notes on class field theory},
\href{https://kskedlaya.org/cft/sec_zeta.html}{Section 2.4, Theorem 2.4.11}.

\bibitem{NSW}
K.~S.~Narain, M.~H.~Sarmadi and E.~Witten,
\emph{A note on toroidal compactification of heterotic string theory},
Nucl. Phys. B \textbf{279} (1987), 369--379.

\bibitem{MW}
A.~Maloney and E.~Witten,
\emph{Averaging over Narain moduli space},
JHEP \textbf{10} (2020), 187, \arx{2006.04855}.

\bibitem{HR}
G.~H.~Hardy and S.~Ramanujan,
\emph{Asymptotic formulae in combinatory analysis},
Proc. London Math. Soc. (2) \textbf{17} (1918), 75--115.
See also \href{https://dlmf.nist.gov/27.14.E8}{NIST DLMF, Eq.~(27.14.8)}.

\bibitem{GKO}
P.~Goddard, A.~Kent and D.~Olive,
\emph{Unitary representations of the Virasoro and super-Virasoro algebras},
Commun. Math. Phys. \textbf{103} (1986), 105--119.

\bibitem{RC}
A.~Rocha-Caridi,
\emph{Vacuum vector representations of the Virasoro algebra},
in \emph{Vertex Operators in Mathematics and Physics},
Math. Sci. Res. Inst. Publ. \textbf{3}, Springer (1985), 451--473.

\bibitem{Griess}
M.~Miyamoto,
\emph{Griess algebras and conformal vectors in vertex operator algebras},
J. Algebra \textbf{179} (1996), 523--548.

\bibitem{DL}
C.~Dong and X.~Lin,
\emph{Unitary vertex operator algebras},
J. Algebra \textbf{397} (2014), 252--277, \arx{1308.2361}.

\bibitem{BOSWcharge}
N.~Benjamin, H.~Ooguri, S.-H.~Shao and Y.~Wang,
\emph{Twist gap and global symmetry in two dimensions},
Phys. Rev. D \textbf{101} (2020), 106026, \arx{2003.02844}.

\bibitem{Perlmutter}
E.~Perlmutter,
\emph{Virasoro conformal blocks in closed form},
JHEP \textbf{08} (2015), 088, \arx{1502.07742}.
\end{thebibliography}
\end{document}